%% file: main.tex
\ifdefined\pdfminorversion
\fi
\documentclass{iopjournal}
\input{preamble_pmb}
\hypersetup{pdftitle={A task-based framework for evaluating low-contrast lesion detectability in simulated wide-cone helical head CT}}
\input{supp_refs}

\begin{document}

\articletype{Paper}

\title{A task-based framework for evaluating low-contrast lesion detectability in simulated wide-cone helical head CT}

\pmbauthors


\begin{abstract}
\noindent\textbf{Objective.}
In wide-cone helical head computed tomography (CT), posterior fossa artifacts can alter background attenuation while leaving local lesion contrast nearly unchanged. We developed a task-based framework to distinguish gains due to greater background stability from gains in local lesion discrimination.

\noindent\textbf{Approach.}
We simulated helical CT scans of two digital head phantoms with and without lesions, including quantum noise and beam-hardening correction. Four analytical methods reconstructed the same projections. We measured lesion contrast, background CT number errors and lesion-scale noise. Three model observers assessed detectability both across and within combinations of lesion site and tube starting angle. We exchanged mean images and noise components, then replaced background offsets alone.

\noindent\textbf{Main results.}
For a non-prewhitening observer with a fixed brain CT number as reference, frequency-split hybrid reconstruction (FS-Hybrid) improved detection across six posterior fossa sites and eight starting angles compared with weighted filtered backprojection (WFBP). The pooled area under the receiver operating characteristic curve (AUC) increased from $0.701$ to $0.995$, and the pooled detectability index ($d^{\prime}$) rose from $0.67$ to $3.59$. At matched sites and angles, mean AUC approached unity for both methods. However, within-stratum $d^{\prime}$ fell from $5.90$ to $4.69$ as lesion-scale noise increased. Lesion contrast changed little, but the range of background errors narrowed from $50.1$ to $5.6$ Hounsfield units. Replacing only the WFBP background offsets with those of FS-Hybrid reproduced the pooled AUC gain.

\noindent\textbf{Significance.}
Using the proposed framework, we demonstrated in simulated wide-cone head CT that a substantial gain in lesion detection across lesion sites and tube starting angles can reflect reduced background variability rather than greater local lesion discrimination. 
This gain persisted despite increased lesion-scale noise and depended on the observer’s sensitivity to background variation. The framework provides a means of identifying the physical origin of detection gains when evaluating CT reconstruction algorithms.
\end{abstract}

\newpage
\section{Introduction}

Non-contrast head computed tomography (CT) is routinely used in the initial assessment of patients with suspected stroke. Detecting subtle changes in brain attenuation remains particularly challenging in the posterior fossa. In a study of 267 patients with suspected posterior circulation stroke, \citet{sporns2016perfusion} reported a sensitivity of 21.3\% for infarct detection on non-contrast CT alone. Interobserver agreement in assessing early ischemic changes on non-contrast CT was also limited in patients with acute basilar artery occlusion \citep{zhang2024agreement}.

This difficulty has been attributed in part to beam-hardening artifacts \citep{kniep2020posterior}. In the posterior fossa, beam hardening in the dense petrous bones and clivus can produce dark bands in adjacent brain tissue \citep{joseph1978method,hsieh2000investigation}. In wide-cone helical CT, oblique rays passing through the brain may also traverse bone outside the reconstructed slice. The approximate treatment of these rays in weighted filtered backprojection (WFBP) \citep{stierstorfer2004weighted} can introduce additional spatial variation in brain CT numbers. Suppressing a dark band can therefore increase the CT number at a lesion site even if the lesion itself contributes the same signal.

\begin{figure}[!htb]
\centering
\includegraphics[width=.94\textwidth]{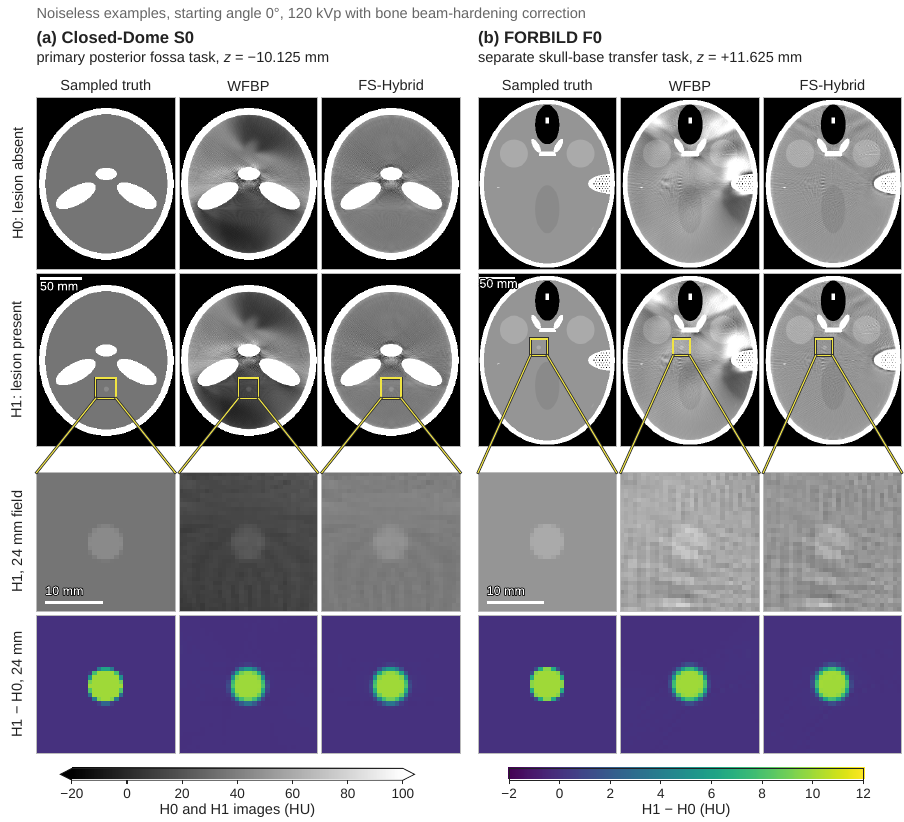}
\caption{Noiseless simulated images of the same $6\text{ mm}$, $+10\text{ HU}$ lesion on two backgrounds, at a tube starting angle of $0^\circ$. (a) Posterior fossa site S0 of the primary digital head phantom (Closed-Dome) is an extreme case, with the most negative WFBP background error ($-23.4\text{ HU}$) among the 48 primary strata (six sites $\times$ eight starting angles). (b) Site F0 of the FORBILD head phantom lies at the orbital skull base, outside the posterior fossa. Yellow boxes mark the $24\text{ mm}$ fields enlarged below. H0 and H1 share a $-20$ to $100\text{ HU}$ window and H1 $-$ H0 spans $-2$ to $12\text{ HU}$. The half-cone angle is $9.17^\circ$. Sampled truth averages the phantom over $0.75\text{ mm}$ voxels. Anterior is up and $+x$ points right.}
\label{fig:context}
\end{figure}

To isolate the lesion signal, we simulated noiseless wide-cone helical scans of the same digital head phantom without (H0) and with (H1) a hyperattenuating lesion. We reconstructed each scan with WFBP and with frequency-split hybrid reconstruction (FS-Hybrid), which takes its low spatial frequencies from an exact helical reconstruction. In figure~\ref{fig:context}(a), the lesion site appears brighter with FS-Hybrid than with WFBP (third row). A similar difference is already evident in the lesion-absent images (top row). Subtracting H0 from H1 for each method reveals nearly identical lesion signals (bottom row).

This example raises the question of whether reducing background artifacts in wide-cone helical head CT can improve lesion detectability even when the reconstructed lesion signal remains nearly unchanged. 

A single noiseless comparison cannot capture how the background varies across sites or scans. In repeated helical scans of a head phantom, \citet{vanstraten2004reproducibility} showed that the artifact pattern at a given site varied with the starting angle of the x-ray tube. Even when the site and starting angle are fixed, quantum noise causes CT numbers to vary from scan to scan.

To show how these sources of variation enter a detection task, we decompose the difference between a lesion-present and a lesion-absent image patch into a lesion signal, a background difference and a noise contribution. For a given reconstruction method, let $\mathbf{x}_{ci}$ denote an image patch centered on the target site. The index $c$ denotes lesion absence ($0$) or presence ($1$), and $i$ identifies the combination of site and starting angle. Let $\boldsymbol{\mu}_{ci}$ denote the mean patch over noise realizations and $\boldsymbol{\varepsilon}_{ci}$ the deviation from that mean. The difference between an H1 patch at $i$ and an H0 patch at $j$ can then be written as
\begin{equation}
  \mathbf{x}_{1i}-\mathbf{x}_{0j}
  =
  \underbrace{(\boldsymbol{\mu}_{1i}-\boldsymbol{\mu}_{0i})\vphantom{\boldsymbol{\mu}_{0j}}}_{\text{\footnotesize lesion signal}}
  \; + \;
  \underbrace{(\boldsymbol{\mu}_{0i}-\boldsymbol{\mu}_{0j})}_{\text{\footnotesize background difference}}
  \; + \;
  \underbrace{(\boldsymbol{\varepsilon}_{1i}-\boldsymbol{\varepsilon}_{0j})}_{\text{\footnotesize noise contribution}} .
  \label{eq:patch_difference}
\end{equation}

When the site and starting angle are matched ($i=j$), the background term in equation~(\ref{eq:patch_difference}) cancels, leaving the lesion signal and noise. Across sites or angles, a hyperattenuating lesion on a dark band may have a lower CT number than normal tissue elsewhere. A reconstruction that stabilizes background CT numbers could therefore improve discrimination across sites and angles even if the lesion becomes harder to distinguish locally.

Testing this hypothesis requires control over the lesion, the anatomy and the acquisition. Virtual imaging trials provide this control by combining computational phantoms with models of CT acquisition \citep{abadi2019dukesim,abadi2020vct}. We computed helical projections analytically through two continuous digital head phantoms, allowing the tube starting angle and noise realization to vary independently of lesion placement.

To examine how reconstruction affects broad background artifacts, we varied the low-frequency content of images reconstructed from identical projections. Of the four analytical methods, WFBP and FS-Hybrid formed the primary comparison. We adapted the frequency-splitting principle of \citet{shechter2004frequency} to combine the high spatial frequencies of WFBP with the low frequencies of an apodized exact helical reconstruction (Exact 1-PI) \citep{katsevich2002theoretically,noo2003exact}. Comparing FS-Hybrid with Exact 1-PI alone tested the effect of retaining the high frequencies of WFBP. 
We also matched the slice-sensitivity profile (SSP) of WFBP to that of Exact 1-PI to control for axial smoothing.

Changing the low-frequency content may suppress a broad artifact while increasing noise at the scale of the lesion. Matched H1$-$H0 subtraction removes the background variation of interest, and pixel standard deviation combines noise power across all spatial frequencies \citep{samei2019aapm}. To assess the combined effect on detection, task-based CT studies use model observers that assign each image a score indicating the evidence for a lesion \citep{vaishnav2014objective}. For example, \citet{vaishnav2020mar} used a numerical head phantom and a model observer to assess how metal artifact reduction affected low-contrast detection, summarizing each condition by a single figure of merit over randomly varied backgrounds.

The choice of observer matters when the background varies. In simulated pinhole imaging, \citet{rolland1992effect} found that a non-prewhitening (NPW) matched filter predicted a steep decline in detectability as background nonuniformity increased. Human observers showed no such decline. Therefore, NPW should be used not as a predictor of human performance but as the observer most sensitive to local background offsets, and it is compared with two observers that remove a uniform offset or attenuate low spatial frequencies.

For a given observer, the effect of background variation also depends on which images are compared. Our NPW observer measures the target against a fixed CT number for brain tissue, so its score retains local background offsets. These offsets cancel in matched score differences but can reverse the ordering of H1 and H0 scores across sites or angles. As \citet{janes2009covariates} showed for diagnostic markers, pooling scores across groups can change the area under the receiver operating characteristic curve (AUC) even when discrimination within each group is unchanged. A gain in pooled AUC alone therefore cannot show whether a reconstruction has improved local lesion discrimination or only stabilized the background.

In this study, we developed a task-based evaluation framework to distinguish improvements in local lesion discrimination from gains attributable to a more stable background. The framework links controlled projection simulations and paired reconstructions to comparisons of pooled and matched observer scores. Exchanging mean images and noise between reconstructions allows their effects on detectability to be assessed separately. Replacing the background offset alone tests whether greater background stability is sufficient to reproduce a gain in pooled AUC. We applied the framework to assess whether frequency splitting improves local lesion discrimination in the posterior fossa and to identify the observers and acquisition conditions under which local and pooled comparisons favor different reconstructions.

\section{Methods}

\subsection{Phantoms and lesion models}
\label{sec:phantoms}
To separate the signal of a lesion from the background on which it lies, every lesion-present image needs a lesion-free counterpart of exactly the same anatomy. We therefore simulated each head without an inserted lesion (H0) and with one lesion at one site (H1). Analytical phantoms make this pairing exact and provide a noiseless truth at every position (table~\ref{tab:methods_phantoms}).

We modeled both heads as continuous assemblies of three-dimensional quadric primitives. The primary phantom (Closed-Dome), which we built for this study, is an adult neurocranium of nine ellipsoids with a $7\text{ mm}$ skull, tilted petrous bones, a clivus and two air sinuses (table~\STphantoms{} in the supplementary data). It fits entirely inside the 320-row beam.
A fixed hyperdense inclusion in the dome was not a detection target and was excluded from the whole-brain error region. It lies at least 43 mm from every target site and appears in every H0 and H1 image.
The second phantom was the three-dimensional FORBILD head model developed by G\"unter Lauritsch and Herbert Bruder \citeyearpar{lauritschForbildHead}. We implemented it from the specification maintained by the Reconstruction Toolkit (RTK) Consortium \citep{rtk_forbild_head}.
\citet{yu2012simulation} describe the use of this phantom in two-dimensional simulations. FORBILD has an independently defined skull base, and we reassigned only its bone attenuation so that both phantoms share the same cortical bone.

We selected sites from the analytical anatomy before inspecting reconstructions or error maps. In Closed-Dome, we selected two sites between the petrous bones (S0, S1), two lateral cerebellar sites (S2, S3) and two additional sites superior to the lateral pair (S4, S5).
The latter were positioned symmetrically at $z=+2\text{ mm}$, on a plane above the petrous bones, to sample background variation at a different axial level. We refer to all six Closed-Dome sites as posterior fossa sites.
FORBILD has one mirrored pair of sites (F0, F1) in homogeneous skull-base parenchyma, selected by the largest geometric clearance from all other structures. Both lie near the orbits, outside the posterior fossa, so FORBILD tests whether the findings transfer to a different anatomy rather than repeating the posterior fossa task. Table~\STsites{} lists coordinates and clearances.
Figure~\ref{fig:sites} shows the sites on the scored axial planes, while figure~\SFsites{} in the supplementary data adds a $72\text{ mm}$ local field of each single-lesion truth.

\begin{figure}[!tbp]
\centering
\includegraphics[width=\textwidth]{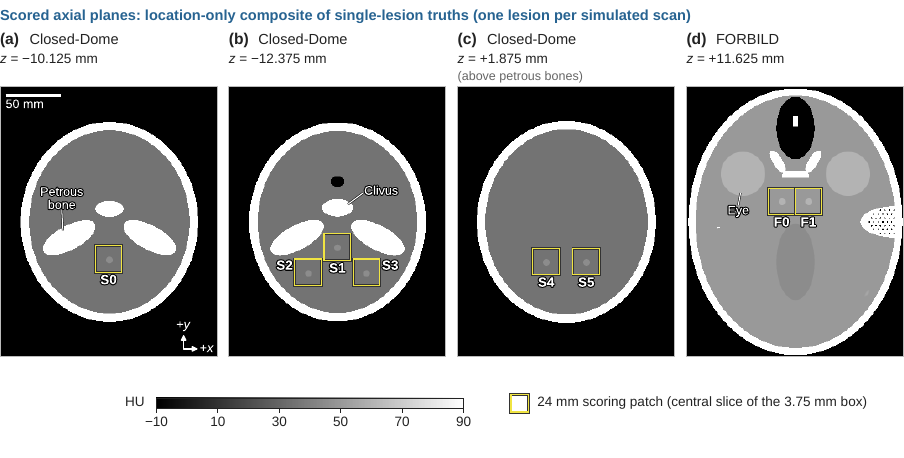}
\caption{Lesion sites on the four scored axial planes. Panel (a) shows the single lesion at S0. Panels (b--d) are location-only composites for display. Each simulated H1 scan contains one lesion at one site. Yellow squares outline the $24\times 24\text{ mm}$ scoring patch on the central slice of each $3.75\times 24\times 24\text{ mm}$ verification box. The $70\text{ keV}$ phantom images share a physical scale and a $-10$ to $90\text{ HU}$ window. Anterior is up and $+x$ points right. Figure~\SFsites{} shows individual $6\text{ mm}$, $+10\text{ HU}$ targets and table~\STsites{} lists site clearances.}
\label{fig:sites}
\end{figure}

We used homogeneous spherical targets of positive contrast to characterize how reconstruction affects the detectability of subtle increases in brain attenuation. The primary target was $6\text{ mm}$ in diameter with a contrast of $+10\text{ HU}$, selected through an independent pilot study (section~\SSpilot{} in the supplementary data). A larger, higher-contrast target ($14\text{ mm}$, $+20\text{ HU}$) at S0 provided a reference for an easier detection task. A factorial experiment at S0 and S2 independently varied target diameter ($6$ and $14\text{ mm}$) and contrast ($+10$ and $+20\text{ HU}$). Figure~\ref{fig:context} shows the primary target in both phantoms, and figures~\SFgallery{} and~\SFforbild{} show all four reconstruction methods.

\begin{table}[!htbp]
\caption{Phantoms, lesion sites and targets (diameter, contrast). CT numbers are given at $70\text{ keV}$.}
\label{tab:methods_phantoms}
\centering
\setlength{\tabcolsep}{3pt}
\renewcommand{\arraystretch}{1.1}
\fontsize{8}{10}\selectfont
\begin{tabular*}{\linewidth}{@{\extracolsep{\fill}}lll@{}}
\toprule
 & \multicolumn{2}{c}{Phantom}\\
\cmidrule(l){2-3}
 & Closed-Dome (primary) & FORBILD (transfer)\\
\midrule
\multicolumn{3}{@{}l}{\textit{Anatomy}}\\
Definition & Nine ellipsoids, built for this study & 479 primitives, RTK specification\\
Brain & $+35\text{ HU}$ & $+50\text{ HU}$\\
Cortical bone & $+1593.5\text{ HU}$ & Reassigned to $+1593.5\text{ HU}$\\
Voxel grid & $0.75\text{ mm}$ isotropic & $0.75\text{ mm}$ isotropic\\
\addlinespace[2pt]
\multicolumn{3}{@{}l}{\textit{Lesions}}\\
Sites & S0--S5, posterior fossa & F0, F1, orbital skull base\\
Targets & \makecell[tl]{$6\text{ mm}$, $+10\text{ HU}$ at S0--S5\\ $14\text{ mm}$, $+20\text{ HU}$ at S0\\ $6$ or $14\text{ mm}$ $\times$ $+10$ or $+20\text{ HU}$ at S0, S2} & $6\text{ mm}$, $+10\text{ HU}$ at F0, F1\\
Pairing & \multicolumn{2}{l}{Both phantoms: H0 without an inserted lesion; each H1 scan with one lesion at one site}\\
\bottomrule
\end{tabular*}
\end{table}

\subsection{Acquisition geometry}
\label{sec:acquisition}

We based the scanner model on a curved-detector geometry used in the Mayo Clinic CT dataset \citep{moen2021low}. The nominal source-to-isocenter and source-to-detector distances were $595\text{ mm}$ and $1085.6\text{ mm}$, respectively, with $1152$ views per rotation and a detector row pitch of $0.60\text{ mm}$ at isocenter \citep{wang2021helical}. We used $512$ channels ($0.55\text{ mm}$ at isocenter) and selected a 320-row helical geometry with a nominal beam width of $192\text{ mm}$ at isocenter, a half-cone angle of $9.17^\circ$ and a pitch of $1.0$ as a stress test for cone-beam reconstruction (section~\ref{sec:limitations}). 

The large cone angle accentuates the effects of approximate reconstruction on structures with substantial longitudinal variations in attenuation, allowing their contribution to lesion detectability to be examined under controlled conditions.
Both narrow-cone controls had half-cone angle of $1.85^\circ$ (table~\ref{tab:methods_geom}).
The \textit{64-row narrow-cone control} retained the fan angle and reduced the cone angle and the table feed. In the \textit{320-row fivefold-distance control}, increasing all source and detector distances fivefold narrowed both the cone and the fan angle at the same feed. The cone angles, fan angles and table feeds follow geometrically from the number of rows, the detector pitch, the distances and the pitch. The wide cone and the fivefold-distance control thus share rows and feed but differ in cone and fan angle, whereas the two controls share the cone angle and differ in row sampling, table feed and fan angle.

Two mechanisms can shift the background at a posterior fossa site.
Beam hardening by the petrous bones and the clivus occurs at any cone angle, whereas WFBP treats oblique rays approximately, an error that can grow with the cone angle.
To test whether any difference in detection depends on the wide cone, we needed narrow-cone controls.
Reducing the number of detector rows narrows the cone but also shortens the table feed. We therefore added a second control that keeps 320 rows and the $192\text{ mm}$ feed and narrows the cone by moving the source and detector farther from the isocenter.
\begin{table}[!tbp]
\caption{Acquisition geometries. All geometries used a curved detector, helical pitch $1.00$ and $1152$ views per rotation.}
\label{tab:methods_geom}
\centering
\setlength{\tabcolsep}{4pt}
\renewcommand{\arraystretch}{1.1}
\fontsize{8}{10}\selectfont
\begin{tabular*}{\linewidth}{@{\extracolsep{\fill}}>{\raggedright}p{0.28\linewidth}ccc@{}}
\toprule
 & Wide cone & 64-row control & \makecell{Fivefold-distance\\control}\\
\midrule
Detector rows & 320 & 64 & 320\\
Source--isocenter distance (mm) & 595 & 595 & 2975\\
Source--detector distance (mm) & 1085.6 & 1085.6 & 5428\\
Half-cone angle & $9.17^\circ$ & $1.85^\circ$ & $1.85^\circ$\\
Half-fan angle & $13.56^\circ$ & $13.56^\circ$ & $2.71^\circ$\\
Table feed per rotation (mm) & 192 & 38.4 & 192\\
\bottomrule
\end{tabular*}
\par\smallskip\footnotesize\raggedright
The nominal distances, detector row spacing and views per rotation follow \citet{wang2021helical}. We increased both distances fivefold for the last control. We chose the row and channel counts and helical pitch for this study and calculated the angles and table feeds from the geometry.
\end{table}

\subsection{Analytical forward projection}
\label{sec:forward}
\begin{figure}[!htbp]
\centering
\includegraphics[width=\linewidth]{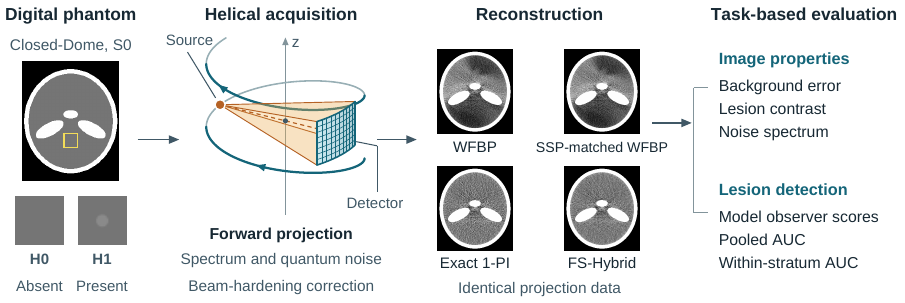}
\caption{From phantom to task-based evaluation in the primary experiment. The yellow square marks site S0 in Closed-Dome. The patches show the same region without (H0) and with (H1) the lesion. The four reconstructions show the same noisy H0 scan. We measured image properties and scored lesion presence at known locations. The helical trajectory is schematic.}
\label{fig:pipeline}
\end{figure}

All four methods used the same projection data for each scan (figure~\ref{fig:pipeline}).

Each ray of each geometry was traced through the continuous quadric primitives without voxelization. The noiseless ray integrals give the water-equivalent path length $L_w$ and the cortical-bone path length $L_b$ of the ray, computed analytically in double precision and averaged over $2\times 2$ sub-rays in each detector cell. These two path lengths are the only input to the spectral models of section~\ref{sec:spectra}.
The ray integrals agreed with the RTK \citep{rit2014rtk} at the level of double-precision rounding for both phantoms (table~\STqc{}).

\subsection{X-ray spectra and quantum noise}
\label{sec:spectra}
\paragraph{Spectral models.} We used a $120\text{ kVp}$ polychromatic tungsten spectrum for the main evaluation and a monochromatic $70\text{ keV}$ beam ($E_0 = 70\text{ keV}$) as a geometric reference (table~\ref{tab:methods_spectra_noise}). The monochromatic model allowed us to assess which background errors persisted in the absence of beam hardening.
The polychromatic spectrum was represented by 22 discrete energies $E_m$ ranging from $15$ to $120\text{ keV}$ in increments of $5\text{ keV}$, with spectral weights approximating published tungsten spectra \citep{boone1997accurate} and a spatially uniform effective filtration of $2.5\text{ mm}$ aluminum and $0.9\text{ mm}$ titanium in addition to the inherent tube filtration (half-value layer $7.79\text{ mm}$ Al, computed from the modeled spectrum).
Attenuation coefficients of water and cortical bone were taken from tabulated values \citep{hubbell1995tables}.

\paragraph{Detector response.} An energy-integrating detector weights each detected photon by its energy. For the $120\text{ kVp}$ spectrum, the noiseless projection value is
\begin{equation}
  p_{\mathrm{poly}}(L_w, L_b) = -\ln \sum_{m=1}^{22} \tilde{w}_m\, e^{-\mu_w(E_m)L_w - \mu_b(E_m)L_b},\qquad
  \tilde{w}_m = \frac{w_m E_m}{\sum_{k=1}^{22} w_k E_k},
\label{eq:poly}
\end{equation}
where $w_m$ is the fraction of photons in energy bin $m$, $E_m$ its energy, and $\mu_w$ and $\mu_b$ are the linear attenuation coefficients of water and cortical bone. At $70\text{ keV}$ the projection value reduces to the line integral
\begin{equation}
  p_{70}(L_w, L_b) = \mu_w(E_0)\,L_w + \mu_b(E_0)\,L_b.
\label{eq:mono}
\end{equation}
Along a long bone path, low-energy photons are absorbed preferentially, so the transmitted spectrum shifts toward energies at which bone attenuates less. As a result, $p_{\mathrm{poly}}$ grows less than linearly with $L_b$. Without correction, rays that cross dense bone therefore underestimate attenuation, which appears as the dark bands described in the Introduction. In contrast, $p_{70}$ is strictly linear in both path lengths, so background errors in noiseless $70\text{ keV}$ reconstructions arise from the reconstruction and not from the spectrum.

\paragraph{Quantum noise.} Noisy scans used the $120\text{ kVp}$ model. In each of the 22 energy bins, we drew an independent Poisson count
\begin{equation}
  N_m \sim \mathrm{Poisson}(\lambda_m), \qquad
  \lambda_m = I_0\, w_m\, e^{-\mu_w(E_m)L_w - \mu_b(E_m)L_b},
\label{eq:counts}
\end{equation}
where $I_0$ denotes the incident photon fluence.
We fixed $I_0$ at $3.0\times 10^5$ photons per detector channel per view to provide a common noise condition for comparing reconstruction methods. In the primary Closed-Dome experiment, this setting yielded a pixel noise standard deviation of $12.69\text{ HU}$ in the lesion-absent posterior fossa scoring patches reconstructed with WFBP.
The simulation excluded scatter and was not calibrated to a scanner-specific volume CT dose index (CTDI$_{\mathrm{vol}}$). The detector summed the counts with energy weighting, and the projection value followed by normalization to the unattenuated (air) signal $S_0$,
\begin{equation}
  S = \sum_{m=1}^{22} E_m N_m, \qquad
  p_{\mathrm{noisy}} = -\ln\frac{S}{S_0}, \qquad
  S_0 = I_0 \sum_{m=1}^{22} w_m E_m.
\label{eq:noise}
\end{equation}
The expected value of $S/S_0$ equals the sum in equation~(\ref{eq:poly}), so the noisy projections fluctuate about the noiseless $120\text{ kVp}$ projections. To keep the logarithm finite on rays with almost no detected photons, $S$ was bounded below by $E_1$, the signal of a single photon in the lowest energy bin. The noiseless $120\text{ kVp}$ and $70\text{ keV}$ references used equations~(\ref{eq:poly}) and~(\ref{eq:mono}) directly, without Poisson draws.

\begin{table}[!tbp]
\caption{Spectral and noise models.}
\label{tab:methods_spectra_noise}
\centering
\setlength{\tabcolsep}{4pt}
\renewcommand{\arraystretch}{1.1}
\fontsize{8}{10}\selectfont
\begin{tabular*}{\linewidth}{@{\extracolsep{\fill}}>{\raggedright}p{0.2\linewidth}>{\raggedright}p{0.41\linewidth}>{\raggedright\arraybackslash}p{0.33\linewidth}@{}}
\toprule
 & $120\text{ kVp}$ polychromatic & $70\text{ keV}$ monochromatic\\
\midrule
Spectrum & Tungsten, 22 discrete energies from $15$ to $120\text{ keV}$ in $5\text{ keV}$ steps; $2.5\text{ mm}$ Al + $0.9\text{ mm}$ Ti (half-value layer $7.79\text{ mm}$ Al) & Single energy $E_0 = 70\text{ keV}$\\
Detector response & Energy integrating, sublinear in $L_b$ (equation~(\ref{eq:poly})) & Linear in $L_w$ and $L_b$ (equation~(\ref{eq:mono}))\\
Quantum noise & Noisy scans: independent Poisson counts in each bin, $I_0 = 3.0\times 10^5$ photons per channel and view, no scatter (equations~(\ref{eq:counts}) and~(\ref{eq:noise})); noiseless references without Poisson draws & None (noiseless only)\\
Beam-hardening correction & Water precorrection, then two-pass Joseph--Spital bone correction ($1.5\text{ mm}$ first pass) & Not required\\
Role in the study & All noisy evaluation scans and their noiseless references & Geometric reference free of beam hardening; CT-number scale of phantoms and truth\\
\bottomrule
\end{tabular*}
\end{table}

\subsection{Beam-hardening correction}
\label{sec:bhc}

All $120\text{ kVp}$ projections, noisy and noiseless, were first corrected for the water response (water precorrection) and then for bone with a two-pass Joseph--Spital correction \citep{joseph1978method}. We estimated bone path lengths from a first-pass reconstruction with $1.5\text{ mm}$ voxels and corrected the projections for the corresponding bone beam hardening before the final reconstruction. WFBP and Exact 1-PI used separate first-pass reconstructions of the same projections.

\subsection{Image reconstruction}
\label{sec:recon}

We derived SSP-matched WFBP from the WFBP volume and FS-Hybrid from the WFBP and apodized Exact 1-PI volumes. WFBP and FS-Hybrid formed the primary pair. They share the WFBP band above $0.20\text{ cyc/mm}$, including its noise, and FS-Hybrid changes only the low-frequency contribution toward that of Exact 1-PI (equation~(\ref{eq:hybrid})). Two further methods address alternative explanations.
Exact 1-PI has a wider axial SSP than WFBP, so part of a difference could arise from axial smoothing alone; SSP-matched WFBP controls for this broadening.
Exact 1-PI itself is the unsplit reconstruction that supplies the low frequencies of FS-Hybrid.

\textit{WFBP} \citep{stierstorfer2004weighted} rebins the data to a parallel wedge geometry, applies a row-wise ramp filter and performs a normalized backprojection over all contributing half-turns. In this implementation the smooth row weight is constant over the central $60\%$ of the detector ($Q = 0.6$), an implementation choice.
We compared our implementation with FreeCT\_wFBP \citep{hoffman2016freect} and examined the sensitivity of reconstruction error to detector-row weighting and helical pitch (supplementary figure~\SFwfbp{} and table~\STwfbp{}).

\textit{Slice-profile-matched WFBP} (SSP-matched WFBP) applies an axial Gaussian with $\sigma_z = 0.284\text{ mm}$ to WFBP. We derived this width so that the axial full width at half maximum of WFBP ($0.85\text{ mm}$) approximates that of Exact 1-PI ($1.08\text{ mm}$). On the $0.75\text{ mm}$ grid this kernel has three dominant taps with rounded weights $0.029$, $0.943$ and $0.029$ (the two outer taps are below $10^{-6}$). Table~\STssp{} lists the axial widths.

\textit{Exact 1-PI} \citep{katsevich2002theoretically,katsevich2004general,noo2003exact} filters along the $\kappa$-lines of the curved detector and backprojects over the PI interval of each voxel. We applied an in-plane Gaussian with a standard deviation of $0.375\text{ mm}$ to bring its resolution closer to that of WFBP (apodized Exact 1-PI).

\textit{FS-Hybrid} combines the two volumes according to the frequency-split principle \citep{shechter2004frequency},
\begin{equation}
  x_{\text{hyb}} = x_{\text{WFBP}} + \mathcal{L}\,(x_{\text{1-PI}} - x_{\text{WFBP}}),
\label{eq:hybrid}
\end{equation}
where $\mathcal{L}$ is a two-dimensional in-plane low-pass filter equal to $1$ up to $0.10\text{ cyc/mm}$ with a raised-cosine transition to $0$ at $0.20\text{ cyc/mm}$. Below $0.10\text{ cyc/mm}$ the hybrid therefore carries the mean image and the noise of Exact 1-PI, and above $0.20\text{ cyc/mm}$ it carries those of WFBP. A background error that varies slowly across the image is carried mainly by the low band, whereas edges and fine noise texture are carried mainly by the high band.
To suppress broad cone-beam artifacts while retaining the high-frequency noise characteristics of WFBP, we adopted the default transition band of $0.10$ to $0.20\text{ cyc/mm}$ from our earlier phantom experiments. We fixed this band before the pilot study (supplementary section~\SSpilot{}) and did not tune it to lesion detection performance.

Reconstructions used $0.75\text{ mm}$ isotropic voxels and 32-bit floating-point arithmetic (FP32).
For ground-truth images and reference patches, we averaged the analytical phantom at $70\text{ keV}$ over each $0.75\text{ mm}$ voxel with $4\times 4\times 4$ sample points, including on individually displayed slices.
Table~\STqc{} and section~\SSnumerics{} give the arithmetic-precision settings and the one exception to this sampling, and describe the numerical checks and their scope.

\subsection{Model observers}
\label{sec:observers}
We selected three model observers to quantify low-contrast lesion detectability and test how strongly it depends on local background offsets compared with the lesion signal and noise at the same site. Each observer reduces a $24\times 24\text{ mm}$ patch ($32\times 32$ pixels) centered at the lesion site on the central axial slice to a score $s$. The score is a weighted sum of pixel deviations from a fixed reference CT number. A larger score indicates stronger evidence for a lesion. All three observers knew the lesion location, size and shape, did not search and added no internal noise.
We used the same templates for all reconstruction methods, with pixel coverage calculated on a $16\times16$ subpixel grid.

We used a linear observer model \citep{barrett2004foundations,poludniowski2025spatial}. For a fixed template $\mathbf{t}$ of unit norm and the patch $\mathbf{x}$, the score is
\begin{equation}
  s = \mathbf{t}^{\mathsf T}(\mathbf{x} - b_0),\qquad \|\mathbf{t}\|_2 = 1,
\label{eq:score}
\end{equation}
where $b_0$ is the nominal brain value ($35$ or $50\text{ HU}$). Because the template has unit norm, $s$ is measured in HU. A uniform shift $\Delta$ of the local background changes $s$ by $\Delta\sum_p t_p$, which is positive for NPW, zero for the center-surround template and small for the non-prewhitening observer with eye filter (NPWE). In their spatial-domain NPW calculation, \citet[ROI steps 4--8]{poludniowski2025spatial} estimate and subtract the background on each slice. We used the same fixed reference for every slice of a given phantom, so that the score retains the background offset under study.

The three observers differ in how strongly a local offset enters the score (table~\ref{tab:methods_recon_obs}).
For our NPW template, we weighted each pixel by the fraction of its area covered by the lesion cross-section and normalized the resulting disk to unit norm. We chose NPW as the primary observer because these positive weights preserve sensitivity to local offsets. The center-surround template, which we constructed for this study, subtracts a ring extending from $2$ to $5\text{ mm}$ beyond the disk edge, with weights scaled to give a zero-sum template. Its score is therefore insensitive to a uniform local offset.

For NPWE we filtered the disk twice with the visual transfer function $V(\rho) = \rho^{1.3}e^{-0.040625\rho^2}$, where $\rho$ is in cycles per degree at a $500\text{ mm}$ viewing distance and unit magnification \citep{burgess1994statistically,samei2019aapm}.
The coefficient $0.040625$ sets the peak sensitivity of the eye filter at $4$ cycles per degree \citep[section~2.1.3, equation~(12)]{poludniowski2025spatial}.
The filter has zero gain at zero frequency. Cropping leaves a small nonzero template sum, so NPWE attenuates a uniform offset without fully removing it (section~\SSobservers{}).

Score magnitude depends on the template and lesion size. We measured physical contrast separately as the disk-averaged difference between noiseless H1 and H0 images.

\begin{table}[!tbp]
\caption{Reconstruction methods and model observers, with the role of each in the comparison and the basis of its settings.}
\label{tab:methods_recon_obs}
\centering
\setlength{\tabcolsep}{3pt}
\renewcommand{\arraystretch}{1.1}
\fontsize{8}{10}\selectfont
\begin{tabular*}{\linewidth}{@{\extracolsep{\fill}}>{\raggedright}p{0.15\linewidth}>{\raggedright}p{0.30\linewidth}>{\raggedright}p{0.235\linewidth}>{\raggedright\arraybackslash}p{0.255\linewidth}@{}}
\toprule
 & Key settings & Role & Basis\\
\midrule
\multicolumn{4}{@{}l}{\textit{Reconstruction methods (same projections)}}\\
WFBP & Wedge rebinning, ramp filter, row weight flat over central $60\%$ ($Q = 0.6$) & Primary reference & Algorithm \citep{stierstorfer2004weighted}; $Q$ implementation choice\\
SSP-matched WFBP & WFBP with axial Gaussian, $\sigma_z = 0.284\text{ mm}$ & Controls axial slice-profile broadening & Derived from the measured SSP widths\\
Exact 1-PI & $\kappa$-line filtering, PI-interval backprojection, in-plane Gaussian SD $0.375\text{ mm}$ & Exact reconstruction; low band of FS-Hybrid & Algorithm \citep{katsevich2002theoretically,katsevich2004general,noo2003exact}; apodization design choice\\
FS-Hybrid & Exact 1-PI below $0.10\text{ cyc/mm}$, WFBP above $0.20\text{ cyc/mm}$, raised-cosine transition & Primary test method & Principle \citep{shechter2004frequency}; band design choice\\
\addlinespace[2pt]
\multicolumn{4}{@{}l}{\textit{Model observers (known location, size and shape; no internal noise)}}\\
NPW & Unit-norm disk; fixed reference $b_0$ & Primary; retains local offsets & Linear form \citep{barrett2004foundations,samei2012limits,poludniowski2025spatial}; fixed $b_0$ design choice\\
Center-surround & Disk minus ring $2$--$5\text{ mm}$ beyond its edge, zero sum & Removes a uniform local offset & Design choice\\
NPWE & Disk filtered twice with $V(\rho)$ & Attenuates low frequencies & Eye filter \citep{burgess1994statistically,samei2019aapm,poludniowski2025spatial}\\
\bottomrule
\end{tabular*}
\end{table}

\subsection{Task-based evaluation framework and study design}
\label{sec:design}
\begin{figure}[!t]
\centering
\includegraphics[width=\linewidth]{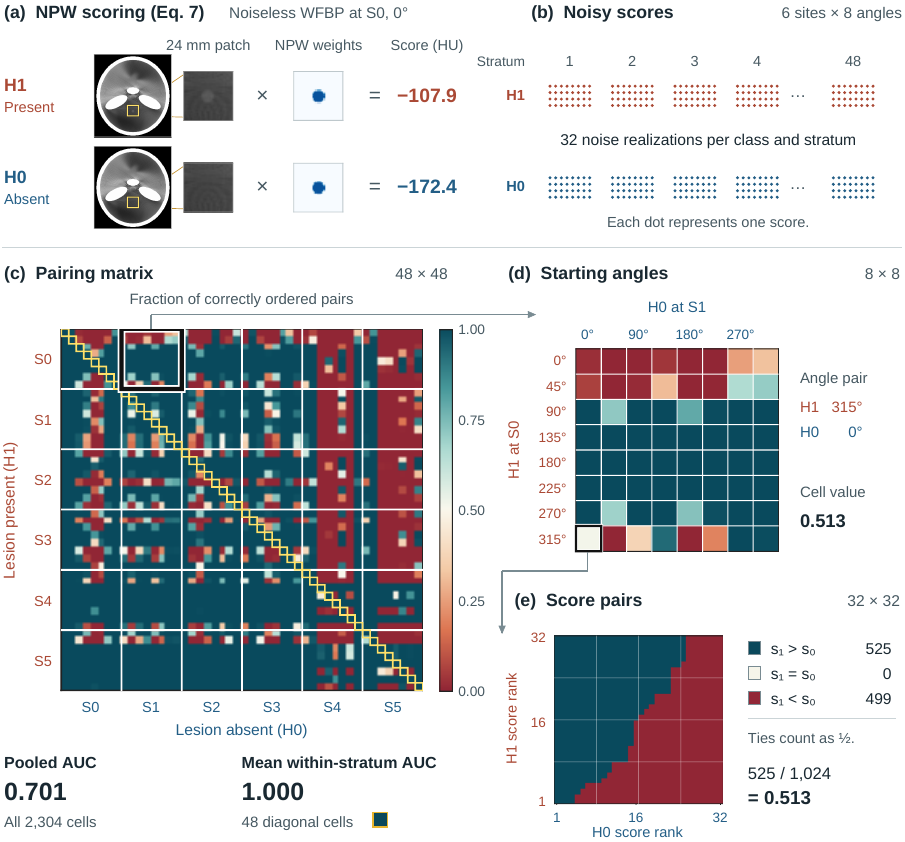}
\caption{From NPW scores to AUC for the $6\text{ mm}$, $+10\text{ HU}$ lesion reconstructed with WFBP. (a) Both noiseless scores are negative because the local background lies below the brain reference (display range $-20$ to $100\text{ HU}$). (b) Each dot represents one noisy score. (c) Rows index H1 strata and columns H0 strata, ordered by site and then by starting angle ($0^\circ$ to $315^\circ$ in $45^\circ$ steps). Yellow outlines mark pairs matched by site and angle. (d) The S0--S1 block contains the most cells in $[0.15,0.85]$. (e) Its cell closest to $0.50$ pairs H1 at $315^\circ$ with H0 at $0^\circ$. Scores increase with rank. Of $1{,}024$ pairs, $525$ have $s_1>s_0$ and none are tied, giving $0.513$.}
\label{fig:design}
\end{figure}

\noindent\textbf{Evaluation framework.} We evaluated reconstruction performance by relating low-contrast lesion detectability to lesion contrast, background stability and lesion-scale noise.
To assess lesion detectability across lesion locations and tube starting angles, we first compared every lesion-present score with every lesion-absent score (the full matrix in figure~\ref{fig:design}(c)). To assess local lesion discrimination, we restricted the comparison to pairs matched by both location and starting angle (the diagonal cells outlined in yellow).
We then investigated the physical origin of any difference by separating changes in the mean image from changes in noise. Finally, we examined how the observed effects depended on the observer, anatomical background, acquisition geometry and lesion characteristics.

\noindent\textbf{Sampling design.} Because the artifact pattern can vary with tube starting angle \citep{vanstraten2004reproducibility}, we simulated eight equally spaced starting angles at $45^\circ$ intervals. Each combination of lesion location and starting angle defined a \emph{stratum}, giving 48 strata for the six posterior fossa sites. At each angle, we generated 32 independent noise realizations without a lesion (H0) and 32 with a lesion (H1) for each site--target combination. We selected the primary lesion contrast in a separate pilot study and determined the sample size from the projected width of the $95\%$ confidence interval (CI) for the primary AUC difference (supplementary section~\SSpilot{}).

\noindent\textbf{Evaluation datasets.} Each H1 scan contained a single lesion, whereas the same 256 H0 scans within each dataset served as lesion-free references for all sites and targets. Consequently, the primary six-site task required 256 H0 and $1{,}536$ H1 scans. An additional lesion configuration at S0 brought the primary dataset to $2{,}048$ scans. Across the five datasets, four reconstruction methods and three model observers yielded $23{,}552$ three-dimensional reconstructions and $110{,}592$ observer scores from $5{,}888$ noisy scans (table~\ref{tab:overview}).

\begin{table}[!htbp]
\caption{Evaluation datasets and reconstruction counts.}
\label{tab:overview}
\centering
\small
\setlength{\tabcolsep}{2pt}
\begin{tabular*}{\linewidth}{@{\extracolsep{\fill}}llrlrr@{}}
\toprule
Dataset & Phantom & Rows & Sites & Noisy scans & \makecell[r]{3D recon-\\structions}\\
\midrule
Primary & Closed-Dome & 320 & S0--S5 & 2,048 & 8,192\\
Transfer & FORBILD & 320 & F0, F1 & 768 & 3,072\\
64-row control & Closed-Dome & 64 & S0, S2 & 768 & 3,072\\
5-fold distance & Closed-Dome & 320 & S0, S2 & 768 & 3,072\\
Factorial & Closed-Dome & 320 & S0, S2 & 1,536 & 6,144\\
\midrule
Total & & & & 5,888 & 23,552\\
\bottomrule
\end{tabular*}
\par\smallskip\footnotesize\raggedright
Each scan yielded four reconstructions. The factorial row counts only additional scans. Table~\STcounts{} gives target combinations and counts by class.
\end{table}

The authors used AI-assisted programming tools to support code development, implementation of baseline methods and numerical consistency checks. The authors reviewed the code and verified key numerical results.

\subsection{Score pairing and AUC}
\label{sec:auc}
To calculate the pooled AUC and the mean within-stratum AUC from the same observer scores, we constructed a pairing matrix $M$ (figure~\ref{fig:design}(c)). Each row represents a lesion-present stratum and each column a lesion-absent stratum.
Each cell combines 32 H1 scores with 32 H0 scores to form $1{,}024$ pairs. These pairs share scores and are therefore dependent (figure~\ref{fig:design}(d,e)). Supplementary table~\STterms{} summarizes the definitions, units and interpretations of the quantities used in the analysis.

For each pair of strata $i$ and $j$, we estimated the probability that a lesion-present score exceeded a lesion-absent score, assigning half credit to ties \citep{hanley1982meaning},
\begin{equation}
  M_{ij} = \frac{1}{32^2}\sum_{a=1}^{32}\sum_{b=1}^{32} \psi\big(s_{1,ia} - s_{0,jb}\big),\qquad
  \psi(d) = \begin{cases} 1, & d > 0\\ 0.5, & d = 0\\ 0, & d < 0 \end{cases}
\label{eq:matrix}
\end{equation}
where $s_{1,ia}$ and $s_{0,jb}$ denote the H1 and H0 scores for noise realizations $a$ and $b$ in strata $i$ and $j$, respectively.

For $G$ equally sampled strata, pooled AUC averages all $G^2$ entries of $M$, whereas mean within-stratum AUC averages the $G$ diagonal entries matched by site and starting angle (figure~\ref{fig:design}(c)),
\begin{equation}
  \mathrm{AUC}_{\text{pooled}} = \frac{1}{G^2}\sum_{i=1}^{G}\sum_{j=1}^{G} M_{ij}, \qquad
  \mathrm{AUC}_{\text{within}} = \frac{1}{G}\sum_{i=1}^{G} M_{ii}.
\label{eq:aucs}
\end{equation}

In the primary task ($G=48$), only one in 48 pooled score pairs shares both lesion location and starting angle. Scores were kept uncalibrated across strata to retain the effect of background variation. Site-specific and angle-specific AUCs were calculated by pooling across starting angles and lesion locations, respectively.

The primary comparison was the pooled NPW AUC of FS-Hybrid minus WFBP for the $6\text{ mm}$, $+10\text{ HU}$ target at the six Closed-Dome sites. SSP-matched WFBP was the key secondary comparator.

\subsection{Mean--noise exchange and background offset}
\label{sec:exchange}
\begin{figure}[!htbp]
\centering
\includegraphics[width=\textwidth]{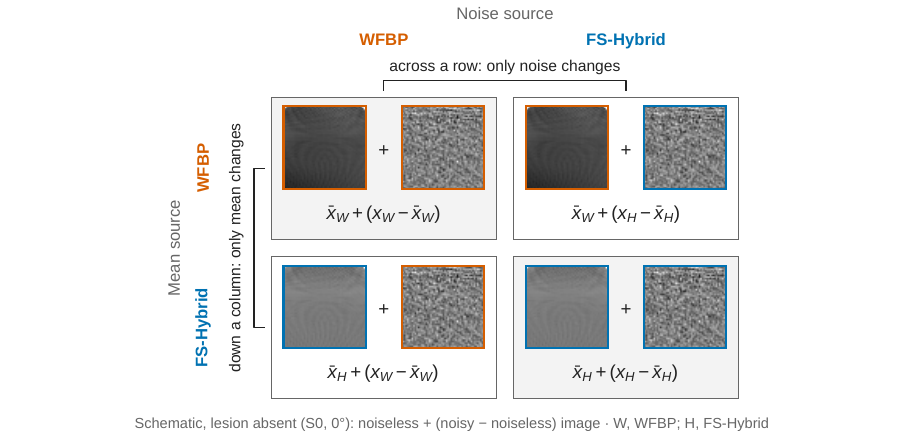}
\caption{Mean--noise exchange between WFBP and FS-Hybrid. Shaded cells pair the same method's mean and residual. The schematic uses noiseless H0 images ($-20$ to $100\text{ HU}$) and noisy minus noiseless residuals ($\pm60\text{ HU}$). For cross-fitting, we estimated both means from 16 realizations per class and stratum, applied them to the other 16 and reversed the halves (equation~(\ref{eq:exchange})).}
\label{fig:exchange}
\end{figure}

\noindent\textbf{Mean--noise exchange.} A change in reconstruction can affect both the mean image and the noise distribution. To distinguish their contributions to lesion detectability, we performed a mean--noise exchange between WFBP and FS-Hybrid using the NPW observer (figure~\ref{fig:exchange}). For each stratum and lesion class, we combined the mean image of method $A$ with the noise residual of method $B$,
\begin{equation}
  \mathbf{x}_{A \leftarrow B} = \bar{\mathbf{x}}_A + (\mathbf{x}_B - \bar{\mathbf{x}}_B).
\label{eq:exchange}
\end{equation}
This design allowed us to assess the effect of either component while holding the other fixed.

\noindent\textbf{Cross-fitting.} To avoid statistical dependence between the estimated mean images and the noise realizations used for evaluation, we assigned the 32 realizations in each stratum and lesion class alternately to two fixed halves of 16. We estimated the mean images from one half and applied them to the other, then reversed the procedure. Bias correction and confidence intervals were obtained by paired bootstrap resampling (section~\ref{sec:stats}).

\noindent\textbf{Background offset analysis.} The mean image contains both the underlying background and the lesion signal. To determine whether background stabilization alone could explain the detection gain, we replaced the WFBP background offset with that of FS-Hybrid while preserving the original lesion signal and noise. Within each stratum, we shifted both classes of WFBP scores by the FS-Hybrid minus WFBP difference in noiseless H0 scores.
To determine whether the difference in pooled AUC persisted after removing background offsets, we subtracted each method's noiseless H0 score from both classes within each stratum.

\subsection{Noise characterization and within-stratum detectability}
\label{sec:noise_dprime}
\noindent\textbf{Noise amplitude.} Pixel standard deviation (SD) measures overall noise magnitude but does not account for its spatial distribution. To determine whether noise amplitude alone could explain differences in NPW score variance, we scaled the FS-Hybrid noise residuals to match the local WFBP pixel SD in the $24\text{ mm}$ patch within each stratum using the cross-fitting procedure described in section~\ref{sec:exchange}.

\noindent\textbf{Noise spectrum.} We computed radial noise power spectra (NPS) from lesion-absent images to characterize the spatial frequencies at which the two reconstructions differed. We quantified low-frequency noise power up to $0.10\text{ cyc/mm}$, corresponding to the frequency band that FS-Hybrid derives entirely from Exact 1-PI (section~\SSnoise{}).

\noindent\textbf{Pooled and within-stratum detectability.}
Because empirical AUC approached unity at matched lesion locations and starting angles, it became insensitive to differences in score separation (section~\ref{sec:res_detection}). We therefore added a complementary detectability index ($d^{\prime}$) that expresses the mean lesion response in units of score variability.
For the primary NPW task, we calculated this index both across and within strata to compare the two settings on the same scale:
\begin{equation}
  d^{\prime}_{\mathrm{pooled}} = \frac{\bar{s}_1-\bar{s}_0}{\sqrt{(v_1+v_0)/2}},
  \qquad
  d^{\prime}_{\mathrm{within}} = \frac{\operatorname{mean}_g(\bar{s}_{1g}-\bar{s}_{0g})}{\sqrt{\operatorname{mean}_g\!\big[(v_{1g}+v_{0g})/2\big]}}\quad (i=j=g,\; g=1,\ldots,G).
\label{eq:dwithin}
\end{equation}
Here $\bar{s}_c$ and $v_c$ are the mean and sample variance of all scores in class $c$.
As in section~\ref{sec:auc}, $G$ denotes the total number of strata.
The subscript $g$ denotes the lesion location and tube starting angle shared by the H1 and H0 scores. This matching corresponds to the diagonal of the pairing matrix in figure~\ref{fig:design}(c).
Equal sampling gives both indices the same numerator. Only the pooled variance includes differences in mean scores between strata. We calculated both indices directly from scores and recomputed them in each paired bootstrap replicate.

\subsection{Dependence on observer and imaging conditions}
\label{sec:dependence}
We examined how the detection advantage of FS-Hybrid depended on the observer, anatomical background, acquisition geometry and lesion characteristics (table~\ref{tab:overview}).

\noindent\textbf{Observer sensitivity.} We compared NPW, center-surround and NPWE observers to assess the influence of background sensitivity on detection performance. Site-specific AUCs were calculated by pooling the eight starting angles at each lesion location.

\noindent\textbf{Anatomical background.} We evaluated two orbital skull-base sites (F0 and F1) in the FORBILD phantom to examine whether the findings extended beyond the posterior fossa.

\noindent\textbf{Acquisition geometry.} We evaluated two narrow-cone configurations at S0 and S2 (table~\ref{tab:methods_geom}). To compare geometries at matched anatomical locations, we restricted the wide-cone data to S0 and S2 for this comparison.

\noindent\textbf{Lesion characteristics.} A $2\times2$ factorial design examined the effects of lesion diameter ($6$ and $14\text{ mm}$) and contrast ($+10$ and $+20\text{ HU}$) at S0 and S2. For each combination, we averaged the two site-specific NPW AUC differences.

\subsection{Statistical analysis}
\label{sec:stats}
\noindent\textbf{Paired bootstrap.} Unless otherwise specified, we estimated $95\%$ confidence intervals (CIs) using $5{,}000$ paired bootstrap replicates with the percentile method. Noise realizations were resampled within each starting angle and lesion class. Reconstructions from the same scan and measurements sharing lesion-absent images were resampled together to preserve their statistical dependence (section~\ref{sec:design}).

\noindent\textbf{Cross-fitted analyses.} For the mean--noise exchange and pixel-SD matching (sections~\ref{sec:exchange} and~\ref{sec:noise_dprime}), we used $2{,}000$ bootstrap replicates, resampling independently within the original sample halves to preserve the cross-fitting design. Mean images, exchange statistics and noise scaling factors were re-estimated in each replicate. For a statistic $\hat{T}$ with bootstrap replicates $T^*$, the bias-corrected estimate and basic $95\%$ CI were calculated as
\begin{equation}
  \hat{T}_{\mathrm{bc}} = 2\hat{T} - \overline{T^*}, \qquad
  \mathrm{CI}_{\mathrm{basic}} = \big[\,2\hat{T} - q^*_{0.975},\; 2\hat{T} - q^*_{0.025}\,\big],
\label{eq:basic}
\end{equation}
where $q^*_{p}$ denotes the quantile of order $p$ of the bootstrap replicates. Bias correction was also applied to the within-half variance ratios for pixel-SD matching.

\noindent\textbf{Factorial analysis.} We estimated the main effects of lesion diameter and contrast and their interaction using a joint bootstrap of all factorial conditions (section~\ref{sec:dependence}), preserving shared lesion-absent realizations across conditions.

\noindent\textbf{Statistical interpretation.} Confidence intervals reflect noise variability conditional on the simulated anatomy, lesion locations and starting angles. No adjustment was made for multiple comparisons.
To distinguish the contributions of background variation and lesion signal to the mean image effect, we followed the mean--noise exchange with a background offset analysis (section~\ref{sec:exchange}). We also extended the factorial analysis to test for an interaction between lesion diameter and contrast.

\FloatBarrier
\section{Results}

\subsection{Detection performance across lesion locations and tube starting angles}

\subsubsection{Improved background accuracy with little change in lesion contrast}
\label{sec:res_bias}

\begin{figure}[!tp]
\centering
\includegraphics[width=\textwidth]{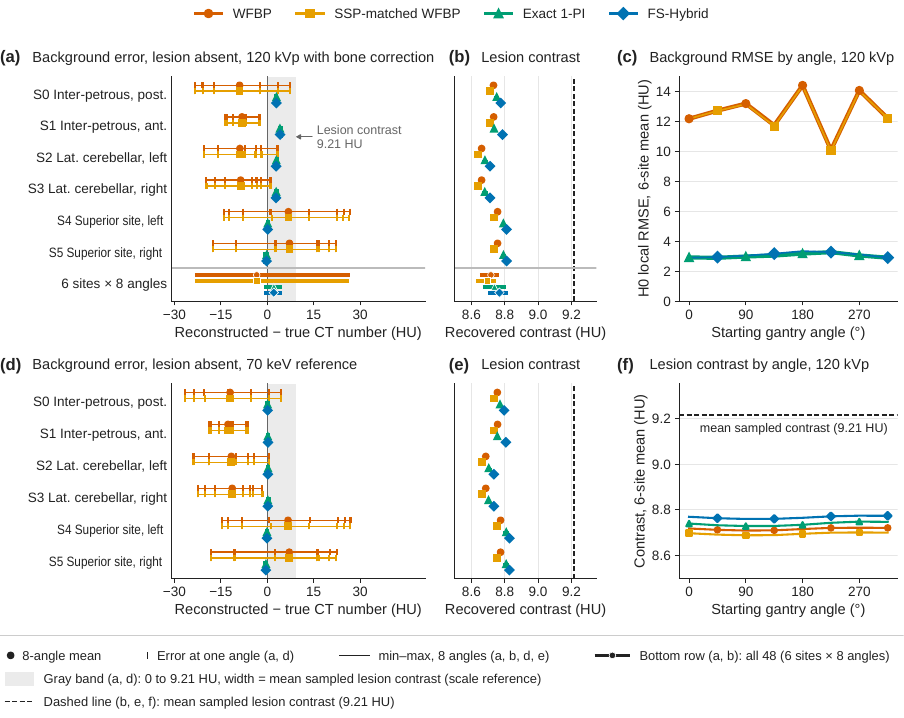}
\caption{Noiseless posterior fossa background error and lesion contrast ($6\text{ mm}$, $+10\text{ HU}$ target, $9.17^\circ$ half-cone angle). In (a, d), each short vertical tick marks the error at one starting angle averaged over the lesion-free target disk. At each site, symbols mark the mean and horizontal lines span the range over eight angles. The bottom rows of (a, b) cover all 48 site--angle combinations. Gray bands and dashed lines indicate the reference contrast in the voxelized phantom ($9.21\text{ HU}$). Panels (b, e, f) expand the contrast scale to $8.5$--$9.35\text{ HU}$. Panels (c, f) average $24\text{ mm}$ patch root-mean-square error (RMSE) and contrast, respectively, across six sites at each angle. Panels (d, e) use $70\text{ keV}$ and all others use $120\text{ kVp}$ with bone beam-hardening correction.}
\label{fig:bias}
\end{figure}

Figure~\ref{fig:bias}(a,b) and table~\ref{tab:signal} show that FS-Hybrid reduced posterior fossa background errors relative to WFBP with little change in lesion contrast.
For the $6\text{ mm}$, $+10\text{ HU}$ lesion, mean reconstructed contrast ranged from $8.70$ to $8.77\text{ HU}$ across the four methods, compared with $9.21\text{ HU}$ in the voxelized phantom.
With WFBP, the largest absolute background CT number error was approximately three times this recovered contrast.
Across the 48 strata, the range of background errors narrowed from $50.1\text{ HU}$ with WFBP to $5.6\text{ HU}$ with FS-Hybrid.
A similar pattern emerged for the $14\text{ mm}$ lesion at S0. Despite nearly identical contrast recovery, the mean CT number in the lesion core varied substantially more with tube starting angle for WFBP than for FS-Hybrid (supplementary section~S2.1).

\begin{table}[!t]
\caption{Noiseless posterior fossa contrast and background error. Targets were $6\text{ mm}$ (sampled truth $9.214\text{ HU}$) and $14\text{ mm}$ (sampled truth $19.314\text{ HU}$) in diameter.}
\label{tab:signal}
\centering
\renewcommand{\arraystretch}{1.1}
\begin{tabular}{@{}lccc@{}}
\toprule
 & \multicolumn{2}{c}{Physical contrast (HU)} & Lesion-free error at target (HU) \\
\cmidrule(lr){2-3}
Method & $6\text{ mm}$, $+10\text{ HU}$ & $14\text{ mm}$, $+20\text{ HU}$ & Minimum to maximum \\
\midrule
WFBP & 8.717 (94.6\%) & 18.884 (97.8\%) & $-23.4$ to $+26.7$ \\
SSP-matched WFBP & 8.696 (94.4\%) & 18.878 (97.7\%) & $-23.4$ to $+26.5$ \\
Exact 1-PI & 8.739 (94.9\%) & 18.894 (97.8\%) & $-0.9$ to $+4.6$ \\
FS-Hybrid & 8.768 (95.2\%) & 18.921 (98.0\%) & $-0.9$ to $+4.7$ \\
\bottomrule
\end{tabular}
\par\smallskip\footnotesize\raggedright
At $9.17^\circ$ and $120\text{ kVp}$ with bone beam-hardening correction, we averaged contrast over eight starting angles at six sites ($6\text{ mm}$) or S0 alone ($14\text{ mm}$). Parentheses give mean site-specific recovery fractions. Error ranges cover all 48 strata for the $6\text{ mm}$ target.
\end{table}

The large WFBP background errors persisted even when monochromatic $70\text{ keV}$ projections eliminated beam hardening (figure~\ref{fig:bias}(a,d)).
For FS-Hybrid and Exact 1-PI, however, the smaller residual errors at S0--S3 decreased substantially at $70\text{ keV}$, consistent with residual beam hardening at $120\text{ kVp}$.
Axial smoothing also had little effect on the WFBP errors. Matching the SSP of WFBP to that of Exact 1-PI changed the background error by less than $0.65\text{ HU}$ for either spectrum.
These findings suggest that beam hardening and differences in axial resolution were unlikely to be the main causes of the WFBP errors. Their persistence is consistent with the geometric approximations in WFBP.
Table~\STssp{} gives volume-level errors for both phantoms.

The WFBP artifacts were reproducible across implementations (figure~\SFwfbp{}).
Given the same noiseless $70\text{ keV}$ projections, our implementation and an adapted version of FreeCT\_wFBP produced posterior fossa artifacts of similar magnitude and spatial distribution.
At a starting angle of $0^\circ$, regional root-mean-square error (RMSE) ranged from $34.22$ to $34.73\text{ HU}$ across four FreeCT configurations, compared with $34.19\text{ HU}$ for our implementation.

Despite this close agreement at fixed settings, RMSE in our WFBP implementation varied with detector-row weighting and helical pitch (table~\STwfbp{}).
At a starting angle of $0^\circ$, increasing the fraction of detector rows given full weight ($Q$) from $0.3$ to $0.9$ raised RMSE from $20.17$ to $58.54\text{ HU}$.
Of the three pitches tested, the pitch used in the primary experiment ($1.0$) yielded the highest mean RMSE across eight starting angles ($28.81\text{ HU}$).

\subsubsection{Higher pooled NPW AUC and slightly lower mean within-stratum AUC}
\label{sec:res_detection}

Table~\ref{tab:primary} shows that FS-Hybrid yielded more stable NPW background scores and a higher pooled $d^{\prime}$ than WFBP across lesion locations and tube starting angles.
When both were held fixed, however, $d^{\prime}$ was higher with WFBP.
Because the two methods produced nearly identical mean lesion responses, this reversal primarily reflected differences in score variability.
In lesion-free images, for example, switching from WFBP to FS-Hybrid reduced the between-stratum variance of NPW scores from $9{,}289.0$ to $132.9\text{ HU}^2$ but increased the within-stratum variance from $118.6$ to $195.8\text{ HU}^2$.

\begin{figure}[!htbp]
\centering
\includegraphics[width=\linewidth,trim=0 165bp 0 0,clip]{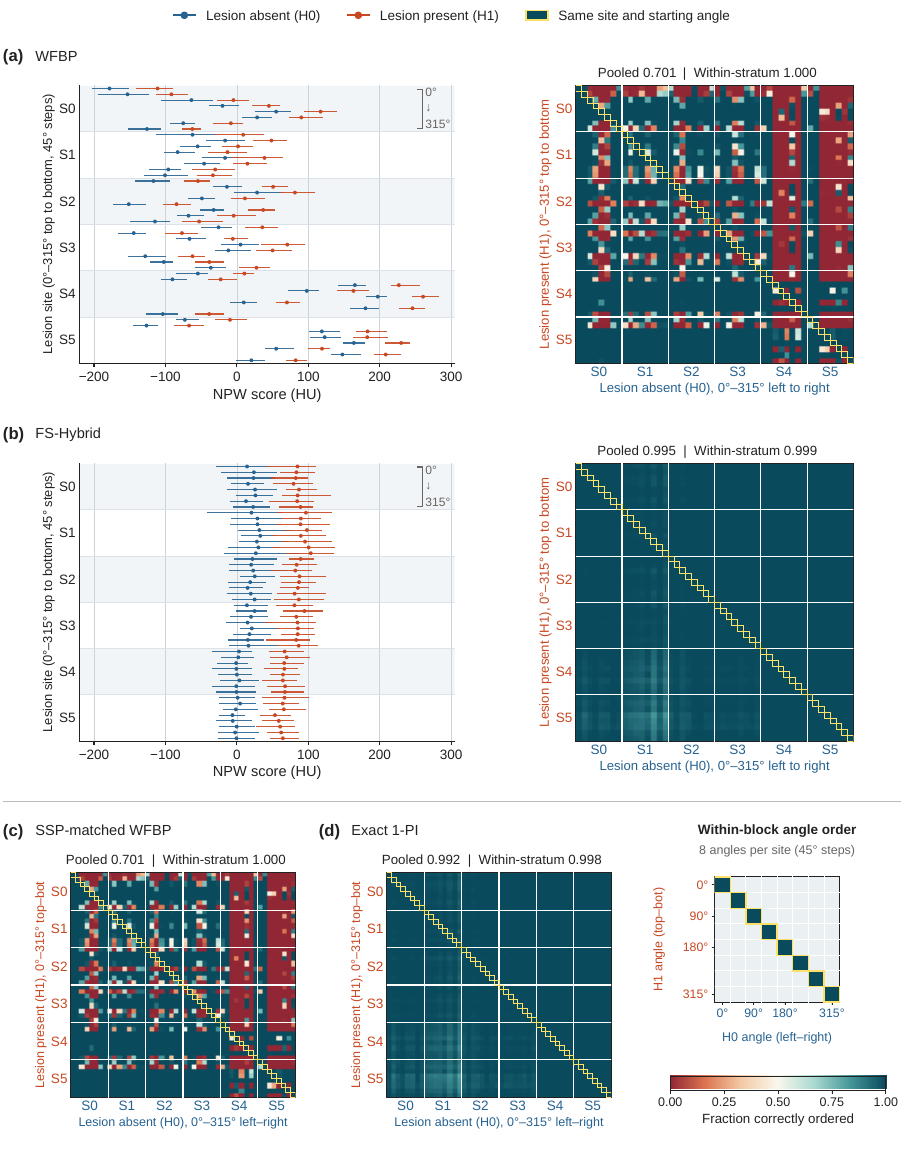}\par
\vspace{-2pt}\noindent\hfill\includegraphics[width=.285\linewidth,trim=310bp 9bp 0 512bp,clip]{auc-matrices}
\caption{NPW scores and pairwise ordering for (a) WFBP and (b) FS-Hybrid in Closed-Dome ($6\text{ mm}$, $+10\text{ HU}$). Dots and lines show the median and range of 32 scores per class. Matrix rows (H1) and columns (H0) follow sites S0--S5, each with starting angles from $0^\circ$ to $315^\circ$ in $45^\circ$ steps. Color shows the fraction of correctly ordered pairs. Yellow frames mark pairs matched by site and angle (figure~\ref{fig:design}).}
\label{fig:matrices}
\end{figure}

To assess whether background variation could outweigh the lesion signal, we examined the $2{,}256$ off-diagonal cells in figure~\ref{fig:matrices}. 
In these off-diagonal cells, the lesion-present and lesion-free images differed in lesion location, tube starting angle or both.
With WFBP, the lesion-free image was more likely to receive the higher NPW score in 682 of these cells ($M_{ij}<0.5$), compared with none for FS-Hybrid.
Across the full matrix, pooled NPW AUC increased from $0.701$ with WFBP to $0.995$ with FS-Hybrid.
The gain calculated from the unrounded AUCs was $+0.293$ ($95\%$ CI $[0.291, 0.296]$).
Using SSP-matched WFBP as the comparator gave a similar gain of $+0.294$ ($95\%$ CI $[0.291, 0.296]$, table~\STprimaryFull{}).
These intervals reflect variability across noise realizations for one posterior fossa phantom, six fixed lesion locations and eight fixed starting angles. Variability across individual anatomies was not assessed.

The advantage of FS-Hybrid persisted when either lesion location or starting angle alone was held fixed.
When we pooled across starting angles, AUC gains ranged from $+0.080$ to $+0.328$ across the six lesion locations (table~\STpersite{}).
Pooling across locations at each of the eight starting angles yielded gains ranging from $+0.170$ at $0^\circ$ to $+0.341$ at $180^\circ$.

When both location and starting angle were held fixed, WFBP had a slightly higher mean within-stratum AUC.
In the yellow-framed diagonal cells of figure~\ref{fig:matrices}, empirical NPW AUC reached unity in 45 of 48 strata with WFBP and 34 of 48 with FS-Hybrid.
With both methods near this ceiling, AUC was relatively insensitive to differences in local detectability. The mean within-stratum AUC difference (FS-Hybrid minus WFBP) was $-0.0008$ ($95\%$ CI $[-0.0016, -0.0002]$).
Table~\STprimaryFull{} gives the paired differences for all three observers.

\begin{table}[!htbp]
\caption{NPW scores and detection of the $6\text{ mm}$, $+10\text{ HU}$ lesion in Closed-Dome.}
\label{tab:primary}
\centering
\fontsize{8}{10}\selectfont
\setlength{\tabcolsep}{1pt}
\begin{tabular*}{\linewidth}{@{\extracolsep{\fill}}lcccc@{}}
\toprule
Quantity & WFBP & SSP-matched WFBP & Exact 1-PI & FS-Hybrid \\
\midrule
Lesion response (HU)\,$\uparrow$ & 64.0 & 63.8 & 64.6 & 64.7 \\
H0 variance between strata ($\text{HU}^2$)\,$\downarrow$ & 9,289.0 & 9,246.1 & 133.5 & 132.9 \\
H0 variance within strata ($\text{HU}^2$)\,$\downarrow$ & 118.6 & 107.1 & 231.6 & 195.8 \\
\midrule
Pooled AUC\,$\uparrow$ & 0.701 [0.699, 0.704] & 0.701 [0.698, 0.703] & 0.992 [0.990, 0.994] & 0.995 [0.993, 0.996] \\
Mean within-stratum AUC\,$\uparrow$ & 1.000 [1.000, 1.000] & 1.000 [1.000, 1.000] & 0.998 [0.996, 0.999] & 0.999 [0.998, 1.000] \\
\midrule
Pooled $d^{\prime}$\,$\uparrow$ & 0.67 [0.66, 0.68] & 0.67 [0.66, 0.68] & 3.42 [3.32, 3.52] & 3.59 [3.50, 3.70] \\
Within-stratum $d^{\prime}$\,$\uparrow$ & 5.90 [5.82, 6.18] & 6.19 [6.11, 6.48] & 4.31 [4.24, 4.53] & 4.69 [4.62, 4.92] \\
\bottomrule
\end{tabular*}
\par\smallskip\footnotesize\raggedright
Arrows indicate whether higher ($\uparrow$) or lower ($\downarrow$) values favor detection, all else equal. Response is the mean noisy H1 $-$ H0 score difference. Between-stratum variance accounts for finite sampling and 256 H0 scans shared across six sites (section~\SSvariance{}). Both AUC and $d^{\prime}$ use $1{,}536$ scores per class across 48 strata. AUCs of $1.000$ include rounded values. Differences were calculated before rounding.
Brackets give $95\%$ percentile CIs from $5{,}000$ paired bootstrap replicates. For within-stratum $d^{\prime}$, bootstrap means exceeded the point estimates by about $1.6\%$ (supplementary section~S3.2).
\end{table}

\subsection{Physical mechanisms of detection gains}

\subsubsection{Opposing effects of the mean image and noise}
\label{sec:res_exchange}
The mean--noise exchange revealed opposing effects of the mean image and noise on pooled NPW detection performance, as shown in table~\ref{tab:exchange}. With WFBP noise held fixed, replacing the WFBP mean image with the FS-Hybrid mean increased AUC by $0.298$ ($95\%$ CI $[0.295, 0.300]$), yielding the highest pooled AUC of $0.999$.
Holding the FS-Hybrid mean image fixed and replacing WFBP noise with FS-Hybrid noise lowered AUC from $0.999$ to $0.995$ (difference $-0.004$, $95\%$ CI $[-0.006, -0.003]$).
With the WFBP mean image, the same noise substitution produced a smaller decrease, from $0.701$ to $0.699$ (difference $-0.002$, $95\%$ CI $[-0.002, -0.001]$, table~\STexchangeFull{}).

\begin{table}[!htbp]
\caption{Pooled NPW AUC in the mean--noise exchange and the background offset analysis ($6\text{ mm}$, $+10\text{ HU}$ lesion, $9.17^\circ$).}
\label{tab:exchange}
\centering
\small
\begin{tabular*}{\linewidth}{@{\extracolsep{\fill}}llcc@{}}
\toprule
Mean image & Noise & Closed-Dome & FORBILD\\
\midrule
WFBP & WFBP & 0.701 & 0.729\\
WFBP & FS-Hybrid & 0.699 & 0.727\\
FS-Hybrid & WFBP & 0.999 & 0.996\\
FS-Hybrid & FS-Hybrid & 0.995 & 0.979\\
\midrule
\makecell[l]{WFBP with FS-Hybrid\\background offset} & WFBP & 0.999 & 0.995\\
\bottomrule
\end{tabular*}
\par\smallskip\footnotesize\raggedright
Table~\STexchangeFull{} gives $95\%$ CIs for the bias-corrected exchange estimates and table~\STcounterfactualFull{} those for the background offset analysis, which was not bias-corrected.
\end{table}

\subsubsection{Background stabilization accounts for the pooled AUC gain}
\label{sec:res_offset}
The background offset analysis provided further evidence that FS-Hybrid improved pooled NPW AUC primarily by stabilizing background scores across strata.
As table~\ref{tab:exchange} shows, replacing only the WFBP background offset with that of FS-Hybrid produced nearly the same gain as replacing the entire mean image.
In Closed-Dome, replacing the offset alone raised AUC from $0.701$ to $0.999$ while preserving the WFBP lesion signal and noise. This AUC slightly exceeded the $0.995$ obtained with the original FS-Hybrid scores.

Conversely, the pooled NPW AUC advantage of FS-Hybrid over WFBP disappeared in both phantoms when we removed each method's background offset within each stratum.
As supplementary table~\STcounterfactualFull{} shows, the two methods yielded nearly identical AUCs in Closed-Dome ($1.000$ for WFBP and $0.999$ for FS-Hybrid), whereas WFBP yielded a higher AUC in FORBILD ($0.995$ versus $0.979$).

\FloatBarrier
\subsubsection{Increased lesion-scale noise and reduced within-stratum detectability}
\label{sec:res_noise}
As table~\ref{tab:primary} shows, FS-Hybrid and WFBP yielded nearly identical mean lesion responses, but greater lesion-scale noise with FS-Hybrid reduced within-stratum NPW detectability.
Within-stratum $d^{\prime}$ fell from $5.90$ with WFBP to $4.69$ with FS-Hybrid (ratio $0.794$, $95\%$ CI $[0.779, 0.811]$, supplementary table~\STdprime{}).

The increase in score variability was much larger than the change in pixel noise would suggest.
In the Closed-Dome posterior fossa, local pixel SD was only $1.3\%$ higher with FS-Hybrid than with WFBP (ratio $1.013$), yet the within-stratum variance of lesion-absent NPW scores was about $65\%$ higher, as shown in supplementary table~\STsdmatchFull{}.
Even after matching local pixel SD, this variance remained about $60\%$ higher with FS-Hybrid.

\begin{figure}[!htbp]
\centering
\includegraphics[width=\textwidth]{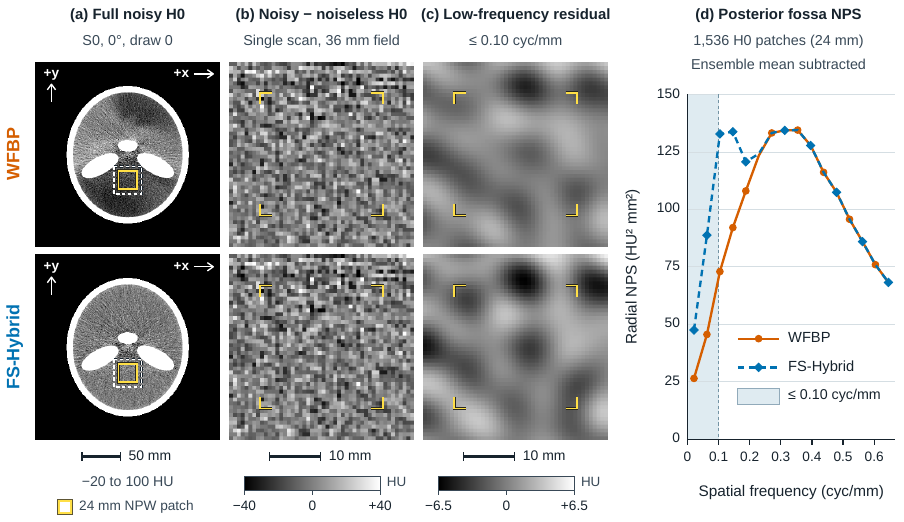}
\caption{Posterior fossa noise in wide-cone Closed-Dome scans. (a) In one paired H0 scan at $z=-10.125\text{ mm}$, the yellow and dashed white squares mark the NPW patch and the $36\text{ mm}$ field in (b, c), respectively. (b) Each residual is the noisy H0 slice minus its noiseless counterpart. (c) Low-pass-filtered residuals ($\le 0.10\text{ cyc/mm}$, section~\SSnoise{}) on a shared $\pm6.5\text{ HU}$ scale. (d) For the radial NPS ($1{,}536$ H0 patches per method from 256 shared scans), we subtracted the ensemble mean within each stratum instead of the noiseless reference used in (b, c).}
\label{fig:noise}
\end{figure}

Figure~\ref{fig:noise} shows how the spatial distribution of noise differed between the two methods.
The unfiltered residuals looked similar in panel (b), but low-pass filtering revealed larger fluctuations with FS-Hybrid in panel (c).
The spectra in panel (d) show greater noise power at low frequencies, where fluctuations can affect many pixels in the NPW disk together.
In the split-half analysis reported in supplementary table~\STsdmatchFull{}, noise power up to $0.10\text{ cyc/mm}$ was $1.87$ times as high with FS-Hybrid as with WFBP before pixel SD matching.

FS-Hybrid shared this low-frequency band with Exact 1-PI but retained the high frequencies of WFBP.
As table~\ref{tab:primary} shows, the within-stratum variance of lesion-absent NPW scores was $15.5\%$ lower with FS-Hybrid than with Exact 1-PI ($195.8$ versus $231.6\text{ HU}^2$).
For these two methods, the difference in pooled AUC depended on the observer. Supplementary table~\STprimaryFull{} shows similar AUCs for NPW ($0.995$ versus $0.992$) but a larger difference for NPWE ($0.909$ versus $0.840$).

\subsection{Dependence on observer and imaging conditions}
\label{sec:res_general}
\subsubsection{Observer sensitivity to background variation}
\label{sec:res_observers}
\begin{figure}[!htbp]
\centering
\includegraphics[width=\textwidth]{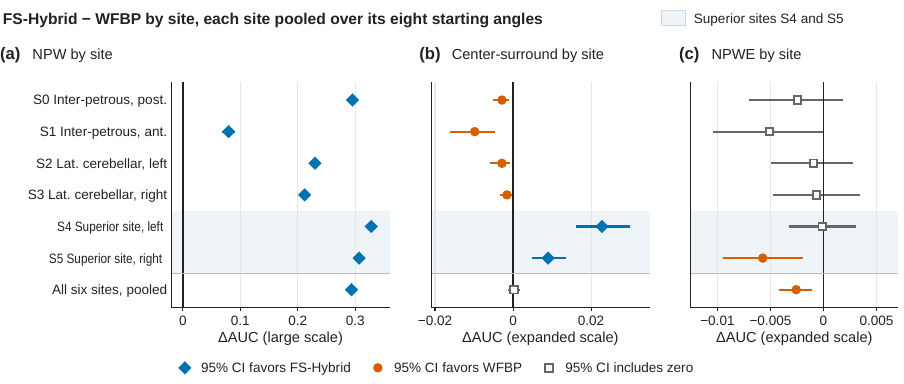}
\caption{Pooled AUC differences (FS-Hybrid $-$ WFBP) by posterior fossa site and observer ($6\text{ mm}$, $+10\text{ HU}$ lesion, $9.17^\circ$). Each site pools eight starting angles. \emph{All six sites, pooled} also includes cross-site pairs. Horizontal scales differ across panels. Bars show paired $95\%$ percentile CIs, some smaller than the symbols. Symbol shape and color indicate which method the CI favors or whether it includes zero.}
\label{fig:detection}
\end{figure}

As figure~\ref{fig:detection} shows, the pooled AUC advantage of FS-Hybrid over WFBP seen with NPW largely disappeared when the observer estimated the background locally or attenuated low spatial frequencies.
For the center-surround observer, pooled AUC rounded to $0.996$ with both methods (FS-Hybrid minus WFBP, $+0.0002$, $95\%$ CI $[-0.001, +0.002]$).
This near-zero difference across all six sites masked a reversal in the site-specific comparisons shown in panel (b).
WFBP yielded higher AUCs at S0--S3 (differences of $-0.010$ to $-0.002$), whereas FS-Hybrid yielded higher AUCs at S4 and S5 ($+0.023$ and $+0.009$, respectively).
As supplementary table~\STpersite{} shows, S4 and S5 were also the sites where noiseless H0 center-surround scores with WFBP varied most across starting angles.

For NPWE, pooled AUC was slightly lower with FS-Hybrid than with WFBP ($0.909$ versus $0.911$). The difference calculated from unrounded AUCs was $-0.003$ ($95\%$ CI $[-0.004, -0.001]$).
The gap widened when we compared FS-Hybrid with SSP-matched WFBP ($0.909$ versus $0.921$, difference $-0.012$, $95\%$ CI $[-0.014, -0.010]$).
Supplementary tables~\STprimaryFull{} and~\STtransferFull{} show that the FS-Hybrid minus SSP-matched WFBP difference ranged from $-0.017$ to $-0.012$ across the four datasets for the $6\text{ mm}$, $+10\text{ HU}$ lesion. All four $95\%$ CIs favored SSP-matched WFBP.

\subsubsection{Persistence of the detection gain in a second phantom}
\label{sec:res_forbild}
Table~\ref{tab:transfer}(A) shows that the pooled AUC advantage of FS-Hybrid over WFBP extended to the two orbital skull-base sites in FORBILD, but only for the NPW observer.
Pooled NPW AUC rose from $0.729$ with WFBP to $0.979$ with FS-Hybrid, a gain of $0.250$ as shown in supplementary figure~\SFtransfer{}(a).
As in the posterior fossa, replacing only the WFBP background offset with the FS-Hybrid offset raised pooled AUC to $0.995$, as shown in table~\ref{tab:exchange}.
This value exceeded that of FS-Hybrid by $0.016$ ($95\%$ CI $[0.011, 0.022]$, supplementary table~\STcounterfactualFull{}).

When lesion location and tube starting angle were held fixed, WFBP outperformed FS-Hybrid in both phantoms.
As supplementary table~\STdprime{} shows, within-stratum NPW $d^{\prime}$ fell from $3.77$ with WFBP to $2.95$ with FS-Hybrid in FORBILD and from $5.90$ to $4.69$ in Closed-Dome.
In Closed-Dome, mean within-stratum NPW AUC was near unity for both methods.
In FORBILD, however, it fell from $0.995$ with WFBP to $0.979$ with FS-Hybrid (difference before rounding, $-0.017$, $95\%$ CI $[-0.023, -0.011]$, supplementary table~\STtransferFull{}).

With the other two observers, pooling scores across sites and starting angles did not reveal an advantage for FS-Hybrid in FORBILD.
For the center-surround observer, pooled AUC favored WFBP (FS-Hybrid minus WFBP, $-0.027$, $95\%$ CI $[-0.035, -0.020]$).
For NPWE, the difference was small and its confidence interval included zero ($-0.003$, $95\%$ CI $[-0.007, +0.002]$).

\begin{table}[!htbp]
\caption{Pooled AUC differences (FS-Hybrid $-$ WFBP) for the $6\text{ mm}$, $+10\text{ HU}$ lesion.}
\label{tab:transfer}
\centering
\setlength{\tabcolsep}{3pt}
\fontsize{8}{10}\selectfont
\begin{tabular*}{\linewidth}{@{\extracolsep{\fill}}lccc@{}}
\toprule
Dataset and acquisition & NPW & Center-surround & NPWE \\
\midrule
\multicolumn{4}{@{}l}{\textit{Part A. FORBILD orbital skull base (F0, F1; 16 strata)}} \\
\addlinespace[2pt]
320 rows, $9.17^\circ$ (wide cone) & \makecell{$+0.250$\\{}[$0.242$, $0.256$]} & \makecell{$-0.027$\\{}[$-0.035$, $-0.020$]} & \makecell{$-0.003$\\{}[$-0.007$, $0.002$]} \\
\midrule
\multicolumn{4}{@{}l}{\textit{Part B. Closed-Dome matched sites S0 and S2 (16 strata per geometry)}} \\
\addlinespace[2pt]
320 rows, $9.17^\circ$ (wide cone) & \makecell{$+0.267$\\{}[$0.262$, $0.271$]} & \makecell{$-0.003$\\{}[$-0.005$, $-0.001$]} & \makecell{$-0.001$\\{}[$-0.004$, $0.002$]} \\[2.5pt]
64 rows, $1.85^\circ$ (narrow cone) & \makecell{$+0.002$\\{}[$0.0007$, $0.004$]} & \makecell{$-0.004$\\{}[$-0.007$, $-0.002$]} & \makecell{$-0.006$\\{}[$-0.009$, $-0.002$]} \\[2.5pt]
320 rows, $1.85^\circ$ (fivefold distance) & \makecell{$+0.004$\\{}[$0.002$, $0.006$]} & \makecell{$-0.003$\\{}[$-0.004$, $-0.001$]} & \makecell{$-0.006$\\{}[$-0.008$, $-0.003$]} \\
\bottomrule
\end{tabular*}
\par\smallskip\footnotesize\raggedright
Part A tests anatomical transfer. Compare half-cone angles only within part B, where the wide-cone subset was selected to match the two narrow-cone controls. Brackets show $95\%$ percentile CIs from $5{,}000$ paired bootstrap replicates. Table~\STtransferFull{} gives absolute AUCs and acquisition details.
\end{table}

\subsubsection{Reduced detection gains at smaller cone angles}
\label{sec:res_cone}
Table~\ref{tab:transfer}(B) shows that the pooled NPW AUC advantage of FS-Hybrid over WFBP nearly disappeared in both narrow-cone configurations at the matched Closed-Dome sites S0 and S2.
The smaller gap coincided with more stable WFBP background scores, as shown in supplementary table~\STtransferFull{}(B).
In lesion-free WFBP images, the between-stratum variance of NPW scores was $4{,}986\text{ HU}^2$ at a half-cone angle of $9.17^\circ$.
At $1.85^\circ$, it fell to $130\text{ HU}^2$ with 64 detector rows and $184\text{ HU}^2$ with 320 rows at fivefold distance.

With less background variation, pooled NPW AUC for WFBP rose from $0.732$ at $9.17^\circ$ to $0.997$ with 64 rows and $0.996$ at fivefold distance.
For FS-Hybrid, pooled NPW AUC remained between $0.999$ and $1.000$ across all three configurations.
The FS-Hybrid advantage thus narrowed from $0.267$ to $0.002$ and $0.004$, respectively.
In both narrow-cone configurations, the center-surround observer and NPWE yielded slightly higher pooled AUCs with WFBP than with FS-Hybrid.

\subsubsection{Greater dependence on lesion contrast than on lesion size}
\label{sec:res_factorial}
Table~\ref{tab:factorial_main} shows that, over the ranges tested, the NPW AUC advantage of FS-Hybrid over WFBP narrowed more with increasing lesion contrast than with increasing diameter.
FS-Hybrid yielded a higher pooled NPW AUC at both S0 and S2 for all four combinations of diameter and contrast.
The mean AUC for FS-Hybrid across the two sites stayed between $0.999$ and $1.000$, so the gap narrowed almost entirely because WFBP AUC increased.
For the $6\text{ mm}$, $+10\text{ HU}$ lesion, mean WFBP AUC was $0.737$. It rose to $0.904$ when only contrast increased to $+20\text{ HU}$ and to $0.757$ when only diameter increased to $14\text{ mm}$.

The main effects in supplementary table~\STfactorial{}(A) show the same pattern across all four combinations.
Doubling contrast reduced the FS-Hybrid advantage by $0.164$ on average across the two diameters ($95\%$ CI for the change $[-0.168, -0.161]$).
Increasing diameter from $6$ to $14\text{ mm}$ reduced it by $0.017$ on average across the two contrast levels ($95\%$ CI for the change $[-0.021, -0.014]$).
The estimated interaction between diameter and contrast was small and its confidence interval included zero ($+0.004$, $95\%$ CI $[-0.003, +0.010]$).

\begin{table}[!htbp]
\caption{$2\times2$ lesion factorial in Closed-Dome ($9.17^\circ$, $120\text{ kVp}$ with bone beam-hardening correction).}
\label{tab:factorial_main}
\centering
\setlength{\tabcolsep}{3pt}
\renewcommand{\arraystretch}{1.1}
\fontsize{8}{10}\selectfont
\begin{tabular*}{\linewidth}{@{\extracolsep{\fill}}ccccc@{}}
\toprule
Diameter (mm) & Contrast (HU) & WFBP NPW AUC & FS-Hybrid NPW AUC & FS-Hybrid $-$ WFBP [95\% CI] \\
\midrule
6 & $+10$ & 0.737 & 0.999 & $+0.263$ [$0.258$, $0.267$] \\
6 & $+20$ & 0.904 & 1.000 & $+0.096$ [$0.093$, $0.100$] \\
14 & $+10$ & 0.757 & 1.000 & $+0.243$ [$0.241$, $0.245$] \\
14 & $+20$ & 0.919 & 1.000 & $+0.081$ [$0.078$, $0.083$] \\
\bottomrule
\end{tabular*}
\par\smallskip\footnotesize\raggedright
NPW AUCs average the site-specific pooled AUCs at S0 and S2 (eight starting angles each). The joint bootstrap gives percentile CIs for the differences ($5{,}000$ replicates). Table~\STfactorial{} gives main effects, interaction and results by site.
\end{table}

\setlength{\parskip}{2.5pt plus 0.5pt minus 0.5pt}
\section{Discussion}
\subsection{Interpretation of task-based image quality}
FS-Hybrid made NPW scores more comparable across backgrounds without improving local lesion discrimination. At a fixed site and starting angle, a common background offset shifts lesion-present and lesion-absent scores equally. Across backgrounds, a lesion on a dark band can score below normal brain elsewhere. Stabilizing brain CT numbers can reduce such reversals even if noise makes the lesion harder to distinguish locally.

The two-center example of \citet[figure~1, scenario~2]{janes2009covariates} illustrates how pooling can lower AUC even when discrimination is the same in both centers.
Task-based studies in CT have characterized noise and detectability \citep{samei2019aapm,verdun2015image,vaishnav2014objective} and assessed how metal artifact reduction affects low-contrast detection in phantoms \citep{vaishnav2020mar,fong2025mar}.
Our framework builds on these studies by comparing the same observer scores across and within strata. This comparison shows whether a gain in pooled AUC persists when lesion location and tube starting angle are held fixed.

In the posterior fossa, a more stable background best explained the gain in pooled NPW AUC.
A stronger lesion signal was unlikely to explain the gain because all four methods recovered nearly the same contrast (table~\ref{tab:signal}). Matching the SSP of WFBP to that of Exact 1-PI barely changed pooled AUC, arguing against axial smoothing as the main explanation (table~\ref{tab:primary}).
The mean--noise exchange traced the gain to the mean image. As table~\ref{tab:exchange} shows, substituting FS-Hybrid noise for WFBP noise lowered AUC with either mean image.
Replacing only the WFBP background offset with that of FS-Hybrid yielded nearly the same gain as replacing the entire mean image. Conversely, removing each method's own offset eliminated the FS-Hybrid advantage (supplementary table~\STcounterfactualFull{}).

Lesion contrast, the contrast-to-noise ratio (CNR) and pixel SD each capture only part of the trade-off between background stability and local discrimination.
Subtracting H0 from H1 to measure contrast cancels the background offset that can reverse score rankings across strata.
CNR depends on where the background is sampled. For the $14\text{ mm}$ lesion at S0, mean CNR was nearly three times as high with FS-Hybrid as with WFBP when the reference was a three-dimensional shell ($1.63$ versus $0.56$). With an in-plane ring, both means rounded to $1.38$, as shown in supplementary table~\STcnr{}.
Pixel SD combines noise power across spatial frequencies and can therefore obscure excess noise at the scale of the lesion (figure~\ref{fig:noise}).

The choice of background reference also has implications for the clinical interpretation of model-observer studies. In assessing subtle attenuation changes on non-contrast head CT, radiologists may draw on both the expected appearance of normal brain tissue and the contrast with surrounding structures. Regional assessments such as the posterior circulation Alberta Stroke Program Early CT Score (pc-ASPECTS) require readers to identify abnormal attenuation in predefined anatomical regions.
In our simulations, the largest absolute WFBP background error was approximately three times the mean contrast recovered by WFBP for the $6\text{ mm}$ lesion, as shown in table~\ref{tab:signal}.
Errors of this magnitude could complicate the visual assessment of subtle attenuation changes, particularly in the posterior fossa, where interobserver agreement is limited \citep{kniep2020posterior,zhang2024agreement}.

The three model observers illustrate why the choice of background reference matters. The pooled AUC advantage of FS-Hybrid was largest for NPW, which used a fixed reference for brain tissue, and largely disappeared when the observer estimated the background locally or attenuated low spatial frequencies.
We chose NPW for its sensitivity to background offsets. The gain in pooled NPW AUC alone cannot establish whether FS-Hybrid improves detection by human readers.
Reader studies could test how radiologists weigh expected brain attenuation against local contrast when judging subtle lesions.

\subsection{Physical mechanisms underlying lesion detectability}
At wide cone angles, oblique rays traverse bone above and below the reconstructed slice. The approximate treatment of these rays by WFBP plausibly explains why background errors persisted with monochromatic projections and SSP matching. Exact 1-PI treats oblique rays more accurately but uses fewer redundant rays. Using its low frequencies in FS-Hybrid may therefore improve background accuracy at the cost of more noise in that band.
By retaining the high-frequency components of WFBP, FS-Hybrid achieved nearly the same background stability as Exact 1-PI with a lower within-stratum variance of lesion-absent NPW scores, as shown in table~\ref{tab:primary}.
Supplementary table~\STprimaryFull{} shows that FS-Hybrid and Exact 1-PI yielded similar pooled NPW AUCs, whereas FS-Hybrid had a higher pooled AUC for NPWE. The eye filter attenuates the low frequencies common to these two methods, which may make differences at higher frequencies more apparent.

The magnitude of the detection advantage depended strongly on acquisition geometry. At matched posterior fossa sites, FS-Hybrid improved the pooled AUC of the fixed-reference observer by $0.267$ in the wide-cone configuration. This gain fell to $0.002$ and $0.004$ in the two narrow-cone configurations, despite their different detector sampling and table feeds. The accompanying reduction in WFBP background variation suggests that the benefit of frequency splitting depends on the extent to which cone-beam artifacts disrupt the consistency of background CT numbers. These findings illustrate how the proposed framework can identify the acquisition conditions under which improved reconstruction accuracy translates into a measurable gain in lesion detectability.

The mean--noise exchange showed that the effect of noise on pooled NPW AUC depended on the underlying mean image.
In the posterior fossa, substituting FS-Hybrid noise for WFBP noise reduced AUC more with the FS-Hybrid mean image than with the WFBP mean image, as shown in supplementary table~\STexchangeFull{}.
This interaction prevents a unique division of the pooled AUC gain into additive contributions from the mean image and noise.
Because we exchanged entire noise residuals, we could not determine how much of the AUC loss arose from low-frequency noise alone.

Increasing lesion contrast reduced the gain more than increasing diameter did. A larger NPW disk scales uniform lesion and background contributions proportionally, whereas higher contrast strengthens only the lesion signal.

The pooled AUC advantage of FS-Hybrid over WFBP in the posterior fossa depended on the observer's sensitivity to background offsets. Neither the center-surround observer nor NPWE showed a clear pooled advantage for FS-Hybrid.
The center-surround template cancels an offset common to the disk and ring, but an artifact can affect the two regions unequally.
As figure~\ref{fig:detection}(b) and supplementary table~\STpersite{} show, the near-zero pooled AUC difference masked opposite patterns across sites. WFBP performed better at S0--S3 and FS-Hybrid at S4 and S5.

NPWE attenuates low spatial frequencies. In the primary dataset, its within-stratum $d^{\prime}$ was slightly lower with FS-Hybrid than with WFBP (ratio $0.988$, $95\%$ CI $[0.982, 0.995]$, supplementary table~\STdprime{}).
For the primary lesion, pooled NPWE AUC was numerically higher with WFBP in all four datasets, although the confidence interval for the difference included zero in FORBILD.
After SSP matching, all four confidence intervals favored SSP-matched WFBP over FS-Hybrid (supplementary tables~\STprimaryFull{} and~\STtransferFull{}).
Because we performed the mean--noise exchange only for NPW, the relative contributions of the mean image and noise remain unknown for the other two observers.

\subsection{Implications for CT reconstruction development and evaluation}
Comparisons of artifact corrections should report the observer's background reference. For example, \citet[ROI steps 4--8]{poludniowski2025spatial} subtract a background estimate on each slice. Our fixed brain reference retains local offsets. Applying each correction to the same scans across sites and starting angles permits both pooled and matched comparisons.

A frequency cutoff chosen solely to maximize pooled AUC may favor background stability at the expense of local discrimination.
In the present lesion detection study, we used a single FS-Hybrid transition band from $0.10$ to $0.20\text{ cyc/mm}$ (section~\ref{sec:recon}).
A future comparison of alternative bands could test whether a higher pooled AUC also translates into better lesion discrimination at matched lesion locations and tube starting angles.
When AUC approaches unity, the NPS identifies the frequencies at which noise increases, while within-stratum score variance and $\dprime$ indicate how strongly those fluctuations affect the detection task.

Whether accurate helical methods using redundant rays \citep{heuscher2004redundant,kohler2006radon,schondube2009accurate} can match the highest pooled NPW AUC, obtained by combining the FS-Hybrid mean with WFBP noise, remains open.

\subsection{Limitations}
\label{sec:limitations}
The posterior fossa experiment used a single skull geometry with homogeneous brain tissue, while the FORBILD experiment examined the orbital skull base.
Model observers assessed positive-contrast spheres of known location, size and shape on a single slice.
Whether the pooled AUC gain for the fixed-reference observer extends to human readers searching across slices for subtle ischemic hypoattenuation remains unknown.
Focal artifacts could mimic such changes. As supplementary figure~\SFforbildFocal{} shows, both Exact 1-PI and FS-Hybrid produced focal hypoattenuation in homogeneous tissue on a different FORBILD slice from the one used for lesion scoring.

The detection gain with FS-Hybrid may be smaller under other acquisition and reconstruction settings.
We chose a wide cone to accentuate cone-beam effects. WFBP error varied with detector-row weighting, and the primary pitch yielded the largest mean posterior fossa RMSE of the three pitches tested (supplementary table~\STwfbp{}).
Differences in fan angle, table feed and noise prevented us from isolating the effect of cone angle.
SSP matching left a small difference in axial resolution (supplementary table~\STssp{}).
The simulation also assumed uniform effective filtration and omitted effects such as scatter, focal-spot blur and motion.

The NPS showed greater low-frequency noise power with FS-Hybrid, but the small posterior fossa patches limited our ability to identify which frequencies contributed most (supplementary section~\SSnoise{}).
Even after local pixel SD matching, the within-stratum variance of lesion-absent NPW scores remained higher with FS-Hybrid than with WFBP (supplementary table~\STsdmatchFull{}).
We could not determine how much of this excess arose from noise covariance between pixels and how much from differences in noise variance across pixels.

\section{Conclusion}
We developed a task-based evaluation framework that relates low-contrast lesion detectability to lesion contrast, background stability and lesion-scale noise in wide-cone helical head CT.
The framework distinguishes gains in local lesion discrimination from those due to more stable background CT numbers across lesion sites and tube starting angles.

In simulated posterior fossa imaging, frequency-split reconstruction improved detection across anatomical locations and tube starting angles for a fixed-reference NPW observer despite increased lesion-scale noise.
This gain arose primarily from greater background stability. At matched sites and starting angles, however, WFBP provided better local lesion discrimination, as reflected in its higher within-stratum $d^{\prime}$.

These findings demonstrate that improvements in lesion detectability can arise from different physical mechanisms with distinct implications for reconstruction optimization. The proposed framework enables these mechanisms to be evaluated separately, providing a quantitative basis for developing reconstruction methods that balance artifact suppression against the preservation of low-contrast lesion detectability.

\setlength{\parskip}{0pt plus 1pt}
\ack{\noindent\textbf{Use of AI-assisted tools}\par
The authors established and directed the research workflow, from the formulation of the scientific questions and critical review of the literature to the development of the task-based evaluation framework. They selected the reconstruction methods, designed the simulation experiments, established the statistical analysis and validation procedures, and led the implementation and verification of the computational methods. The authors interpreted the results, critically examined competing physical explanations, and prepared the initial manuscript outline and draft.

Within this author-developed workflow, Claude Code, OpenAI Codex and Google Gemini assisted with literature searches and comparative analysis of published studies, the implementation and comparison of baseline methods, code development, and numerical consistency checks. The authors used these comparisons to identify which elements of this work overlap with or differ from prior work and to clarify what the present study added. During manuscript preparation and revision, the authors also used these tools to flag gaps between claims and supporting evidence, refine the language, revise individual passages, and adjust the layout of figures and tables.

The authors reviewed the relevant literature, checked the computational implementations and key numerical results, and independently assessed the scientific validity of the suggestions received. All scientific decisions, interpretations and conclusions remained under the authors’ direction. The authors take full responsibility for the accuracy and integrity of the work.}

\funding{This work was conducted within the M\textsuperscript{2}OLIE Research Campus and funded by the German Federal Ministry of Research, Technology and Space (BMFTR) under the programme ``Forschungscampus -- Public-Private Partnership for Innovation'' (grant no.~13GW0747A).}

\roles{Zeyu Yang: Conceptualization, Methodology, Software, Validation, Formal Analysis, Investigation, Visualization, Writing -- Original Draft, Writing -- Review \& Editing. Yipeng Sun: Methodology, Software (diffct differentiable CT operator support for two-pass BHC), Writing -- Review \& Editing. Qizhe Xu: Conceptualization, Writing -- Review \& Editing. Hexu Liu: Conceptualization, Writing -- Review \& Editing. Frank G. Z\"ollner: Supervision, Project Administration, Funding Acquisition, Writing -- Review \& Editing.}

\data{The model observer scores and summary data that support the findings of this study are openly available at \url{https://github.com/musetee/prism-ct}, together with the simulation and reconstruction code and analysis scripts.}

\section*{Conflict of interest}
The authors declare no competing financial or non-financial interests.

\section*{Ethics statement}
This study uses exclusively synthetic mathematical phantoms and analytical X-ray physics simulations; no human subjects, patient data, or animal experiments were involved, and institutional review board approval was not required.

\suppdata{The supplementary data contain the phantom definitions and lesion sites, numerical accuracy checks, observer, variance and noise-power definitions, image galleries for both phantoms, and detailed results by observer, site, geometry, lesion size and contrast, including the mean--noise exchange and background offset analysis, WFBP verification, scan counts, terminology and additional pairing matrices (tables~\STphantoms{}--\STterms{}, figures~\SFsites{}--\SFpairs{}).}

{\small
\setlength{\bibsep}{1.5pt plus 0.5pt minus 0.5pt}

\input{main.bbl}
}

\end{document}

\articletype{Supplementary data}

\title{Supplementary data: A task-based framework for evaluating low-contrast lesion detectability in simulated wide-cone helical head CT}

\pmbauthors

\begin{figure}[!ht]
\centering
\includegraphics[width=\linewidth,trim=0 0 0 390bp,clip]{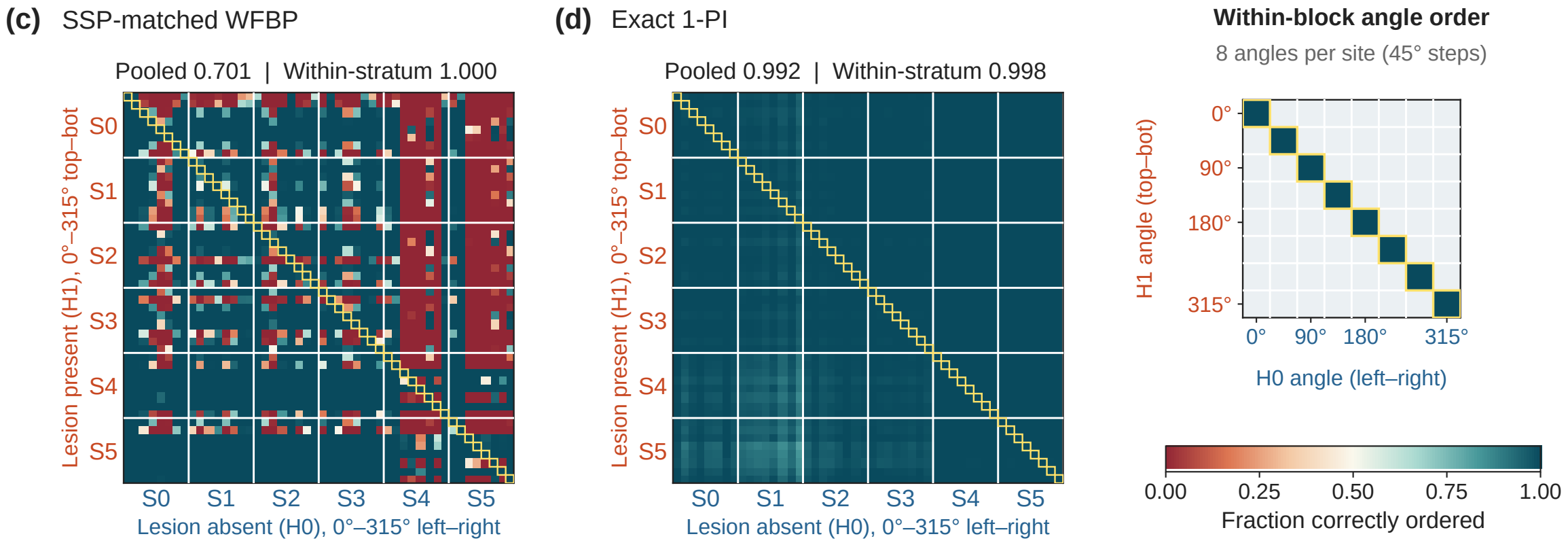}
\caption{Additional NPW pairing matrices for the $6\text{ mm}$, $+10\text{ HU}$ target in Closed-Dome.
Panels (c) and (d) extend figure~\Mmatrices{}(a,b) of the main article to SSP-matched WFBP and Exact 1-PI.
Rows and columns represent lesion-present and lesion-absent scores, respectively. Within each site block, starting angles increase from $0^\circ$ to $315^\circ$ in $45^\circ$ steps. Yellow frames mark pairs matched by site and angle.}
\label{fig:morepairs}
\end{figure}

\vspace{3mm}
\noindent The supplementary data comprise figures~\ref{fig:sites_full}--\ref{fig:morepairs} and tables~\ref{tab:phantoms}--\ref{tab:quantities}.
Section~\ref{sec:phantomdef} describes the phantoms, lesion sites, numerical checks, observer templates, variance and noise power estimates and the independent pilot study.
Section~\ref{sec:galleries} compares images from the four reconstruction methods in both phantoms.
Section~\ref{sec:detailed} reports detection performance by observer and site and examines how it varies with anatomy, acquisition geometry, lesion size and contrast.
It also presents within-stratum detectability, the mean--noise exchange, the background offset analysis, noise spectra and the results of local pixel SD matching.
Section~\ref{sec:cnr} examines the choice of reference region for the contrast-to-noise ratio (CNR).
Section~\ref{sec:wfbpcheck} compares our WFBP implementation with FreeCT\_wFBP and examines how detector-row weighting and helical pitch affect reconstruction error.
The final section lists the evaluation datasets, defines the key quantities and shows additional pairing matrices.
Figures~\Mdesign{} and~\Mexchange{} of the main article illustrate score pairing and the mean--noise exchange.

\section{Phantoms, analysis definitions and numerical accuracy checks}
\label{sec:phantomdef}

\subsection{Phantom geometry}
In both phantoms, each ray has a water-equivalent path length $L_w$ and a cortical-bone path length $L_b$ (composition of Report~44 of the International Commission on Radiation Units and Measurements, density $1.920\text{ g/cm}^3$). Table~\ref{tab:phantoms} specifies the Closed-Dome phantom. Each ellipsoid adds a water-equivalent fraction $\Delta w$ and a bone fraction $\Delta b$ inside its boundary, and the seven internal structures do not overlap. The posterior fossa target (row~7) is absent from the lesion-free phantom (H0). It represents the $14\text{ mm}$, $+20\text{ HU}$ target at S0. The fixed hyperdense inclusion in the dome (row~8) lies far from the lesion sites and remains in all H0 and H1 images. The FORBILD head consists of 479 primitives, including the small structures of the inner ears; we reassigned only its bone attenuation. In both native coordinate systems, $+y$ points anteriorly.

\begin{table}[!htbp]
\caption{Closed-Dome phantom. Rotation angles are $(\psi, \theta)$ about the $z$ and $x$ axes. CT numbers are given at $70\text{ keV}$.}
\label{tab:phantoms}
\centering
\setlength{\tabcolsep}{3.5pt}
\begin{tabular}{@{}rlccccr@{}}
\toprule
 & Structure & Center $(x,y,z)$ (mm) & Semi-axes (mm) & $(\psi,\theta)$ (deg) & $(\Delta w, \Delta b)$ & Net HU \\
\midrule
0 & Outer skull & $(0, 0, 0)$ & $(80, 90, 72)$ & $(0, 0)$ & $(0, +0.8594)$ & $+1228.8$ \\
1 & Brain cavity & $(0, 0, 0)$ & $(73, 83, 65)$ & $(0, 0)$ & $(+1.035, -0.8594)$ & $+35.0$ \\
2 & Left petrous bone & $(-36, -14, -12)$ & $(26, 10.5, 11.5)$ & $(+28, +18)$ & $(-1.035, +1.0000)$ & $+1593.5$ \\
3 & Right petrous bone & $(+36, -14, -12)$ & $(26, 10.5, 11.5)$ & $(-28, -18)$ & $(-1.035, +1.0000)$ & $+1593.5$ \\
4 & Clivus & $(0, +14, -16)$ & $(14, 7, 13)$ & $(0, +32)$ & $(-1.035, +0.8958)$ & $+1323.4$ \\
5 & Sphenoid sinus & $(0, +36, -20)$ & $(12, 8.5, 8.5)$ & $(0, 0)$ & $(-1.035, 0)$ & $-1000.0$ \\
6 & Frontal sinus & $(0, +66, +18)$ & $(15, 5, 9.5)$ & $(0, -18)$ & $(-1.035, 0)$ & $-1000.0$ \\
7 & Posterior fossa target & $(0, -34, -10)$ & $(7, 7, 7)$ & $(0, 0)$ & $(+0.020, 0)$ & $+55.0$ \\
8 & Fixed hyperdense inclusion & $(+18, -12, +46)$ & $(7, 7, 7)$ & $(0, 0)$ & $(+0.020, 0)$ & $+55.0$ \\
\bottomrule
\end{tabular}
\end{table}

\subsection{Lesion sites, scored slices and regions}
At each site (table~\ref{tab:sites}), we checked a box of $5\times 32\times 32$ voxels ($3.75\times 24\times 24\text{ mm}$ in $z$, $y$ and $x$) centered on the site. Its central slice forms the $24\times 24\text{ mm}$ scoring patch. Every verification box contains only homogeneous brain in the lesion-free phantom.

For FORBILD, we searched for mirrored site centers $(\pm x, y, z)$ with $y \ge 15\text{ mm}$ and $|z| \le 12\text{ mm}$ on a $1\text{ mm}$ lattice. Requiring non-overlapping boxes ($|x| \ge 12\text{ mm}$) containing only brain left $3{,}897$ eligible pairs. We ranked the pairs by a voxel distance map, calculated exact distances to the analytical structures for the top $40$ pairs and selected the pair with the greatest box clearance. Each lesion-present FORBILD scan contains a single target at F0 or F1.

\begin{figure}[!tbp]
\centering
\includegraphics[width=\textwidth]{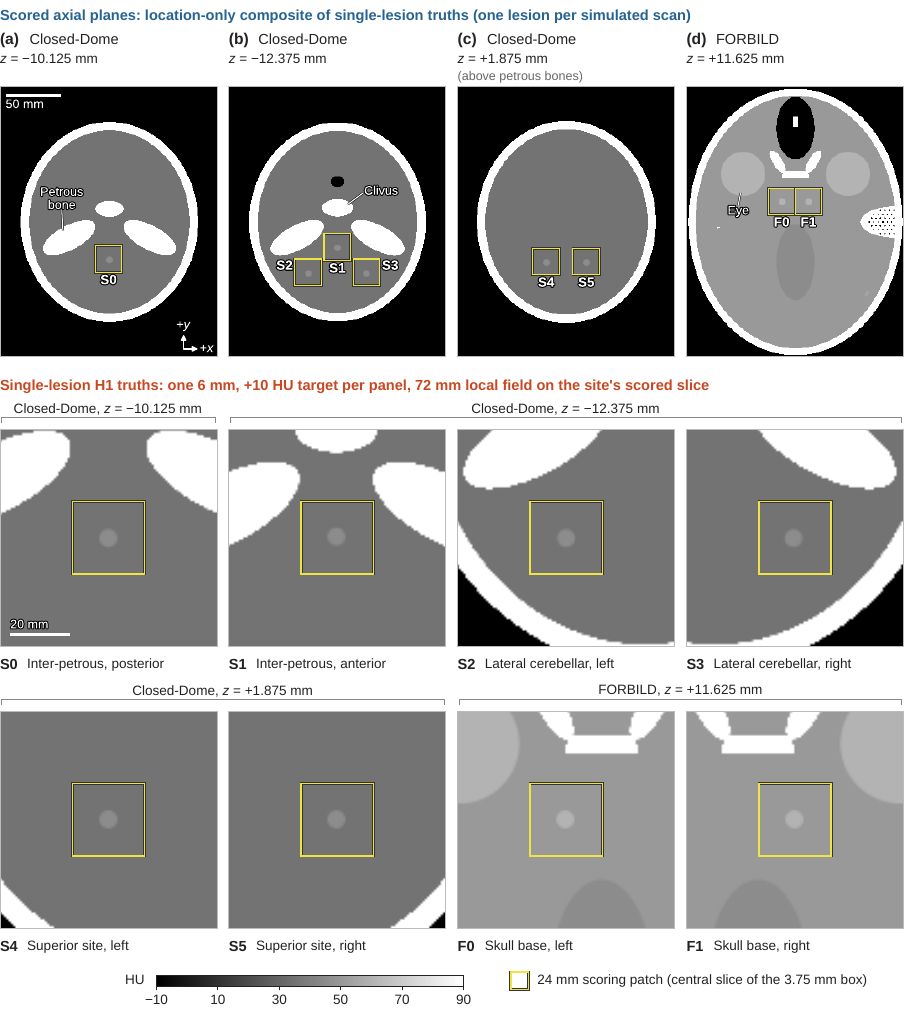}
\caption{Scored planes and individual lesion sites. Panel (a) shows S0 alone. Panels (b--d) are composites for display only. Each simulated H1 scan contains one lesion. Below, brackets group the $72\times 72\text{ mm}$ single-lesion fields by plane. Yellow squares mark the $24\times 24\text{ mm}$ scoring patch on the central slice of each $3.75\times 24\times 24\text{ mm}$ verification box. Each $0.75\text{ mm}$ voxel averages $4\times 4\times 4$ phantom samples at $70\text{ keV}$. All panels use a $-10$ to $90\text{ HU}$ window with $+y$ pointing anteriorly (up) and $+x$ to the right. Table~\ref{tab:sites} gives coordinates and clearances.}
\label{fig:sites_full}
\end{figure}

We scored the reconstructed slice nearest each site center. The slice positions were $z = -10.125\text{ mm}$ for S0, $-12.375\text{ mm}$ for S1--S3, $+1.875\text{ mm}$ for S4 and S5, and $+11.625\text{ mm}$ for F0 and F1. Figure~\ref{fig:sites_full} shows the sites on these planes (top row, as in figure~\Msites{} of the main article) and the single-lesion truth of each site in a $72\text{ mm}$ local field. S0 and S1 lie between the petrous bones, S2 and S3 behind them, S4 and S5 on a plane above them, and F0 and F1 medial to the eyes. Top-row panels (b--d) combine the single-lesion truths that share a plane for display only; every simulated H1 scan contains a single lesion. Yellow squares mark the $24\text{ mm}$ scoring patches, and all panels share a display window of $-10$ to $90\text{ HU}$.

\begin{table}[!htbp]
\caption{Lesion coordinates and distances to the nearest non-brain structure. Center and box clearances are measured from the site center and the outer voxel edges of the $5\times 32\times 32$ verification box ($3.75\times 24\times 24\text{ mm}$), respectively.}
\label{tab:sites}
\centering
\setlength{\tabcolsep}{4pt}
\begin{tabular}{@{}llccc@{}}
\toprule
Phantom & Site & Center $(x,y,z)$ (mm) & Center clearance (mm) & Box clearance (mm) \\
\midrule
Closed-Dome & S0 Inter-petrous, posterior & $(0, -34, -10)$ & 27.0 (petrous bone) & 9.8 (petrous bone) \\
 & S1 Inter-petrous, anterior & $(0, -23, -12)$ & 19.6 (petrous bone) & 3.0 (petrous bone) \\
 & S2 Lateral cerebellar, left & $(-26, -46, -12)$ & 22.6 (petrous bone) & 6.7 (petrous bone) \\
 & S3 Lateral cerebellar, right & $(+26, -46, -12)$ & 22.6 (petrous bone) & 6.7 (petrous bone) \\
 & S4 Superior site, left & $(-18, -36, +2)$ & 20.4 (petrous bone) & 5.4 (petrous bone) \\
 & S5 Superior site, right & $(+18, -36, +2)$ & 20.9 (petrous bone) & 6.0 (petrous bone) \\
\addlinespace[2pt]
FORBILD & F0 Skull base, left & $(-12, +18, +12)$ & 19.2 (bone) & 6.4 (eye) \\
 & F1 Skull base, right & $(+12, +18, +12)$ & 19.2 (bone) & 6.4 (eye) \\
\bottomrule
\end{tabular}
\end{table}

We measured volume-level root-mean-square error (RMSE) in homogeneous brain after eroding the brain mask on the $0.75\text{ mm}$ grid. Closed-Dome used a $2.25\text{ mm}$ spherical erosion. FORBILD used three iterations of six-connected voxel erosion.
In Closed-Dome, we calculated whole-brain RMSE over $|z| \le 58\text{ mm}$ and posterior fossa RMSE over $|x| \le 40\text{ mm}$, $-56 \le y \le -8\text{ mm}$ and $-26 \le z \le 0\text{ mm}$ within the eroded brain mask.
The primary lesion detection analysis used all six posterior fossa sites (table~\ref{tab:sites}), including S4 and S5, whose scoring plane at $z=+1.875\text{ mm}$ lay above the posterior fossa RMSE region.
In FORBILD, the whole-brain region covers $|z| \le 42\text{ mm}$ and the skull-base region $|z| \le 15$ and $y \ge 15\text{ mm}$, near the orbits.

\subsection{Numerical accuracy and reconstruction checks}
\label{sec:numerics}
The five datasets in table~\ref{tab:countsfull} provided eight conditions for the independent AUC check reported in table~\ref{tab:qc}.
The two targets in the primary dataset contributed one condition each, as did FORBILD and each of the two narrow-cone controls. The size-by-contrast experiment added three conditions.
With four reconstruction methods and three model observers per condition, the check covered $8 \times 4 \times 3 = 96$ combinations. We also checked four AUC estimates from the mean--noise exchange.
Scans covered $2.5$ rotations in the wide-cone and fivefold-distance geometries, $7$ rotations with 64 rows, and $2$ rotations for FORBILD.

\begin{table}[!htbp]
\caption{Numerical accuracy and reconstruction checks by array and region. FP32 denotes 32-bit floating-point arithmetic.}
\label{tab:qc}
\centering
\begin{tabular}{@{}>{\raggedright\arraybackslash}p{0.27\textwidth}>{\raggedright\arraybackslash}p{0.69\textwidth}@{}}
\toprule
Check & Result \\
\midrule
Analytical ray integrals & Relative RMSE against the Reconstruction Toolkit \citep{rit2014rtk}: $1.5\times 10^{-13}$ (Closed-Dome) and $1.5\times 10^{-12}$ (FORBILD, using an equivalent full-precision phantom specification as input) for 524,288 rays \\
Ground-truth sampling & Averaged over the physical $0.75\text{ mm}$ voxel. Displayed slices evaluated separately, together, and in reverse order equal the same slices of a contiguous grid: $0.0\text{ HU}$ maximum difference in both phantoms. Exception: the reference of the FORBILD volume RMSE was sampled at voxel centers \\
Spectrum & Half-value layer $7.79\text{ mm}$ Al; water correction accurate to $<10^{-8}\text{ HU}$ for water paths up to $350\text{ mm}$ \\
Reused lesion-free path lengths & All eight starting angles: bone path difference $0.0\text{ mm}$, line-integral difference at most $3.0\times 10^{-7}$ \\
Slab against full volume, FP32, A100 & Maximum difference $0.0\text{ HU}$ in the slab interior and in all scored regions, for all four methods in all four combinations of phantom and geometry (one noiseless starting angle each); outermost slab slices excluded \\
Cross-GPU recomputation, FP32 & All 23 reconstruction batches originally run on H100 (1 noiseless and 22 noisy at $270^\circ$) recomputed on A100: $0.0\text{ HU}$ maximum difference (bitwise identical across all 4,446,704 array elements of these batches) \\
Noise realizations & 5,952 distinct seeds (64 pilot, 5,888 evaluation); no seed shared between pilot and evaluation or between classes (section~\ref{sec:pilot}) \\
Completeness & 36,864 score records (one per image, site, target, and method, each with three observer scores); none missing \\
Independent recomputation & All 96 AUC values and the four exchange AUC values reproduced by separately written code \\
\bottomrule
\end{tabular}
\end{table}

\paragraph{Ground-truth sampling.} We generated projections from the continuous phantoms. For image comparisons, we averaged $4\times 4\times 4$ samples per $0.75\text{ mm}$ voxel, except for the FORBILD volume RMSE, for which we sampled the reference at voxel centers (table~\ref{tab:ssp}). Neither observer scores nor AUCs depended on these voxelized references.

\paragraph{Arithmetic precision.} With TensorFloat-32 (TF32) enabled, slab and full-volume reconstructions differed by up to $4.21\text{ HU}$ for Exact 1-PI and $0.63\text{ HU}$ for FS-Hybrid. We disabled TF32 for GPU convolutions and matrix products in all reported reconstructions. In the FP32 checks reported in table~\ref{tab:qc}, slab and full-volume reconstructions agreed exactly in all scored regions for all four methods. We excluded the outermost slab slices from scoring because axial smoothing in SSP-matched WFBP required neighboring slices beyond the slab.

\subsection{Observer templates}
\label{sec:observerdef}
We defined each template on the $32\times 32$ pixel ($24\text{ mm}$) central-slice patch. We calculated pixel coverage for the lesion disk $d$ and ring $r$ on a $16\times 16$ sub-pixel grid. The NPW template is $d/\|d\|_2$. The center-surround template is $(d/\sum d - r/\sum r)$, normalized to unit norm. The ring extends from $2$ to $5\text{ mm}$ beyond the lesion edge. For the $14\text{ mm}$ target the ring reaches the patch edge, so the zero-sum scaling uses the ring area within the patch.

The non-prewhitening observer with eye filter (NPWE) applies the visual transfer function twice, giving an equivalent linear template on the raw image of $V^2 d$. For spatial frequency $f$ in cycles per mm, the angular spatial frequency is $\rho = f\,(500\text{ mm}\cdot\pi/180)/M$ in cycles per degree with magnification $M = 1$ (so $1\text{ cyc/mm}$ corresponds to $8.73$ cycles per degree), and the transfer function is $V(\rho) = \rho^{1.3}\exp(-0.040625\,\rho^2)$. The coefficient follows from the exponents $a_1 = 1.3$ and $a_2 = 2$ and a peak at $4$ cycles per degree, $1.3/(2\cdot 4^2) = 0.040625$ \citep[section~2.1.3, equation~(12)]{poludniowski2025spatial}.

The disk is zero-padded from $32$ to $64$ samples per axis (frequency step $0.0208\text{ cyc/mm}$). Its Fourier transform is multiplied by the real, zero-phase gain $V^2$, transformed back and cropped to the original $32\times 32$ support. We chose the sign to give a positive inner product with the disk and normalized the template to unit norm. Cropping leaves a small nonzero template sum.

\subsection{Variance of the lesion-absent score}
\label{sec:variance}
Table~\Mprimary{} of the main article reports two measures of variability in lesion-absent scores. Within-stratum variance measures how scores vary across noise realizations at a fixed lesion site and tube starting angle. Between-stratum variance measures how mean scores vary across combinations of sites and starting angles.
For each observer and reconstruction method, let $\bar{s}_g$ and $v_g$ denote the mean and sample variance (divisor $n_g-1$) of the $n_g$ lesion-absent scores in stratum $g=1,\ldots,G$. The within-stratum variance is $\operatorname{mean}_g v_g$. The raw between-stratum variance $B$ is the sample variance (divisor $G-1$) of the stratum means.

With independent stratum means, finite sampling would inflate $B$ by $b=\operatorname{mean}_g(v_g/n_g)$. At each starting angle $p$, however, the same lesion-absent scans were scored at multiple sites, so the stratum means can be correlated. Accounting for both effects gives the corrected between-stratum variance
\begin{equation}
  B_{\mathrm{corr}} = B - b + \frac{1}{G(G-1)} \sum_{p} \sum_{u \neq q} \frac{k_{puq}\, c_{puq}}{n_{pu}\, n_{pq}},
\end{equation}
where the inner sum runs over ordered pairs of distinct sites $u$ and $q$ at angle $p$. The two strata contain $n_{pu}$ and $n_{pq}$ scores, and $c_{puq}$ is the sample covariance of the scores across the $k_{puq}$ shared realizations. We do not truncate $B_{\mathrm{corr}}$ at zero.

The total variance is the sample variance of all $N=\sum_g n_g$ scores. For equal stratum sizes $n_g=n$, it equals $[G(n-1)\operatorname{mean}_g v_g + n(G-1)B]/(N-1)$. This expression uses the raw between-stratum variance $B$, so the within-stratum and corrected between-stratum variances need not sum to the total.
For the WFBP center-surround score in the primary dataset, for example, the within, corrected between and total variances are $126.50$, $112.91$ and $237.13\text{ HU}^2$.

\subsection{Noise power spectra}
\label{sec:nps}
We subtracted the ensemble mean from H0 images for each method and stratum (each starting angle in uniform brain). We scaled the residuals by $\sqrt{n/(n-1)}$ to obtain unbiased second moments. After removing the spatial mean of each residual frame $r$ and applying a separable Hann window $w$, we computed the NPS as $\Delta x\,\Delta y\,|\mathrm{DFT}(w\,r)|^2 / (N_x N_y\,\operatorname{mean}(w^2))$, averaged over frames. The two-dimensional NPS was averaged radially in bins of width $1/(N_x \Delta x)$, which is $0.0417\text{ cyc/mm}$ for the $24\text{ mm}$ posterior fossa window ($32$ pixels) and $0.0208\text{ cyc/mm}$ for the $48\text{ mm}$ uniform-brain window ($64$ pixels).

The uniform-brain reference consists of the central $64\times 64$ pixels ($48\times 48\text{ mm}$) of six Closed-Dome slices at $z = 10.125$, $13.125$, $16.125$, $19.125$, $22.125$ and $25.125\text{ mm}$, which gives $1{,}536$ frames per method (six slices, eight starting angles and $32$ realizations per angle).

Low-frequency power is $2\pi\int_0^{0.10} f\,\mathrm{NPS}(f)\,\mathrm{d}f$, evaluated on the linearly interpolated radial profile. Two radial bin centers in the $24\text{ mm}$ window and five in the $48\text{ mm}$ window lie at or below $0.10\text{ cyc/mm}$. For spectra matched by pixel SD, we first scaled FS-Hybrid residuals in each stratum and half using the factor estimated from the opposite half.

\paragraph{Noise residuals for display.}
Panels (b) and (c) of figure~\Mnoise{} in the main article show noise residuals from one paired H0 scan (S0, $0^\circ$, draw 0). For each method, we subtracted the noiseless H0 slice from its noisy counterpart. Before low-pass filtering for panel (c), we padded each $320\times320$ residual image ($0.75\text{ mm}$ pixels) by reflection to $512\times512$ pixels to reduce boundary effects.
We applied the same two-dimensional ideal radial low-pass filter ($\le 0.10\text{ cyc/mm}$, with possible slight Gibbs ringing), cropped to the $36\text{ mm}$ field around the $24\text{ mm}$ patch and used identical display windows without per-method scaling.

\subsection{Axial profile and volume-level error}
We measured axial full width at half maximum (FWHM) using a disk of thickness $0.25\text{ mm}$ and radius $10\text{ mm}$ at $70\text{ keV}$. We reconstructed the disk on a $0.125\text{ mm}$ axial grid without deconvolving its thickness. Table~\ref{tab:ssp} also reports noiseless RMSE in the regions defined above. The Closed-Dome volumes contained the $14\text{ mm}$, $+20\text{ HU}$ target.

\begin{table}[!htbp]
\caption{Axial slice-sensitivity profile (SSP) width and noiseless RMSE in FP32 at 320 rows and $9.17^\circ$. RMSE values are mean $\pm$ SD over eight starting angles.}
\label{tab:ssp}
\centering
\setlength{\tabcolsep}{3.5pt}
\begin{tabular}{@{}lcccc@{}}
\toprule
Quantity & WFBP & SSP-matched WFBP & Exact 1-PI & FS-Hybrid \\
\midrule
SSP FWHM at $z = 0\text{ mm}$ (mm) & $0.85$ & $1.11$ & $1.08$ & $1.08$ \\
SSP FWHM at $z = +45\text{ mm}$ (mm) & $0.85$ & $1.11$ & $1.08$ & $1.08$ \\
\midrule
Closed-Dome, posterior fossa, $70\text{ keV}$ (HU) & $28.81 \pm 5.34$ & $28.72 \pm 5.35$ & $2.04 \pm 0.02$ & $2.35 \pm 0.07$ \\
Closed-Dome, posterior fossa, $120\text{ kVp}$ (HU) & $28.11 \pm 5.35$ & $28.01 \pm 5.35$ & $3.58 \pm 0.07$ & $3.75 \pm 0.08$ \\
Closed-Dome, whole brain, $70\text{ keV}$ (HU) & $15.33 \pm 1.89$ & $15.29 \pm 1.89$ & $1.39 \pm 0.01$ & $1.73 \pm 0.05$ \\
Closed-Dome, whole brain, $120\text{ kVp}$ (HU) & $15.00 \pm 1.88$ & $14.96 \pm 1.88$ & $3.29 \pm 0.01$ & $3.53 \pm 0.03$ \\
FORBILD, skull base, $70\text{ keV}$ (HU) & $15.82 \pm 1.44$ & $15.48 \pm 1.44$ & $3.97 \pm 0.17$ & $4.90 \pm 0.25$ \\
FORBILD, skull base, $120\text{ kVp}$ (HU) & $15.56 \pm 1.18$ & $15.24 \pm 1.16$ & $4.97 \pm 0.12$ & $5.78 \pm 0.20$ \\
FORBILD, whole brain, $70\text{ keV}$ (HU) & $11.78 \pm 0.59$ & $11.62 \pm 0.60$ & $2.59 \pm 0.05$ & $3.31 \pm 0.16$ \\
FORBILD, whole brain, $120\text{ kVp}$ (HU) & $11.63 \pm 0.54$ & $11.47 \pm 0.54$ & $3.19 \pm 0.03$ & $3.83 \pm 0.12$ \\
\bottomrule
\end{tabular}
\end{table}

\subsection{Independent pilot for contrast and sample size}
\label{sec:pilot}
Before generating the evaluation data, we conducted an independent pilot without examining differences in performance between reconstruction methods. To decide whether to retain a contrast of $+10\text{ HU}$ for the $6\text{ mm}$ target, we checked whether the pooled NPW AUC, averaged over the four methods, fell within a prespecified range. We used the projected precision of the pooled NPW AUC difference between FS-Hybrid and WFBP to choose the number of noise realizations per class and starting angle ($N \in \{32, 64, 128\}$).
The pilot runs were also used to measure runtime and memory, to check slab against full-volume reconstruction and to confirm seed separation before the evaluation runs (table~\ref{tab:qc}).

\paragraph{Pilot scans.} All pilot scans used the Closed-Dome phantom in the wide-cone geometry (320 rows, half-cone angle $9.17^\circ$, $120\text{ kVp}$ with two-pass bone beam-hardening correction, $I_0 = 3.0\times 10^5$) at starting angles of $0^\circ$ and $90^\circ$, with eight realizations per class and angle and, for H1, per site and target. The pilot comprised 16 lesion-absent (H0) scans shared across sites and targets, 32 H1 scans with the $6\text{ mm}$, $+10\text{ HU}$ target at S0 and S2, and 16 H1 scans with the $14\text{ mm}$, $+20\text{ HU}$ anchor target at S0. These $16 + 32 + 16 = 64$ noisy scans gave 256 reconstructions with the four methods and 384 score records.

\paragraph{Blinded contrast calibration.} For the $6\text{ mm}$ target, NPW scores were pooled across S0 and S2 and both starting angles, giving 32 H0 scores from the 16 shared H0 scans and 32 H1 scores from the 32 H1 scans. Only the pooled AUC averaged over the four reconstruction methods was computed; no per-method AUC or method difference was examined at this step. The preset rule kept $+10\text{ HU}$ if this mean lay between $0.55$ and $0.95$ and otherwise switched to $+5\text{ HU}$ above $0.95$ or to $+15\text{ HU}$ below $0.55$. The mean was $0.869$, so the contrast of $+10\text{ HU}$ was kept. The $14\text{ mm}$ scans at S0 served as an anchor and infrastructure check and did not enter this calibration.

\paragraph{Sample size from projected precision.} We fitted a method-joint Gaussian model to the four pilot strata (two sites $\times$ two starting angles, eight realizations each). The model describes the stratum means of each method and the residual covariance among the four methods, and for the shared H0 scans it keeps the covariance between sites. From this model we simulated 200 studies with the full design of six sites and eight starting angles. Each simulated study was drawn once with 128 realizations per class and angle and truncated to 64 and 32, so the three sample sizes share the same draws. For every study and $N$, we computed the half-width of the $95\%$ confidence interval (CI) of the primary pooled NPW AUC difference (FS-Hybrid minus WFBP) from its influence-function standard error, and on one simulated study per $N$ we compared it with a paired bootstrap of $1{,}000$ replicates. The preset rule chose the smallest $N$ whose median and 90th-percentile half-widths did not exceed $0.05$.

With $N = 32$, the projected half-width had a median of $0.0019$, a 90th percentile of $0.0023$ and a maximum of $0.0028$, and all 200 simulated studies met the target. In the bootstrap check, the influence-function and bootstrap half-widths were both $0.0021$. Larger samples narrowed the projected intervals to a median of $0.0013$ (90th percentile $0.0016$) with $N = 64$ and $0.0010$ ($0.0011$) with $N = 128$. The evaluation therefore used $N = 32$.

\paragraph{Separation from the evaluation.} The 64 pilot seeds are disjoint from the $5{,}888$ evaluation seeds.
The registry contains $5{,}952$ distinct seeds, none of which overlaps with those reserved for earlier phantom simulations. Before the pilot, we reproduced the earlier results for posterior fossa contrast and contrast-to-noise ratio. We retained the $14\text{ mm}$, $+20\text{ HU}$ target at S0 as a reference and selected the other five sites from the phantom anatomy alone. We used the pilot to set the contrast of the $6\text{ mm}$ target and the sample size.
The evaluation inference code rejects pilot rows, so the 64 pilot scans enter no evaluation estimate and none of the counts of $5{,}888$ noisy scans, $23{,}552$ reconstructions and $110{,}592$ native scores. The pilot manifest, seed registry, pilot scores, precision projection and calibration code are archived with the study code.

\FloatBarrier
\section{Image galleries}
\label{sec:galleries}

\subsection{Closed-Dome}
\begin{figure}[!htbp]
\centering
\includegraphics[width=\textwidth]{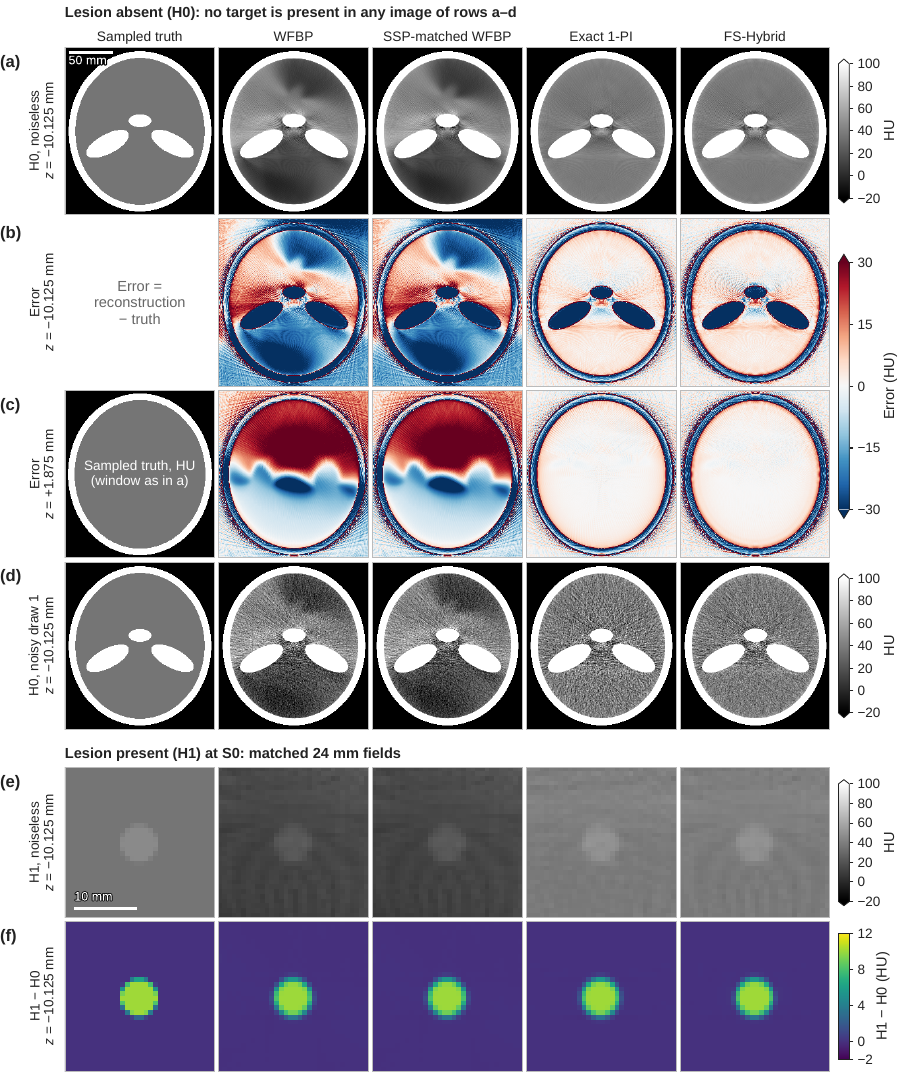}
\caption{Closed-Dome reconstructions at S0 and above the petrous bones. This figure and figure~\ref{fig:forbild} share a $9.17^\circ$ half-cone angle, $0^\circ$ starting angle and $120\text{ kVp}$ with bone beam-hardening correction. Anterior is up. Truth averages $4\times 4\times 4$ samples per $0.75\text{ mm}$ voxel. At $z=-10.125\text{ mm}$, (a, b, d) show noiseless H0, its error and the first noisy realization. Panel (c) shows error at $z=+1.875\text{ mm}$. Panels (e, f) pair the noiseless $6\text{ mm}$, $+10\text{ HU}$ lesion at S0 with its H1 $-$ H0 increment. Display windows are $-20$ to $100\text{ HU}$ for images, $\pm30\text{ HU}$ for reconstruction minus truth and $-2$ to $12\text{ HU}$ for increments.}
\label{fig:gallery}
\end{figure}

At a starting angle of $0^\circ$, S0 had the most negative WFBP background error of all 48 primary strata (figure~\ref{fig:gallery}). The error at S0 was $-23.4\text{ HU}$ with WFBP and $+2.9\text{ HU}$ with FS-Hybrid, and at S4 it was $-7.7$ and $+0.3\text{ HU}$. The slice at $z = +1.875\text{ mm}$ lies above the petrous bones and contains only brain inside the skull. WFBP nevertheless showed broad positive and negative errors of up to $46\text{ HU}$ there. The errors of Exact 1-PI and FS-Hybrid stayed below $16\text{ HU}$ in brain more than $2\text{ mm}$ from the skull.

All four methods underestimated bone attenuation. At $z = -10.125\text{ mm}$ the mean error was $-41$ to $-51\text{ HU}$ in the petrous bones and $-44$ to $-60\text{ HU}$ in the clivus, shown in dark blue in figure~\ref{fig:gallery}(b).
All lesion sites lie in brain.

For the $14\text{ mm}$, $+20\text{ HU}$ lesion at S0, WFBP and FS-Hybrid recovered nearly the same contrast, yet the absolute CT number in the lesion core varied much more with tube starting angle for WFBP than for FS-Hybrid. As shown in table~\Msignal{} of the main article, WFBP and FS-Hybrid recovered $97.8\%$ and $98.0\%$ of the reference contrast, respectively, in noiseless reconstructions.
 Across the eight starting angles, the mean noisy core value on the central slice (32 realizations per angle) ranged from $32.0$ to $62.4\text{ HU}$ with WFBP and from $57.7$ to $58.6\text{ HU}$ with FS-Hybrid (truth $55\text{ HU}$).

\FloatBarrier
\subsection{FORBILD}
The FORBILD sites lie in the orbital skull base, outside the posterior fossa. At the $0^\circ$ starting angle, the lesion-free error at F0 and F1 was $+9.4$ and $+11.3\text{ HU}$ with WFBP and $0.0$ and $-0.3\text{ HU}$ with FS-Hybrid (figure~\ref{fig:forbild}).
In the matched noiseless images, the disk average of the lesion signal was $8.7$ to $8.8\text{ HU}$ for all methods at S0, F0 and F1, against a sampled truth of $9.2\text{ HU}$ at S0 and $9.3\text{ HU}$ at F0 and F1.

\begin{figure}[!htbp]
\centering
\includegraphics[width=\textwidth]{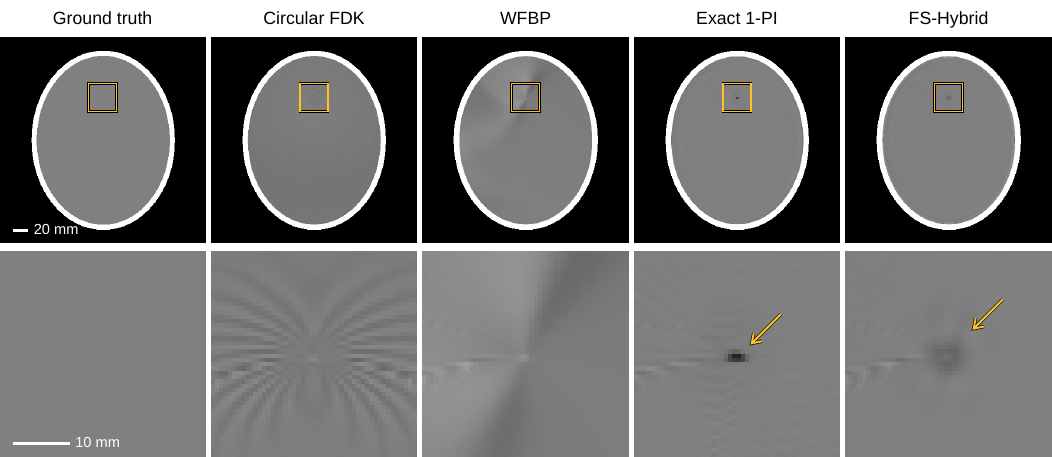}
\caption{Focal hypoattenuating artifacts in the FORBILD head phantom. The upper row shows noiseless $70\text{ keV}$ axial images at $z=+36.375\text{ mm}$. The lower row magnifies the boxed regions ($36\times36\text{ mm}^2$). Arrows indicate focal hypoattenuation in Exact 1-PI and FS-Hybrid reconstructions at a location where the ground truth is homogeneous. All images share the same display window ($0$--$100\text{ HU}$).}
\label{fig:forbild_focal}
\end{figure}

Figure~\ref{fig:forbild_focal} shows focal hypoattenuation in a uniform region above the lesion scoring plane with both Exact 1-PI and FS-Hybrid. In the noiseless $70\text{ keV}$ images at $z=+36.375\text{ mm}$ and a tube starting angle of $0^\circ$, the darkest pixels in the two enlarged regions were one pixel apart. Relative to the true CT number of $50\text{ HU}$, the errors were $-37.0\text{ HU}$ for Exact 1-PI and $-10.8\text{ HU}$ for FS-Hybrid. At the same two locations, WFBP errors were $+3.5$ and $-0.9\text{ HU}$, respectively. At all eight starting angles, Exact 1-PI and FS-Hybrid underestimated the CT number at their respective locations at both $z=+36.375$ and $+36.750\text{ mm}$. By $z=+37.500\text{ mm}$, both absolute errors were below $1\text{ HU}$ at every angle.

\begin{figure}[!htbp]
\centering
\includegraphics[width=\textwidth,page=1]{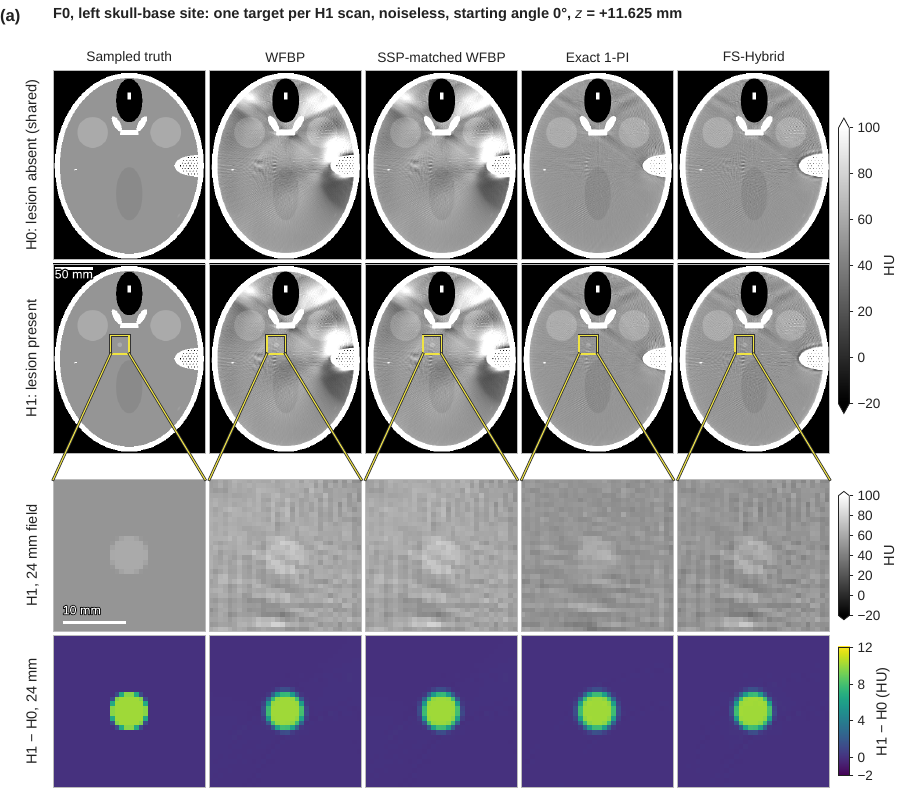}
\caption{FORBILD orbital skull base at $z=+11.625\text{ mm}$. Each H1 scan contains one $6\text{ mm}$, $+10\text{ HU}$ lesion at F0 or F1. (a) Yellow boxes mark the $24\text{ mm}$ fields enlarged below the noiseless F0 images. H0 and H1 span $-20$ to $100\text{ HU}$ and H1 $-$ H0 spans $-2$ to $12\text{ HU}$. See figure~\ref{fig:gallery} for acquisition and truth sampling. Continued overleaf.}
\label{fig:forbild}
\end{figure}

\begin{figure}[!htbp]
\addtocounter{figure}{-1}
\renewcommand{\theHfigure}{S2b}
\centering
\includegraphics[width=\textwidth,page=2]{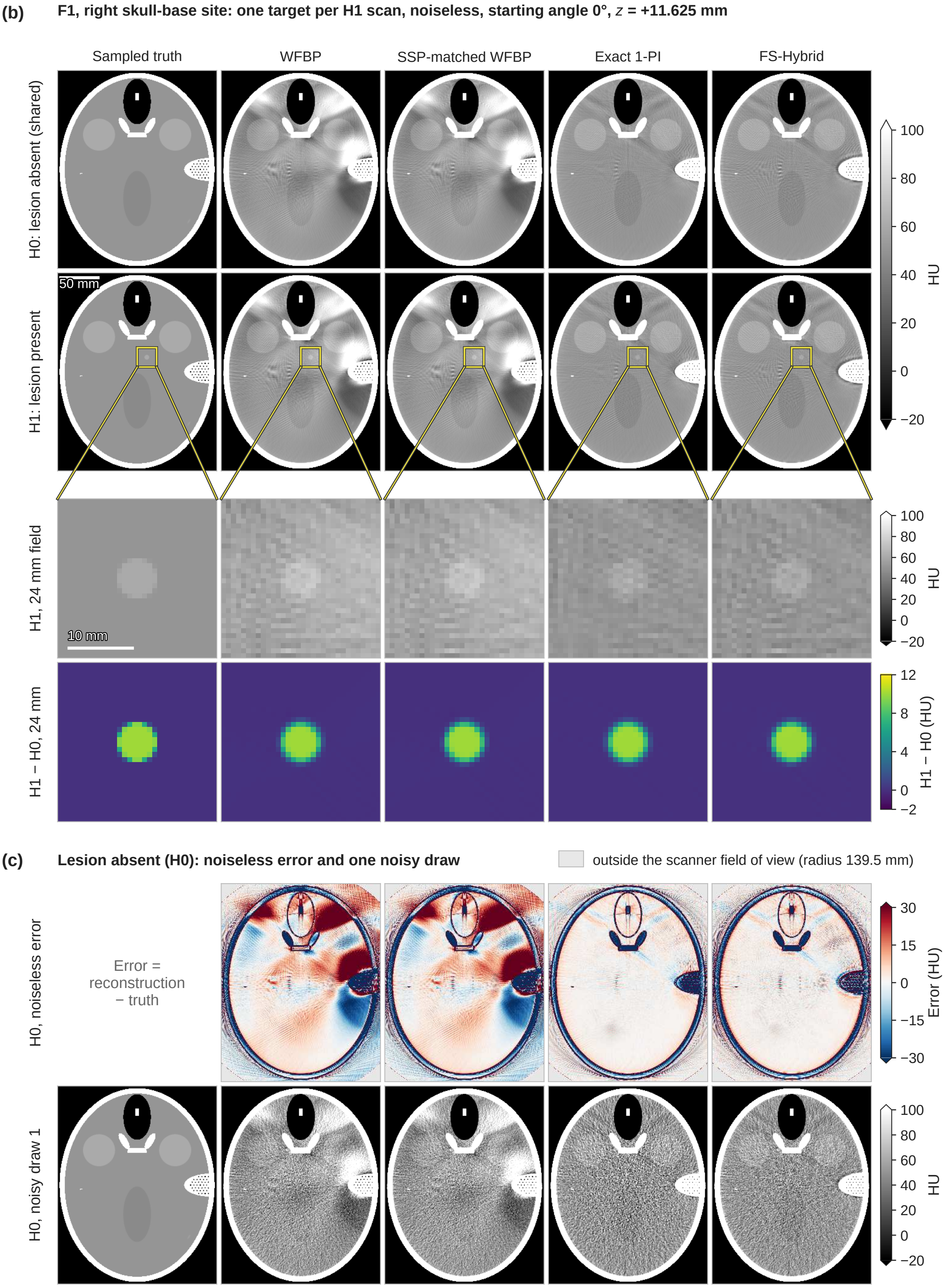}
\caption{(continued) FORBILD at F1. Panel (b) shares the noiseless H0 images and display windows of (a). (c) H0 reconstruction minus truth ($\pm30\text{ HU}$) and the first noisy realization ($-20$ to $100\text{ HU}$). Light gray marks pixels outside the scanner field of view (radius $139.5\text{ mm}$) in the error maps.}
\end{figure}

\FloatBarrier
\section{Detailed detection results}
\label{sec:detailed}

Table~\ref{tab:primary_full} reports the native AUCs and paired differences between reconstruction methods for each of the three observers across the six posterior fossa sites. We calculated native AUCs directly from each method's original observer scores, without mean--noise exchange or adjustment for background offsets.

\begingroup
\setlength{\intextsep}{6pt plus 1pt minus 1pt}\renewcommand{\arraystretch}{0.95}
\begin{table}[!htbp]
\caption{Posterior fossa detection of the $6\text{ mm}$, $+10\text{ HU}$ lesion at $9.17^\circ$.}
\label{tab:primary_full}
\centering
\setlength{\tabcolsep}{6pt}
\begin{tabular}{@{}llcc@{}}
\toprule
Observer & Method or difference & Pooled AUC & Within-stratum AUC \\
\midrule
NPW & WFBP & $0.701$ [$0.699$, $0.704$] & $1.000$ [$1.000$, $1.000$] \\
 & SSP-matched WFBP & $0.701$ [$0.698$, $0.703$] & $1.000$ [$1.000$, $1.000$] \\
 & Exact 1-PI & $0.992$ [$0.990$, $0.994$] & $0.998$ [$0.996$, $0.999$] \\
 & FS-Hybrid & $0.995$ [$0.993$, $0.996$] & $0.999$ [$0.998$, $1.000$] \\
 & FS-Hybrid $-$ WFBP & $+0.293$ [$0.291$, $0.296$] & $-0.0008$ [$-0.0016$, $-0.0002$] \\
 & FS-Hybrid $-$ SSP-matched WFBP & $+0.294$ [$0.291$, $0.296$] & $-0.0009$ [$-0.002$, $-0.0003$] \\
 & Exact 1-PI $-$ WFBP & $+0.291$ [$0.288$, $0.294$] & $-0.002$ [$-0.003$, $-0.001$] \\
 & SSP-matched WFBP $-$ WFBP & $-0.0005$ [$-0.0007$, $-0.0003$] & $+0.00008$ [$0.000$, $0.0003$] \\
\midrule
Center-surround & WFBP & $0.996$ [$0.994$, $0.997$] & $1.000$ [$0.999$, $1.000$] \\
 & SSP-matched WFBP & $0.997$ [$0.996$, $0.998$] & $1.000$ [$0.999$, $1.000$] \\
 & Exact 1-PI & $0.994$ [$0.992$, $0.996$] & $0.995$ [$0.993$, $0.997$] \\
 & FS-Hybrid & $0.996$ [$0.994$, $0.997$] & $0.997$ [$0.995$, $0.998$] \\
 & FS-Hybrid $-$ WFBP & $+0.0002$ [$-0.001$, $0.002$] & $-0.003$ [$-0.004$, $-0.002$] \\
 & FS-Hybrid $-$ SSP-matched WFBP & $-0.0009$ [$-0.002$, $0.0005$] & $-0.003$ [$-0.005$, $-0.002$] \\
 & Exact 1-PI $-$ WFBP & $-0.002$ [$-0.003$, $0.0003$] & $-0.005$ [$-0.007$, $-0.003$] \\
 & SSP-matched WFBP $-$ WFBP & $+0.001$ [$0.0009$, $0.001$] & $+0.0001$ [$0.000$, $0.0004$] \\
\midrule
NPWE & WFBP & $0.911$ [$0.902$, $0.921$] & $0.912$ [$0.902$, $0.922$] \\
 & SSP-matched WFBP & $0.921$ [$0.912$, $0.930$] & $0.922$ [$0.913$, $0.932$] \\
 & Exact 1-PI & $0.840$ [$0.826$, $0.854$] & $0.842$ [$0.828$, $0.856$] \\
 & FS-Hybrid & $0.909$ [$0.899$, $0.919$] & $0.911$ [$0.901$, $0.921$] \\
 & FS-Hybrid $-$ WFBP & $-0.003$ [$-0.004$, $-0.001$] & $-0.002$ [$-0.004$, $0.0009$] \\
 & FS-Hybrid $-$ SSP-matched WFBP & $-0.012$ [$-0.014$, $-0.010$] & $-0.012$ [$-0.014$, $-0.009$] \\
 & Exact 1-PI $-$ WFBP & $-0.072$ [$-0.080$, $-0.063$] & $-0.070$ [$-0.080$, $-0.061$] \\
 & SSP-matched WFBP $-$ WFBP & $+0.010$ [$0.009$, $0.010$] & $+0.010$ [$0.008$, $0.012$] \\
\bottomrule
\end{tabular}
\par\smallskip\footnotesize\raggedright
Pooling uses $1{,}536$ scores per class (256 shared H0 scans). Within-stratum AUC averages 48 AUCs (six sites $\times$ eight angles, $32\times32$ pairs each). Brackets show $95\%$ percentile CIs from $5{,}000$ paired bootstrap replicates.
\end{table}
\endgroup

\begingroup
\setlength{\intextsep}{6pt plus 1pt minus 1pt}
\setlength{\abovecaptionskip}{5pt}
\renewcommand{\tabular}{\fontsize{8}{9}\selectfont\pmbtabular}
\subsection{Results by site}
Site-specific AUC differences in table~\ref{tab:persite} pool eight starting angles at each site (256 scores per class, figure~\Mdetection{}(a--c) of the main article).
The last row includes cross-site pairs because we pooled scores across all six sites before calculating each AUC. For each site, the rightmost column (Score~SD) gives the sample standard deviation of the noiseless H0 center-surround scores across the eight starting angles, first for WFBP and then for FS-Hybrid.

As table~\ref{tab:persite} shows, the center-surround observer's noiseless H0 scores varied less across starting angles with FS-Hybrid than with WFBP at all six sites. Yet FS-Hybrid yielded a higher AUC only at S4 and S5, where WFBP scores varied most. The FS-Hybrid minus WFBP AUC difference averaged $+0.002$ across the six sites and was $+0.0002$ when we included cross-site pairs.
Total H0 score variance was similar for WFBP and FS-Hybrid ($237$ and $238\text{ HU}^2$, respectively). Between-stratum variance decreased from $113$ to $16\text{ HU}^2$, whereas within-stratum variance increased from $127$ to $222\text{ HU}^2$. The total, within-stratum and corrected between-stratum variances are separate finite-sample estimates and need not add exactly (section~\ref{sec:variance}).

\begin{table}[!htbp]
\caption{Paired AUC differences by posterior fossa site ($6\text{ mm}$, $+10\text{ HU}$ lesion).}
\label{tab:persite}
\centering
\setlength{\tabcolsep}{2pt}
\renewcommand{\arraystretch}{1.0}
\begin{tabular}{@{}lccccc@{}}
\toprule
 & \multicolumn{3}{c}{FS-Hybrid $-$ WFBP} & \makecell{FS-Hybrid $-$\\SSP-matched} & Score SD (HU) \\
\cmidrule(lr){2-4}\cmidrule(lr){5-5}
Site & NPW & Center-surround & NPWE & NPWE & WFBP / FS-H \\
\midrule
S0 Inter-petrous, post. & \makecell{$+0.295$\\{}[$0.289$, $0.301$]} & \makecell{$-0.003$\\{}[$-0.005$, $-0.001$]} & \makecell{$-0.002$\\{}[$-0.007$, $0.002$]} & \makecell{$-0.013$\\{}[$-0.018$, $-0.008$]} & 3.7 / 1.2 \\[1pt]
S1 Inter-petrous, ant. & \makecell{$+0.080$\\{}[$0.069$, $0.090$]} & \makecell{$-0.010$\\{}[$-0.016$, $-0.005$]} & \makecell{$-0.005$\\{}[$-0.010$, $0.00005$]} & \makecell{$-0.017$\\{}[$-0.023$, $-0.011$]} & 4.4 / 1.5 \\[1pt]
S2 Lat. cerebellar, left & \makecell{$+0.230$\\{}[$0.222$, $0.238$]} & \makecell{$-0.003$\\{}[$-0.006$, $-0.0007$]} & \makecell{$-0.0009$\\{}[$-0.005$, $0.003$]} & \makecell{$-0.010$\\{}[$-0.014$, $-0.006$]} & 2.2 / 1.6 \\[1pt]
S3 Lat. cerebellar, right & \makecell{$+0.212$\\{}[$0.206$, $0.218$]} & \makecell{$-0.002$\\{}[$-0.003$, $-0.0003$]} & \makecell{$-0.0007$\\{}[$-0.005$, $0.003$]} & \makecell{$-0.009$\\{}[$-0.014$, $-0.005$]} & 3.0 / 1.9 \\[1pt]
S4 Superior site, left & \makecell{$+0.328$\\{}[$0.324$, $0.332$]} & \makecell{$+0.023$\\{}[$0.016$, $0.030$]} & \makecell{$-0.0001$\\{}[$-0.003$, $0.003$]} & \makecell{$-0.008$\\{}[$-0.012$, $-0.004$]} & 20.0 / 0.6 \\[1pt]
S5 Superior site, right & \makecell{$+0.307$\\{}[$0.302$, $0.311$]} & \makecell{$+0.009$\\{}[$0.005$, $0.014$]} & \makecell{$-0.006$\\{}[$-0.010$, $-0.002$]} & \makecell{$-0.015$\\{}[$-0.020$, $-0.011$]} & 15.1 / 2.0 \\[1pt]
\midrule
All six, pooled & \makecell{$+0.293$\\{}[$0.291$, $0.296$]} & \makecell{$+0.0002$\\{}[$-0.001$, $0.002$]} & \makecell{$-0.003$\\{}[$-0.004$, $-0.001$]} & \makecell{$-0.012$\\{}[$-0.014$, $-0.010$]} & -- \\[1pt]
\bottomrule
\end{tabular}
\par\smallskip\footnotesize\raggedright
Each site pools eight starting angles.
Score~SD is the sample standard deviation of the noiseless H0 center-surround scores across these angles.
FS-H denotes FS-Hybrid. Brackets show $95\%$ percentile CIs from $5{,}000$ paired bootstrap replicates.
\end{table}

\subsection{Within-stratum detectability}
For the primary NPW task, the mean within-stratum AUC difference was small ($-0.0008$, FS-Hybrid minus WFBP), and whether its $95\%$ CI included zero depended on the bootstrap procedure. The percentile interval from $5{,}000$ paired replicates excluded zero ($[-0.0016, -0.0002]$, table~\ref{tab:primary_full}). For the same unadjusted difference, the basic interval from the mean--noise exchange included zero ($[-0.00138, +0.00004]$). This analysis used $2{,}000$ replicates resampled within the original sample halves.

Because within-stratum NPW and center-surround AUCs were close to $1$, table~\ref{tab:dprime} reports the within-stratum detectability index $\dprime$ defined in section~\MdprimeSec{} of the main article. It was lower with FS-Hybrid than with WFBP for NPW and center-surround in all four datasets. For NPWE the two methods differed by less than $3\%$. Resampling 32 scores reduces the estimated variance, centering bootstrap replicates of each index about $1.6\%$ above the point estimate. This shared bias has less effect on the ratio.

\begin{table}[!htbp]
\caption{Within-stratum detectability $\dprime$ for the $6\text{ mm}$, $+10\text{ HU}$ lesion.}
\label{tab:dprime}
\centering
\setlength{\tabcolsep}{2pt}
\fontsize{8}{9}\selectfont
\renewcommand{\arraystretch}{1.05}
\begin{tabular*}{\linewidth}{@{\extracolsep{\fill}}lccccc@{}}
\toprule
Observer & WFBP & SSP-matched WFBP & Exact 1-PI & FS-Hybrid & FS-Hybrid / WFBP \\
\midrule
\multicolumn{6}{@{}l}{\textit{Closed-Dome, 320 rows, $9.17^\circ$}; within-stratum NPW AUC, WFBP / FS-Hybrid: 1.000 / 0.999} \\
NPW & $5.90$ [$5.82$, $6.18$] & $6.19$ [$6.11$, $6.48$] & $4.31$ [$4.24$, $4.53$] & $4.69$ [$4.62$, $4.92$] & $0.794$ [$0.779$, $0.811$] \\[1pt]
Center-surround & $5.17$ [$5.09$, $5.41$] & $5.42$ [$5.35$, $5.68$] & $3.78$ [$3.71$, $3.97$] & $3.96$ [$3.90$, $4.16$] & $0.767$ [$0.751$, $0.784$] \\[1pt]
NPWE & $1.89$ [$1.83$, $2.01$] & $1.97$ [$1.92$, $2.10$] & $1.38$ [$1.32$, $1.49$] & $1.86$ [$1.81$, $1.98$] & $0.988$ [$0.982$, $0.995$] \\[1pt]
\addlinespace[2pt]
\multicolumn{6}{@{}l}{\textit{FORBILD, 320 rows, $9.17^\circ$}; within-stratum NPW AUC, WFBP / FS-Hybrid: 0.995 / 0.979} \\
NPW & $3.77$ [$3.62$, $4.05$] & $3.95$ [$3.80$, $4.24$] & $2.70$ [$2.57$, $2.93$] & $2.95$ [$2.82$, $3.19$] & $0.783$ [$0.755$, $0.811$] \\[1pt]
Center-surround & $3.38$ [$3.24$, $3.64$] & $3.53$ [$3.39$, $3.80$] & $2.39$ [$2.27$, $2.60$] & $2.54$ [$2.42$, $2.76$] & $0.754$ [$0.723$, $0.784$] \\[1pt]
NPWE & $1.10$ [$0.99$, $1.25$] & $1.15$ [$1.03$, $1.30$] & $0.86$ [$0.75$, $1.00$] & $1.09$ [$0.97$, $1.23$] & $0.987$ [$0.971$, $1.004$] \\[1pt]
\addlinespace[2pt]
\multicolumn{6}{@{}l}{\textit{Closed-Dome, 64 rows, $1.85^\circ$}; within-stratum NPW AUC, WFBP / FS-Hybrid: 1.000 / 0.999} \\
NPW & $5.74$ [$5.55$, $6.12$] & $6.02$ [$5.82$, $6.42$] & $4.12$ [$3.97$, $4.42$] & $4.51$ [$4.35$, $4.83$] & $0.786$ [$0.760$, $0.813$] \\[1pt]
Center-surround & $4.90$ [$4.72$, $5.23$] & $5.13$ [$4.95$, $5.48$] & $3.56$ [$3.42$, $3.83$] & $3.77$ [$3.62$, $4.05$] & $0.770$ [$0.742$, $0.797$] \\[1pt]
NPWE & $1.66$ [$1.55$, $1.83$] & $1.75$ [$1.64$, $1.92$] & $1.24$ [$1.14$, $1.40$] & $1.62$ [$1.51$, $1.79$] & $0.976$ [$0.964$, $0.988$] \\[1pt]
\addlinespace[2pt]
\multicolumn{6}{@{}l}{\textit{Closed-Dome, 320 rows, $5\times$ distance, $1.85^\circ$}; within-stratum NPW AUC, WFBP / FS-Hybrid: 1.000 / 1.000} \\
NPW & $5.45$ [$5.29$, $5.82$] & $5.72$ [$5.55$, $6.11$] & $4.19$ [$4.07$, $4.48$] & $4.38$ [$4.26$, $4.68$] & $0.804$ [$0.780$, $0.829$] \\[1pt]
Center-surround & $4.76$ [$4.59$, $5.11$] & $4.99$ [$4.82$, $5.36$] & $3.67$ [$3.54$, $3.93$] & $3.73$ [$3.60$, $3.99$] & $0.784$ [$0.757$, $0.811$] \\[1pt]
NPWE & $1.60$ [$1.48$, $1.77$] & $1.67$ [$1.56$, $1.85$] & $1.42$ [$1.31$, $1.58$] & $1.56$ [$1.45$, $1.73$] & $0.976$ [$0.966$, $0.986$] \\[1pt]
\bottomrule
\end{tabular*}
\par\smallskip\footnotesize\raggedright
Brackets show $95\%$ percentile CIs from $5{,}000$ paired bootstrap replicates.
\end{table}

\clearpage
\endgroup
\subsection{Mean--noise exchange and background offset analysis}
In table~\ref{tab:exchange_full}, each effect is the change in pooled NPW AUC on switching one component from WFBP to FS-Hybrid while holding the other fixed (figure~\Mexchange{} of the main article). The interaction is the difference between the two noise effects before rounding. The total diagonal difference changes both components and uses the same fixed-half bias correction and basic interval as the individual effects.

Before bias correction, the diagonal scores equal the native scores. For comparison, the native FS-Hybrid minus WFBP differences with $95\%$ percentile intervals from $5{,}000$ paired bootstrap replicates were $+0.293$ [$0.291$, $0.296$] in Closed-Dome and $+0.250$ [$0.242$, $0.256$] in FORBILD. Table~\ref{tab:counterfactual_full} uses this native-score analysis with FS-Hybrid as the reference.

\begin{table}[!htbp]
\caption{Pooled NPW AUC in the mean--noise exchange ($6\text{ mm}$, $+10\text{ HU}$ lesion, $9.17^\circ$).}
\label{tab:exchange_full}
\centering
\setlength{\tabcolsep}{8pt}
\renewcommand{\arraystretch}{1.25}
\begin{tabular}{@{}llccc@{}}
\toprule
Phantom & Mean image & WFBP noise & FS-Hybrid noise & Effect of FS-Hybrid noise \\
\midrule
Closed-Dome & WFBP & \makecell{$0.701$\\{}[$0.699$, $0.704$]} & \makecell{$0.699$\\{}[$0.697$, $0.702$]} & \makecell{$-0.002$\\{}[$-0.002$, $-0.001$]} \\
\addlinespace[4pt]
 & FS-Hybrid & \makecell{$0.999$\\{}[$0.998$, $1.000$]} & \makecell{$0.995$\\{}[$0.993$, $0.996$]} & \makecell{$-0.004$\\{}[$-0.006$, $-0.003$]} \\
\addlinespace[4pt]
 & \makecell[l]{Effect of\\FS-Hybrid mean} & \makecell{$+0.298$\\{}[$0.295$, $0.300$]} & \makecell{$+0.295$\\{}[$0.293$, $0.298$]} & \makecell{Interaction $-0.003$\\{}[$-0.004$, $-0.001$]} \\
\addlinespace[4pt]
 & \multicolumn{2}{l}{Total diagonal difference (FS-Hybrid $-$ WFBP)} & \multicolumn{2}{c}{$+0.293$ [$0.291$, $0.296$]} \\
\addlinespace[2pt]
FORBILD & WFBP & \makecell{$0.729$\\{}[$0.722$, $0.737$]} & \makecell{$0.727$\\{}[$0.719$, $0.734$]} & \makecell{$-0.003$\\{}[$-0.004$, $-0.001$]} \\
\addlinespace[4pt]
 & FS-Hybrid & \makecell{$0.996$\\{}[$0.994$, $0.999$]} & \makecell{$0.979$\\{}[$0.973$, $0.986$]} & \makecell{$-0.017$\\{}[$-0.022$, $-0.012$]} \\
\addlinespace[4pt]
 & \makecell[l]{Effect of\\FS-Hybrid mean} & \makecell{$+0.267$\\{}[$0.260$, $0.274$]} & \makecell{$+0.252$\\{}[$0.246$, $0.259$]} & \makecell{Interaction $-0.015$\\{}[$-0.019$, $-0.010$]} \\
\addlinespace[4pt]
 & \multicolumn{2}{l}{Total diagonal difference (FS-Hybrid $-$ WFBP)} & \multicolumn{2}{c}{$+0.250$ [$0.243$, $0.257$]} \\
\bottomrule
\end{tabular}
\par\smallskip\footnotesize\raggedright
Closed-Dome covers six sites (48 strata) and FORBILD two (16 strata). Bias-corrected estimates and basic $95\%$ CIs use $2{,}000$ paired resamples within fixed cross-fitting halves.
\end{table}

\begin{table}[!htbp]
\caption{Effect of background offsets on pooled NPW AUC ($6\text{ mm}$, $+10\text{ HU}$ lesion, $9.17^\circ$).}
\label{tab:counterfactual_full}
\centering
\setlength{\tabcolsep}{5pt}
\renewcommand{\arraystretch}{1.25}
\fontsize{8}{10}\selectfont
\begin{tabular*}{\linewidth}{@{\extracolsep{\fill}}lcccc@{}}
\toprule
 & \multicolumn{2}{c}{Pooled AUC} & \multicolumn{2}{c}{Difference from native FS-Hybrid} \\
\cmidrule(lr){2-3}\cmidrule(l){4-5}
Score & Closed-Dome & FORBILD & Closed-Dome & FORBILD \\
\midrule
WFBP, native & \makecell{$0.701$\\{}[$0.699$, $0.704$]} & \makecell{$0.729$\\{}[$0.722$, $0.737$]} & \makecell{$-0.293$\\{}[$-0.296$, $-0.291$]} & \makecell{$-0.250$\\{}[$-0.256$, $-0.242$]} \\
\addlinespace[4pt]
WFBP with FS-Hybrid offset & \makecell{$0.999$\\{}[$0.998$, $0.999$]} & \makecell{$0.995$\\{}[$0.992$, $0.997$]} & \makecell{$+0.004$\\{}[$0.003$, $0.006$]} & \makecell{$+0.016$\\{}[$0.011$, $0.022$]} \\
\addlinespace[4pt]
WFBP, own offset removed & \makecell{$1.000$\\{}[$1.000$, $1.000$]} & \makecell{$0.995$\\{}[$0.993$, $0.997$]} & \makecell{$+0.005$\\{}[$0.004$, $0.007$]} & \makecell{$+0.017$\\{}[$0.012$, $0.022$]} \\
\addlinespace[4pt]
FS-Hybrid, native & \makecell{$0.995$\\{}[$0.993$, $0.996$]} & \makecell{$0.979$\\{}[$0.972$, $0.985$]} & -- & -- \\
\addlinespace[4pt]
FS-Hybrid, own offset removed & \makecell{$0.999$\\{}[$0.999$, $1.000$]} & \makecell{$0.979$\\{}[$0.972$, $0.985$]} & \makecell{$+0.005$\\{}[$0.003$, $0.006$]} & \makecell{$-0.00004$\\{}[$-0.001$, $0.001$]} \\
\addlinespace[4pt]
\bottomrule
\end{tabular*}
\par\smallskip\footnotesize\raggedright
At six Closed-Dome and two FORBILD sites, each noiseless H0 offset adjustment shifts both classes equally within strata. Brackets show $95\%$ percentile CIs from $5{,}000$ paired bootstrap replicates.
\end{table}

\clearpage
\subsection{Noise spectra and local pixel SD matching}
\begin{figure}[!htbp]
\centering
\includegraphics[width=\textwidth]{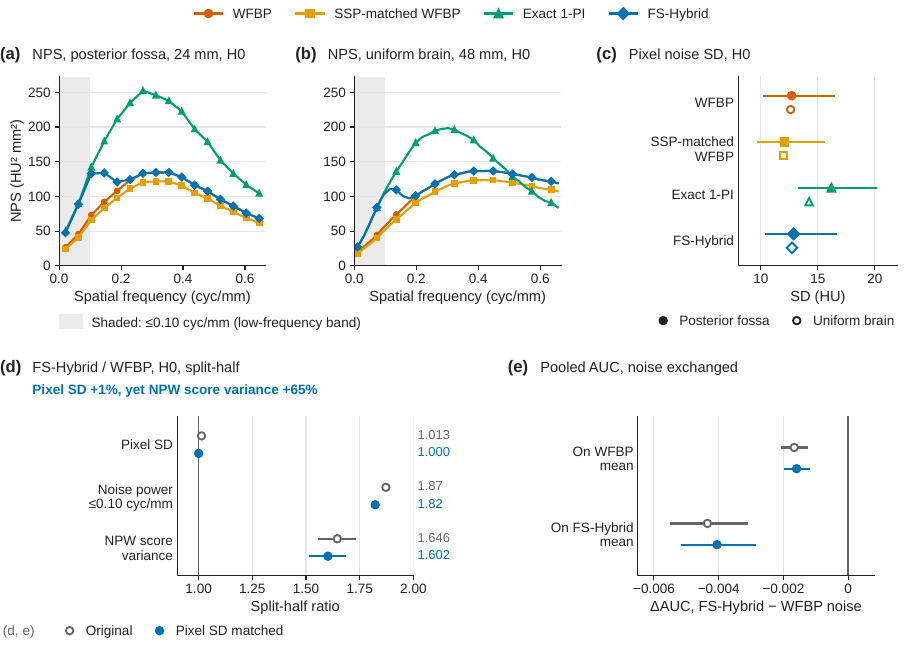}
\caption{Noise and its effect on NPW detection in Closed-Dome ($9.17^\circ$, 48 posterior fossa strata, 32 realizations each). (a, b) Each H0 spectrum uses $1{,}536$ frames per method. Uniform-brain windows cover the central $48\times48\text{ mm}$ at $z=10.125$, $13.125$, $16.125$, $19.125$, $22.125$ and $25.125\text{ mm}$. Shading covers two radial bins in (a) and five in (b). (c) Lines span the observed pixel SD range across posterior fossa strata. (d) For the split-half H0 ratios, pixel SD intervals are smaller than the symbols and power ratios have no estimated intervals. (e) Noise exchange uses both classes on each mean image. Error bars in (d, e) show basic $95\%$ CIs.}
\label{fig:noise_full}
\end{figure}

Figure~\ref{fig:noise_full} compares the four methods in the posterior fossa and uniform brain. The full-sample FS-Hybrid/WFBP noise power ratios up to $0.10\text{ cyc/mm}$ were $1.88$ and $1.82$, respectively. Table~\ref{tab:sdmatch_full} reports the split-half estimates for both phantoms before and after matching local pixel SD (section~\MdprimeSec{} of the main article).

\begin{table}[!htbp]
\caption{FS-Hybrid noise relative to WFBP before and after local pixel SD matching.}
\label{tab:sdmatch_full}
\centering
\setlength{\tabcolsep}{10pt}
\begin{tabular}{@{}lcc@{}}
\toprule
Quantity & Original & Matched pixel SD \\
\midrule
\multicolumn{3}{@{}l}{\textit{Closed-Dome, 320 rows, $9.17^\circ$}} \\
Pixel SD ratio & 1.013 & 1.000 \\
Noise power $\le 0.10$ cyc/mm, ratio & 1.87 & 1.82 \\
NPW template variance ratio & $1.646$ [$1.556$, $1.731$] & $1.602$ [$1.515$, $1.684$] \\
Pooled AUC, FS-Hybrid $-$ WFBP noise & $-0.004$ [$-0.006$, $-0.003$] & $-0.004$ [$-0.005$, $-0.003$] \\
\addlinespace[2pt]
\multicolumn{3}{@{}l}{\textit{FORBILD, 320 rows, $9.17^\circ$}} \\
Pixel SD ratio & 1.010 & 1.000 \\
Noise power $\le 0.10$ cyc/mm, ratio & 1.87 & 1.83 \\
NPW template variance ratio & $1.739$ [$1.587$, $1.877$] & $1.703$ [$1.554$, $1.838$] \\
Pooled AUC, FS-Hybrid $-$ WFBP noise & $-0.017$ [$-0.022$, $-0.012$] & $-0.016$ [$-0.021$, $-0.011$] \\
\bottomrule
\end{tabular}
\par\smallskip\footnotesize\raggedright
H0 ratios use split halves. The aggregate of held-out SD ratios by stratum and half rounds to $1.000$ after matching. AUC differences compare noise sources on the FS-Hybrid mean for both classes. Basic $95\%$ CIs use $2{,}000$ fixed-half resamples. Figure~\ref{fig:noise_full}(d) shows pixel SD intervals. Power ratios have no estimated intervals.
\end{table}

\clearpage
\subsection{Transfer, cone angle, lesion size and contrast}
\begin{figure}[!htbp]
\centering
\includegraphics[width=\textwidth]{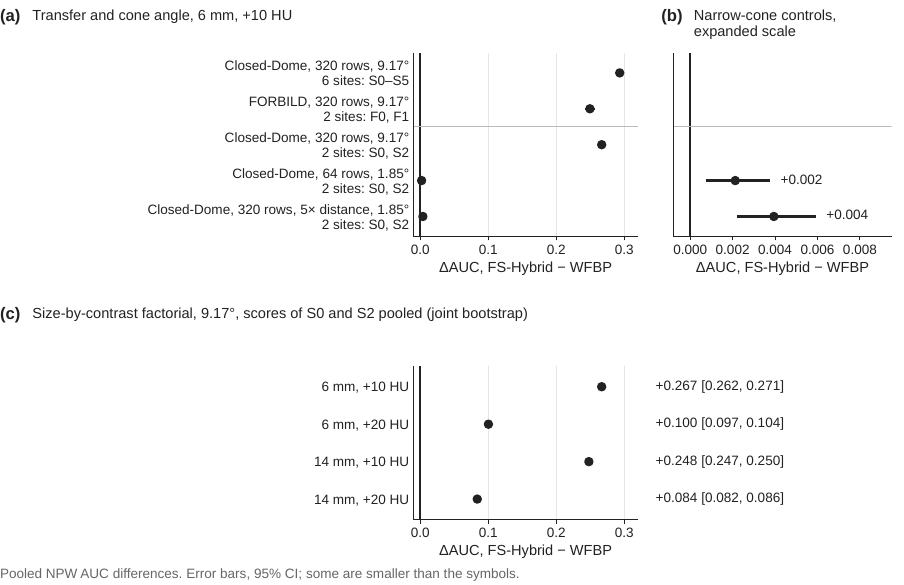}
\caption{Pooled NPW AUC differences (FS-Hybrid $-$ WFBP). (a) The line separates the full datasets from three geometries matched at S0 and S2. (b) The narrow-cone comparisons use an expanded scale. (c) For the size-by-contrast factorial, this panel pools scores across S0 and S2, whereas table~\ref{tab:factorial}A averages site-specific differences. Bars show $95\%$ percentile CIs. For the $6\text{ mm}$, $+10\text{ HU}$ lesion, (a) gives [$0.262$, $0.271$] for the same estimate shown with its joint bootstrap CI in (c).}
\label{fig:transfer}
\end{figure}

Table~\ref{tab:transfer_full} gives the FORBILD results and the matched-site geometry comparisons. The primary comparison in figure~\ref{fig:transfer} covers six sites (48 strata). Each two-site comparison covers 16 strata. The wide-cone subset at S0 and S2 provides the matched reference for both narrow-cone controls.

\begin{table}[!htbp]
\caption{Detection of the $6\text{ mm}$, $+10\text{ HU}$ lesion by phantom and geometry.}
\label{tab:transfer_full}
\centering
\setlength{\tabcolsep}{3pt}
\fontsize{8}{10}\selectfont
\renewcommand{\arraystretch}{1.25}
\begin{tabular*}{\linewidth}{@{\extracolsep{\fill}}lccc@{}}
\multicolumn{4}{@{}l}{\textbf{A. FORBILD head}} \\
\toprule
Quantity & NPW & Center-surround & NPWE \\
\midrule
Pooled AUC, WFBP & 0.729 & 0.988 & 0.781 \\
Pooled AUC, SSP-matched WFBP & 0.731 & 0.991 & 0.791 \\
Pooled AUC, Exact 1-PI & 0.967 & 0.951 & 0.724 \\
Pooled AUC, FS-Hybrid & 0.979 & 0.961 & 0.779 \\
\midrule
FS-Hybrid $-$ WFBP, pooled & \makecell{$+0.250$\\{}[$0.242$, $0.256$]} & \makecell{$-0.027$\\{}[$-0.035$, $-0.020$]} & \makecell{$-0.003$\\{}[$-0.007$, $0.002$]} \\
\addlinespace[4pt]
FS-Hybrid $-$ WFBP, within-stratum & \makecell{$-0.017$\\{}[$-0.023$, $-0.011$]} & \makecell{$-0.028$\\{}[$-0.037$, $-0.020$]} & \makecell{$-0.004$\\{}[$-0.010$, $0.002$]} \\
\addlinespace[4pt]
FS-Hybrid $-$ SSP-matched WFBP, pooled & \makecell{$+0.248$\\{}[$0.241$, $0.255$]} & \makecell{$-0.030$\\{}[$-0.038$, $-0.022$]} & \makecell{$-0.012$\\{}[$-0.017$, $-0.008$]} \\
\addlinespace[4pt]
\bottomrule
\end{tabular*}

\vspace{12pt}
\setlength{\tabcolsep}{3pt}
\begin{tabular*}{\linewidth}{@{\extracolsep{\fill}}lccc@{}}
\multicolumn{4}{@{}l}{\textbf{B. Cone angle at matched sites S0 and S2, Closed-Dome}} \\
\toprule
Quantity & 320 rows, wide cone & 64 rows, narrow cone & 320 rows, fivefold distance \\
\midrule
Half-cone angle & $9.17^\circ$ & $1.85^\circ$ & $1.85^\circ$ \\
Half-fan angle & $13.56^\circ$ & $13.56^\circ$ & $2.71^\circ$ \\
Table feed per rotation (mm) & 192.0 & 38.4 & 192.0 \\
\midrule
NPW pooled AUC, WFBP & 0.732 & 0.997 & 0.996 \\
NPW pooled AUC, FS-Hybrid & 0.999 & 0.999 & 1.000 \\
Between-stratum variance, WFBP ($\text{HU}^2$) & 4,985.770 & 130.154 & 184.072 \\
Between-stratum variance, FS-Hybrid ($\text{HU}^2$) & 10.258 & 7.598 & 4.709 \\
\midrule
NPW, FS-Hybrid $-$ WFBP & \makecell{$+0.267$\\{}[$0.262$, $0.271$]} & \makecell{$+0.002$\\{}[$0.0007$, $0.004$]} & \makecell{$+0.004$\\{}[$0.002$, $0.006$]} \\
\addlinespace[4pt]
Center-surround, FS-Hybrid $-$ WFBP & \makecell{$-0.003$\\{}[$-0.005$, $-0.001$]} & \makecell{$-0.004$\\{}[$-0.007$, $-0.002$]} & \makecell{$-0.003$\\{}[$-0.004$, $-0.001$]} \\
\addlinespace[4pt]
NPWE, FS-Hybrid $-$ WFBP & \makecell{$-0.001$\\{}[$-0.004$, $0.002$]} & \makecell{$-0.006$\\{}[$-0.009$, $-0.002$]} & \makecell{$-0.006$\\{}[$-0.008$, $-0.003$]} \\
\addlinespace[4pt]
NPWE, FS-Hybrid $-$ SSP-matched WFBP & \makecell{$-0.011$\\{}[$-0.014$, $-0.008$]} & \makecell{$-0.017$\\{}[$-0.021$, $-0.013$]} & \makecell{$-0.016$\\{}[$-0.019$, $-0.012$]} \\
\addlinespace[4pt]
\bottomrule
\end{tabular*}
\par\smallskip\footnotesize\raggedright
Each geometry covers 16 strata (512 scores per class, 256 shared H0 scans). Part A uses F0 and F1 at 320 rows and $9.17^\circ$. Part B compares pooled AUC differences and H0 NPW score variances across geometries at S0 and S2. Brackets show $95\%$ percentile CIs from $5{,}000$ paired bootstrap replicates.
\end{table}

For the $6\text{ mm}$, $+10\text{ HU}$ target, pooling scores from S0 and S2 gave an NPW AUC difference of $+0.267$ (figure~\ref{fig:transfer}(c)). Averaging the two site-specific differences gave $+0.263$ (table~\ref{tab:factorial}A). The factorial main effects use the latter summary. Except for the $6\text{ mm}$, $+10\text{ HU}$ target, empirical center-surround AUC reached $1$ for both methods at both sites.
\clearpage

\begin{table}[!htbp]
\caption{Size-by-contrast factorial in Closed-Dome ($9.17^\circ$, eight starting angles per site).}
\label{tab:factorial}
\centering
\setlength{\tabcolsep}{3.2pt}
\begin{tabular}{@{}lcccc@{}}
\multicolumn{5}{@{}l}{\textbf{A. NPW, mean of two sites}} \\
\toprule
 & Pooled AUC & \multicolumn{3}{c}{FS-Hybrid $-$ WFBP, pooled AUC} \\
\cmidrule(l){3-5}
Lesion or effect & WFBP / FS-Hybrid & Mean of S0 and S2 & S0 & S2 \\
\midrule
6 mm, $+10$ HU & 0.737 / 0.999 & \makecell{$+0.263$\\{}[$0.258$, $0.267$]} & \makecell{$+0.295$\\{}[$0.289$, $0.301$]} & \makecell{$+0.230$\\{}[$0.222$, $0.238$]} \\
\addlinespace[4pt]
6 mm, $+20$ HU & 0.904 / 1.000 & \makecell{$+0.096$\\{}[$0.093$, $0.100$]} & \makecell{$+0.134$\\{}[$0.129$, $0.140$]} & \makecell{$+0.059$\\{}[$0.053$, $0.064$]} \\
\addlinespace[4pt]
14 mm, $+10$ HU & 0.757 / 1.000 & \makecell{$+0.243$\\{}[$0.241$, $0.245$]} & \makecell{$+0.277$\\{}[$0.274$, $0.279$]} & \makecell{$+0.210$\\{}[$0.206$, $0.213$]} \\
\addlinespace[4pt]
14 mm, $+20$ HU & 0.919 / 1.000 & \makecell{$+0.081$\\{}[$0.078$, $0.083$]} & \makecell{$+0.116$\\{}[$0.114$, $0.118$]} & \makecell{$+0.046$\\{}[$0.041$, $0.049$]} \\
\addlinespace[4pt]
\midrule
Contrast main effect ($+20$ vs.\ $+10$ HU) & -- & \makecell{$-0.164$\\{}[$-0.168$, $-0.161$]} & -- & -- \\
\addlinespace[4pt]
Diameter main effect (14 vs.\ 6 mm) & -- & \makecell{$-0.017$\\{}[$-0.021$, $-0.014$]} & -- & -- \\
\addlinespace[4pt]
Size-by-contrast interaction & -- & \makecell{$+0.004$\\{}[$-0.003$, $0.010$]} & -- & -- \\
\addlinespace[4pt]
\bottomrule
\end{tabular}

\end{table}

\begin{table}[!htbp]
\centering
\noindent\parbox{\linewidth}{\footnotesize\textbf{Table~\ref{tab:factorial}.} Size-by-contrast factorial in Closed-Dome (continued).}\par\smallskip
\setlength{\tabcolsep}{3.3pt}
\begin{tabular}{@{}lllcccc@{}}
\multicolumn{7}{@{}l}{\textbf{B. All observers by site}} \\
\toprule
 & & & \multicolumn{2}{c}{Pooled AUC} & \multicolumn{2}{c}{FS-Hybrid $-$ WFBP} \\
\cmidrule(lr){4-5}\cmidrule(l){6-7}
Site & Lesion & Observer & WFBP & FS-Hybrid & Pooled & Within-stratum \\
\midrule
S0 & 6 mm, $+10$ HU & NPW & 0.704 & 0.999 & $+0.295$ [$0.289$, $0.301$] & $-0.0004$ [$-0.001$, $0.000$] \\
 &  & CS & 0.999 & 0.997 & $-0.003$ [$-0.005$, $-0.001$] & $-0.002$ [$-0.005$, $-0.0004$] \\
 &  & NPWE & 0.903 & 0.900 & $-0.002$ [$-0.007$, $0.002$] & $-0.001$ [$-0.007$, $0.005$] \\
 & 14 mm, $+10$ HU & NPW & 0.723 & 1.000 & $+0.277$ [$0.274$, $0.279$] & $0.000$ [$0.000$, $0.000$] \\
 &  & CS & 1.000 & 1.000 & $0.000$ [$0.000$, $0.000$] & $0.000$ [$0.000$, $0.000$] \\
 &  & NPWE & 0.951 & 0.952 & $+0.0006$ [$-0.002$, $0.003$] & $+0.002$ [$-0.001$, $0.006$] \\
 & 6 mm, $+20$ HU & NPW & 0.866 & 1.000 & $+0.134$ [$0.129$, $0.140$] & $0.000$ [$0.000$, $0.000$] \\
 &  & CS & 1.000 & 1.000 & $0.000$ [$0.000$, $0.000$] & $0.000$ [$0.000$, $0.000$] \\
 &  & NPWE & 0.991 & 0.990 & $-0.0007$ [$-0.002$, $0.0004$] & $-0.001$ [$-0.004$, $0.0005$] \\
 & 14 mm, $+20$ HU & NPW & 0.884 & 1.000 & $+0.116$ [$0.114$, $0.118$] & $0.000$ [$0.000$, $0.000$] \\
 &  & CS & 1.000 & 1.000 & $0.000$ [$0.000$, $0.000$] & $0.000$ [$0.000$, $0.000$] \\
 &  & NPWE & 0.998 & 0.998 & $+0.0002$ [$-0.00003$, $0.0006$] & $+0.0002$ [$0.000$, $0.001$] \\
\midrule
S2 & 6 mm, $+10$ HU & NPW & 0.769 & 0.999 & $+0.230$ [$0.222$, $0.238$] & $-0.0009$ [$-0.003$, $0.000$] \\
 &  & CS & 1.000 & 0.997 & $-0.003$ [$-0.006$, $-0.0007$] & $-0.003$ [$-0.007$, $-0.0005$] \\
 &  & NPWE & 0.921 & 0.920 & $-0.0009$ [$-0.005$, $0.003$] & $+0.0002$ [$-0.005$, $0.006$] \\
 & 14 mm, $+10$ HU & NPW & 0.790 & 1.000 & $+0.210$ [$0.206$, $0.213$] & $0.000$ [$0.000$, $0.000$] \\
 &  & CS & 1.000 & 1.000 & $0.000$ [$0.000$, $0.000$] & $0.000$ [$0.000$, $0.000$] \\
 &  & NPWE & 0.969 & 0.967 & $-0.002$ [$-0.004$, $0.0002$] & $-0.002$ [$-0.005$, $0.0009$] \\
 & 6 mm, $+20$ HU & NPW & 0.941 & 1.000 & $+0.059$ [$0.053$, $0.064$] & $0.000$ [$0.000$, $0.000$] \\
 &  & CS & 1.000 & 1.000 & $0.000$ [$0.000$, $0.000$] & $0.000$ [$0.000$, $0.000$] \\
 &  & NPWE & 0.999 & 0.998 & $-0.0006$ [$-0.001$, $-0.00008$] & $-0.0002$ [$-0.001$, $0.000$] \\
 & 14 mm, $+20$ HU & NPW & 0.954 & 1.000 & $+0.046$ [$0.041$, $0.049$] & $0.000$ [$0.000$, $0.000$] \\
 &  & CS & 1.000 & 1.000 & $0.000$ [$0.000$, $0.000$] & $0.000$ [$0.000$, $0.000$] \\
 &  & NPWE & 1.000 & 1.000 & $-0.00003$ [$-0.0002$, $0.00006$] & $0.000$ [$0.000$, $0.000$] \\
\bottomrule
\end{tabular}
\par\smallskip\footnotesize\raggedright
In part A, main effects and interaction measure changes in the NPW AUC difference averaged over S0 and S2. Percentile $95\%$ CIs use $5{,}000$ paired bootstrap replicates, with joint resampling for the two-site means and effects. CS denotes center-surround.
\end{table}

\FloatBarrier
\section{Choice of the CNR reference region}
\label{sec:cnr}
We compared two background regions in the same FP32 reconstructions of the $14\text{ mm}$, $+20\text{ HU}$ lesion at S0 (table~\ref{tab:cnr}). Both measurements used the same eroded three-dimensional core ($r \le 4.5\text{ mm}$) and the same four noise realizations per starting angle across methods. The reference was either a three-dimensional shell from $9.5$ to $16\text{ mm}$ or an in-plane ring from $9$ to $12\text{ mm}$ on the central slice. We divided absolute contrast by the total SD in the reference region, averaged CNR over the four realizations at each angle and calculated the mean $\pm$ SD across eight angles.

Replacing the shell with the ring raised mean WFBP contrast from $13.34 \pm 8.48$ to $19.44 \pm 2.09\text{ HU}$ and its CNR from $0.56 \pm 0.32$ to $1.38 \pm 0.16$. The contrast of FS-Hybrid changed from $21.10 \pm 0.22$ to $19.19 \pm 0.38\text{ HU}$ and its CNR fell from $1.63 \pm 0.06$ to $1.38 \pm 0.05$. With the ring, the two methods had nearly identical mean CNR, while SSP-matched WFBP reached $1.45 \pm 0.17$. A reference volume that extends to other slices or closer to bone can contain WFBP error that is absent at the lesion. This background error can explain the higher CNR of FS-Hybrid with the shell, although all methods recovered similar lesion signal (table~\Msignal{} of the main article).

\begin{table}[!htbp]
\caption{Contrast and CNR by background reference for the $14\text{ mm}$, $+20\text{ HU}$ lesion at S0.}
\label{tab:cnr}
\centering
\setlength{\tabcolsep}{7pt}
\renewcommand{\arraystretch}{1.1}
\begin{tabular}{@{}lcccc@{}}
\toprule
 & \multicolumn{2}{c}{Contrast (HU)} & \multicolumn{2}{c}{CNR} \\
\cmidrule(lr){2-3}\cmidrule(l){4-5}
Method & 3D shell & In-plane ring & 3D shell & In-plane ring \\
\midrule
WFBP & \makecell{$13.34 \pm 8.48$\\{}[$3.58$, $26.69$]} & \makecell{$19.44 \pm 2.09$\\{}[$15.45$, $21.92$]} & \makecell{$0.56 \pm 0.32$\\{}[$0.13$, $0.94$]} & \makecell{$1.38 \pm 0.16$\\{}[$1.14$, $1.58$]} \\[2.5pt]
SSP-matched WFBP & \makecell{$13.34 \pm 8.48$\\{}[$3.60$, $26.69$]} & \makecell{$19.45 \pm 2.08$\\{}[$15.48$, $21.94$]} & \makecell{$0.56 \pm 0.33$\\{}[$0.13$, $0.95$]} & \makecell{$1.45 \pm 0.17$\\{}[$1.20$, $1.66$]} \\[2.5pt]
Exact 1-PI & \makecell{$21.04 \pm 0.21$\\{}[$20.70$, $21.36$]} & \makecell{$19.04 \pm 0.39$\\{}[$18.52$, $19.59$]} & \makecell{$1.29 \pm 0.03$\\{}[$1.25$, $1.32$]} & \makecell{$1.07 \pm 0.04$\\{}[$1.00$, $1.11$]} \\[2.5pt]
FS-Hybrid & \makecell{$21.10 \pm 0.22$\\{}[$20.88$, $21.45$]} & \makecell{$19.19 \pm 0.38$\\{}[$18.61$, $19.73$]} & \makecell{$1.63 \pm 0.06$\\{}[$1.52$, $1.70$]} & \makecell{$1.38 \pm 0.05$\\{}[$1.27$, $1.44$]} \\[2.5pt]
\bottomrule
\end{tabular}
\par\smallskip\footnotesize\raggedright
Both references use the same images ($9.17^\circ$, $120\text{ kVp}$ with bone beam-hardening correction) and 3D core ($r\le4.5\text{ mm}$). Radii are $9.5$--$16\text{ mm}$ for the shell and $9$--$12\text{ mm}$ for the central ring. After averaging four realizations per angle, we report the mean $\pm$ SD and range (brackets) over eight starting angles.
\end{table}

\section{Independent verification and parameter sensitivity of WFBP}
\label{sec:wfbpcheck}
\subsection{Comparison with FreeCT\_wFBP}
To assess whether the magnitude and spatial distribution of the artifacts were specific to our implementation, we compared it with FreeCT\_wFBP \citep{hoffman2016freect}, an independent implementation of the algorithm of \citet{stierstorfer2004weighted}. Both implementations reconstructed the same 2880 noiseless $70\text{ keV}$ projections of the Closed-Dome phantom at 320 rows, pitch $1.0$, starting angle $0^\circ$ and $Q=0.6$. We used the $14\text{ mm}$, $+20\text{ HU}$ target and posterior fossa region used for table~\ref{tab:ssp}. We measured RMSE relative to the phantom and computed the Pearson correlation between the signed error maps over the same $190\,652$ brain voxels.

\paragraph{Geometry and filtering.} We adapted the FreeCT CPU code (revision \texttt{83e6281}) to the 512-channel detector, reversed the channel order to match the fan-angle convention and aligned the axial sampling grids. We retained the FreeCT rebinning and weighted backprojection algorithms, specified the axial grid origin explicitly and parallelized the CPU loops with OpenMP. For filtering, we implemented the spatial convolution from the FreeCT GPU kernel on the CPU in place of its FFT-based CPU routine. After rebinning to 1024 samples at $0.275\text{ mm}$ spacing, we used the FreeCT \texttt{ramp.m} formula with cutoff and window parameters $(c,a)=(1,1)$ for the sharp kernel and $(0.65,0.5)$ for the medium kernel.

Our implementation applies cone-angle cosine weighting and a Shepp--Logan filter. To examine their contributions, we also tested two diagnostic FreeCT configurations with a Shepp--Logan filter at half the rebinned Nyquist frequency, first without and then with cosine weighting of the input detector rows.

\begin{figure}[!htbp]
\centering
\includegraphics[width=\textwidth]{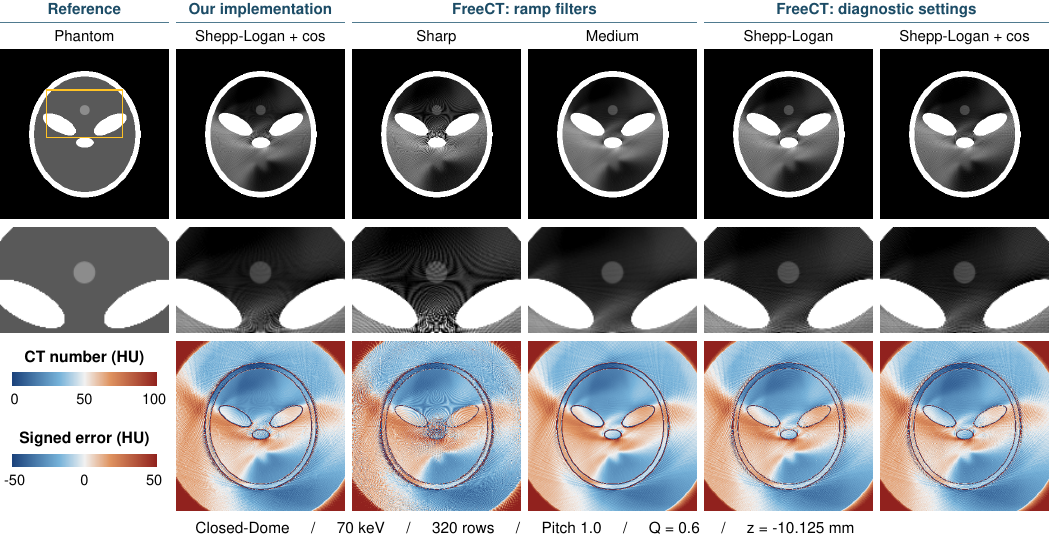}
\caption{WFBP reconstructions from identical noiseless projections. The middle row enlarges the outlined region. The bottom row shows reconstruction minus ground truth, with blue indicating underestimation and red overestimation. All columns share the same intensity and error scales. The label \textit{cos} denotes cone-angle cosine weighting.}
\label{fig:wfbpcheck}
\end{figure}

Both implementations produced similar patterns of hypoattenuation and hyperattenuation (figure~\ref{fig:wfbpcheck}). Posterior fossa RMSE was $34.19\text{ HU}$ with our implementation and $34.73$, $34.27$, $34.32$ and $34.22\text{ HU}$ with the four FreeCT configurations in figure order. Across the full posterior fossa region, all four error correlations exceeded $0.98$. Local agreement varied with the filter. For example, with the sharp kernel the error correlation was $0.989$ over the volume and $0.677$ within the displayed slice. With Shepp--Logan filtering and cosine weighting, the regional RMSE values differed by $0.032\text{ HU}$. This comparison tests the reconstruction step under one acquisition condition. Both implementations shared the forward projections and reference image.

\clearpage
\subsection{Sensitivity to detector-row weighting and helical pitch}
The central fraction $Q$ of the detector receives full weight. Increasing $Q$ gives greater weight to rays at larger cone angles.
We varied $Q$ and helical pitch separately in our WFBP implementation. Both analyses used the same Closed-Dome phantom, $70\text{ keV}$ photon energy and 320-row detector geometry as the comparison with FreeCT\_wFBP.
Acquisitions at pitches $0.55$, $1.0$ and $1.35$ spanned $3.5$, $2.5$ and $2.0$ rotations, respectively. We calculated posterior fossa RMSE separately for each starting angle. We used CPU FP32 reconstruction for the additional settings and the FP32 reference results of table~\ref{tab:ssp} at $Q=0.6$ and pitch $1.0$.

At a starting angle of $0^\circ$, RMSE increased from $20.17$ to $58.54\text{ HU}$ as $Q$ increased from $0.3$ to $0.9$ (table~\ref{tab:wfbpsens}). Mean RMSE varied non-monotonically with pitch and was highest at the pitch of $1.0$ used in the primary experiment.

\begin{table}[!htbp]
\caption{Sensitivity of posterior fossa RMSE to detector-row weighting and helical pitch.}
\label{tab:wfbpsens}
\centering
\fontsize{8}{10}\selectfont
\renewcommand{\arraystretch}{1.5}
\begin{tabular*}{0.80\linewidth}{@{\extracolsep{\fill}}lccc@{}}
\toprule
Parameter varied & $Q$ & Pitch & RMSE (HU) \\
\midrule
Detector-row weighting & 0.3 & 1.00 & $20.17$ \\
 & \textbf{0.6} & \textbf{1.00} & $\mathbf{34.19}$ \\
 & 0.9 & 1.00 & $58.54$ \\
\midrule
Helical pitch & 0.6 & 0.55 & $19.39 \pm 1.03$ \\
 & \textbf{0.6} & \textbf{1.00} & $\mathbf{28.81 \pm 5.34}$ \\
 & 0.6 & 1.35 & $12.20 \pm 1.30$ \\
\bottomrule
\end{tabular*}
\par\smallskip
\begin{minipage}{0.94\linewidth}\small
The weighting analysis used a starting angle of $0^\circ$. The pitch analysis reports the mean $\pm$ SD across eight starting angles at $45^\circ$ intervals. Bold rows mark the primary settings.
\end{minipage}
\end{table}

\FloatBarrier
\section{Evaluation datasets, terminology and additional pairing matrices}
\begin{table}[!h]
\caption{Five evaluation datasets. Four reconstructions per scan, each scored by three observers.}
\label{tab:countsfull}
\centering
\setlength{\tabcolsep}{1.5pt}
\renewcommand{\arraystretch}{1.35}
\fontsize{8}{10}\selectfont
\begin{tabular*}{\linewidth}{@{\extracolsep{\fill}}lllll rrr rr@{}}
\toprule
\multicolumn{2}{@{}c}{Dataset} & \multicolumn{3}{c}{Acquisition and lesions} & \multicolumn{3}{c}{Noisy scans} & & \\
\cmidrule(r){1-2}\cmidrule(lr){3-5}\cmidrule(lr){6-8}
Study & Phantom & \makecell[l]{Rows,\\half-cone} & Sites & \makecell[l]{Targets\\(mm, HU)} & H0 & H1 & Total & \makecell[r]{3D recon-\\structions} & \makecell[r]{Native\\scores}\\
\midrule
Primary & CD & 320, $9.17^\circ$ & S0--S5 & \makecell[tl]{6, $+10$\\ 14, $+20$ (S0)} & 256 & 1,792 & 2,048 & 8,192 & 43,008\\
\addlinespace[3pt]
Transfer & FORBILD & 320, $9.17^\circ$ & F0, F1 & 6, $+10$ & 256 & 512 & 768 & 3,072 & 12,288\\
\addlinespace[3pt]
64-row control & CD & 64, $1.85^\circ$ & S0, S2 & 6, $+10$ & 256 & 512 & 768 & 3,072 & 12,288\\
\addlinespace[3pt]
5-fold distance & CD & 320, $1.85^\circ$ & S0, S2 & 6, $+10$ & 256 & 512 & 768 & 3,072 & 12,288\\
\addlinespace[3pt]
Factorial & CD & 320, $9.17^\circ$ & S0, S2 & \makecell[tl]{6, $+20$; 14, $+10$\\ 14, $+20$ (S2)} & 256 & 1,280 & 1,536 & 6,144 & 30,720\\
\midrule
\textbf{Total} & & & & & \textbf{1,280} & \textbf{4,608} & \textbf{5,888} & \textbf{23,552} & \textbf{110,592}\\
\bottomrule
\end{tabular*}
\par\smallskip\footnotesize\raggedright
CD, Closed-Dome. Sites and targets within each dataset share 256 H0 scans. Counts exclude the pilot (section~\ref{sec:pilot}) and noiseless references. The factorial row lists only additional scans and their outputs. The analysis also uses primary data at S0 and S2.
\end{table}

\begin{table}[!htbp]
\caption{Key quantities and their roles in the detection analysis.}
\label{tab:quantities}
\centering
\setlength{\tabcolsep}{3pt}
\renewcommand{\arraystretch}{1.1}
\fontsize{8}{10}\selectfont
\begin{tabular*}{\linewidth}{@{\extracolsep{\fill}}>{\raggedright}p{0.18\linewidth}l>{\raggedright}p{0.54\linewidth}>{\raggedright\arraybackslash}p{0.105\linewidth}@{}}
\toprule
Quantity & Unit & Interpretation & Equation or section\\
\midrule
Background error & HU & Local bias in the noiseless H0 CT number relative to sampled truth & \MreconSec{} and~\MbiasSec{}\\
\addlinespace[2pt]
Lesion contrast & HU & Recovered lesion signal after removal of the shared background offset & \MobserversSec{}\\
\addlinespace[2pt]
Observer score (NPW) & HU & Disk response relative to the fixed brain reference & (\MscoreEq{})\\
\addlinespace[2pt]
Stratum & --- & One combination of anatomical site and starting angle & \MdesignSec{}\\
\addlinespace[2pt]
Between-stratum variance & $\text{HU}^2$ & Corrected variation in mean H0 scores across sites and starting angles & \ref{sec:variance}\\
\addlinespace[2pt]
Within-stratum variance & $\text{HU}^2$ & Mean H0 score variance due to noise at a fixed site and starting angle & \ref{sec:variance}\\
\addlinespace[2pt]
Pooled AUC & --- & Ranking accuracy for all H1--H0 pairs, including those from different strata & (\MmatrixEq{}) and~(\MaucsEq{})\\
\addlinespace[2pt]
Mean within-stratum AUC & --- & Mean ranking accuracy for H1--H0 pairs matched by site and starting angle & (\MaucsEq{})\\
\addlinespace[2pt]
Within-stratum detectability index $\dprime$ & --- & H1--H0 score separation in units of within-stratum noise & (\MdwithinEq{})\\
\addlinespace[2pt]
Noise power spectrum & $\text{HU}^2\,\text{mm}^2$ & Distribution of H0 noise power over spatial frequencies & \MdprimeSec{} and~\ref{sec:nps}\\
\bottomrule
\end{tabular*}
\par\smallskip\footnotesize\raggedright
Unprefixed numbers refer to the main article. Parentheses denote equations. Sections prefixed with S refer to the supplementary data.
\end{table}

\FloatBarrier

{\small

\input{supplement_pmb.bbl}
}

%% file: preamble_pmb.tex
\usepackage[T1]{fontenc}
\usepackage[utf8]{inputenc}
\usepackage{lmodern}
\usepackage{amsmath,amssymb}
\usepackage{booktabs,array,makecell}
\let\pmbtabular\tabular
\renewcommand{\tabular}{\fontsize{8}{10}\selectfont\pmbtabular}
\usepackage{etoolbox}
\usepackage[authoryear,round]{natbib}
\setcitestyle{aysep={},citesep={,}}
\providecommand{\doi}[1]{}
\renewcommand{\doi}[1]{\href{https://doi.org/#1}{doi:#1}}
\renewcommand{\articletype}[1]{{\vspace*{-8mm}\noindent \Large \sf Author preprint}

\vspace*{8mm}\noindent{\scriptsize \sf{\bfseries \MakeUppercase{#1}}}}
\usepackage{placeins}

\newcommand{\dprime}{d'_{\mathrm{within}}}
\newcommand{\pmbauthors}{%
\author{Zeyu Yang$^{1,2,3}$, Yipeng Sun$^{4}$, Qizhe Xu$^{1,2,3}$, Hexu Liu$^{1}$ and Frank G. Z\"ollner$^{1,2,3,*}$}

\affil{$^1$Computer Assisted Clinical Medicine, Department for Radiation Oncology, Medical Faculty Mannheim, Heidelberg University, Mannheim, Germany}

\affil{$^2$Mannheim Institute for Intelligent Systems in Medicine, Medical Faculty Mannheim, Heidelberg University, Mannheim, Germany}

\affil{$^3$Interdisciplinary Center for Scientific Computing, Heidelberg University, Heidelberg, Germany}

\affil{$^4$Pattern Recognition Lab, Department of Computer Science, Friedrich-Alexander-Universit\"at Erlangen-N\"urnberg (FAU), Erlangen, Germany}

\affil{$^*$Author to whom any correspondence should be addressed.}

\email{frank.zoellner@medma.uni-heidelberg.de}}

%% file: supp_refs.tex
\newcommand{\STphantoms}{S1}
\newcommand{\STsites}{S2}
\newcommand{\STqc}{S3}
\newcommand{\STssp}{S4}
\newcommand{\STprimaryFull}{S5}
\newcommand{\STpersite}{S6}
\newcommand{\STdprime}{S7}
\newcommand{\STexchangeFull}{S8}
\newcommand{\STcounterfactualFull}{S9}
\newcommand{\STsdmatchFull}{S10}
\newcommand{\STtransferFull}{S11}
\newcommand{\STfactorial}{S12}
\newcommand{\STcnr}{S13}
\newcommand{\SFsites}{S1}
\newcommand{\SFgallery}{S2}
\newcommand{\SFforbild}{S3}
\newcommand{\SFforbildFocal}{S4}

\newcommand{\SFtransfer}{S6}
\newcommand{\SSnumerics}{S1.3}
\newcommand{\SSobservers}{S1.4}
\newcommand{\SSvariance}{S1.5}
\newcommand{\SSnoise}{S1.6}
\newcommand{\SSpilot}{S1.8}
\newcommand{\STwfbp}{S14}
\newcommand{\SFwfbp}{S7}
\newcommand{\STcounts}{S15}
\newcommand{\STterms}{S16}
\newcommand{\SFpairs}{S8}